\documentclass{article}
\newif\ifbuildpaper
\newif\ifbuildsi
\providecommand{\SetBuildParts}{\buildpapertrue\buildsitrue}
\providecommand{\ExternalParts}{}
\SetBuildParts
\usepackage{xr-hyper}
\usepackage{arxiv}

\graphicspath{{../figures/}{figures/}}

\usepackage{longtable}
\usepackage{booktabs}
\usepackage{natbib}  
\usepackage{bibunits}  
\usepackage{placeins}  
\usepackage{xcolor}
\usepackage{tikz}
\usetikzlibrary{positioning,arrows,arrows.meta,calc}
\usepackage{array}  
\usepackage{xurl}  
\DeclareUrlCommand\script{\urlstyle{tt}}

\newcommand{\LitresPerCapita}{184}
\newcommand{\InfiltrationRate}{0.1}
\newcommand{\ManningN}{0.013}
\newcommand{\SewerTemp}{15}
\newcommand{\KRefRNA}{0.3}
\newcommand{\ThetaRNA}{1.04}
\newcommand{\SigmaPlant}{0.61}
\newcommand{\SigmaUpstream}{0.83}
\newcommand{\KPriorFactor}{3}
\newcommand{\HotSpotFactor}{5}
\newcommand{\MinVelocity}{$10^{-4}$}
\newcommand{\ReportStep}{60}
\newcommand{\DiurnalMax}{1.73}
\newcommand{\DiurnalMin}{0.18}
\newcommand{\DiurnalPeakHour}{10:00}
\newcommand{\DiurnalTableRows}{00:00 & 0.541 & 08:00 & 1.067 & 16:00 & 1.138 \\
01:00 & 0.309 & 09:00 & 1.538 & 17:00 & 1.243 \\
02:00 & 0.204 & 10:00 & 1.727 & 18:00 & 1.439 \\
03:00 & 0.176 & 11:00 & 1.699 & 19:00 & 1.664 \\
04:00 & 0.183 & 12:00 & 1.538 & 20:00 & 1.538 \\
05:00 & 0.183 & 13:00 & 1.397 & 21:00 & 1.257 \\
06:00 & 0.302 & 14:00 & 1.264 & 22:00 & 0.997 \\
07:00 & 0.583 & 15:00 & 1.159 & 23:00 & 0.857 \\}
\newcommand{\NetNodes}{12{,}756}
\newcommand{\NetPipes}{13{,}087}
\newcommand{\NetSplits}{329}
\newcommand{\NetCycles}{2}
\newcommand{\NetForceMainPipes}{57}
\newcommand{\NetPopulation}{234{,}261}
\newcommand{\NetLoadedNodes}{8{,}937}
\newcommand{\DBCount}{2{,}774}
\newcommand{\DBMedianPop}{84}
\newcommand{\BlockPipeDistance}{30}
\newcommand{\BlockNearestMax}{500}
\newcommand{\CityPopulation}{420{,}342}
\newcommand{\NetFootprintD}{122}
\newcommand{\NetInfiltrationLs}{677}
\newcommand{\NetSnapTol}{0.5}
\newcommand{\NetMaxInvertDiff}{1}
\newcommand{\NetElevRange}{150--350}
\newcommand{\NetHeadwaterSlope}{0.005}
\newcommand{\DemMargin}{100}
\newcommand{\NetFmSurcharge}{100}
\newcommand{\NetFootprintCapPct}{5}
\newcommand{\NetDummyLength}{30}
\newcommand{\NetDummySlopePct}{1}
\newcommand{\RidoutCutNodes}{556}
\newcommand{\NetSanitaryLs}{499}
\newcommand{\NetDesignInfiltrationLs}{945}
\newcommand{\NonresLs}{169}
\newcommand{\InfiltrationSharePct}{50}
\newcommand{\CalTolLs}{2}
\newcommand{\CalMaxIter}{4}
\newcommand{\CalResidual}{0.18}
\newcommand{\NetPumps}{21}
\newcommand{\NetNoRim}{30}
\newcommand{\NetMedianDepth}{3.56}
\newcommand{\RimCompared}{11{,}862}
\newcommand{\RimOffset}{0.49}
\newcommand{\RimIQR}{0.15}
\newcommand{\RimFilled}{890}
\newcommand{\RimFlagged}{423}
\newcommand{\RimReplaced}{319}
\newcommand{\RimReplacedAbove}{117}
\newcommand{\RimReplacedBelow}{202}
\newcommand{\RimFlag}{1}
\newcommand{\RimReplaceAbove}{3}
\newcommand{\RimReplaceBelow}{1}
\newcommand{\NetGaps}{2148}
\newcommand{\NetGapsFilled}{1478}
\newcommand{\NetDroppedPipes}{6}
\newcommand{\NetReusedIDs}{41}
\newcommand{\NetReusedNodes}{82}
\newcommand{\NetReusedIDsCatchment}{25}
\newcommand{\SplitTolerance}{50}
\newcommand{\NetReusedMaxSep}{2{,}421}
\newcommand{\NetInServicePipes}{2}
\newcommand{\SwmmRoutingStep}{5}
\newcommand{\SwmmMinStep}{0.5}
\newcommand{\SwmmVariableStep}{0.75}
\newcommand{\SwmmLengthening}{5}
\newcommand{\SwmmHeadTol}{0.005}
\newcommand{\SwmmMaxTrials}{8}
\newcommand{\SwmmSysFlowTol}{5}
\newcommand{\SwmmLatFlowTol}{5}
\newcommand{\SwmmThreads}{4}
\newcommand{\HydDayThreeFlow}{116.2}
\newcommand{\HydMaxOverMean}{1.38}
\newcommand{\HydMinOverMean}{0.59}
\newcommand{\HydDayAgreeMeanPct}{0.01}
\newcommand{\HydDayAgreeHourlyPct}{0.3}
\newcommand{\HydDayAgreeText}{It differs by at most 0.4\,\% of the daily mean, within 1\,\% at every time of day}
\newcommand{\HydFloodingText}{less than 0.01}
\newcommand{\HydContinuityPct}{0.3}
\newcommand{\HydPlantFlow}{116.2}
\newcommand{\HydPlantRefDays}{107}
\newcommand{\HydPlantFlowLo}{104.7}
\newcommand{\HydPlantFlowHi}{130.1}
\newcommand{\HydModelOverPlantPct}{100}
\newcommand{\DryRuleDays}{4}
\newcommand{\DryRuleMm}{1}
\newcommand{\DrySummerLo}{100}
\newcommand{\DrySummerHi}{106}
\newcommand{\DrySpringLo}{125}
\newcommand{\DrySpringHi}{143}
\newcommand{\HydPlantPeakDays}{185}
\newcommand{\HydPlantFirstMonth}{January 2022}
\newcommand{\HydPlantLastMonth}{August 2024}
\newcommand{\HydPlantSummaryDays}{974}
\newcommand{\DryFlowFirstMonth}{January 2020}
\newcommand{\DryFlowLastMonth}{June 2024}
\newcommand{\DryStrictDays}{2}
\newcommand{\DryAltRuleDays}{2}
\newcommand{\DryAltRuleMm}{1}
\newcommand{\DryAltRuleDiffPct}{0.4}
\newcommand{\HydPlantSpikeRatio}{twice}
\newcommand{\HydPlantSpikeDays}{6}
\newcommand{\HydPlantSpikeMax}{4.3}
\newcommand{\HydPlantMaxOverMean}{1.28}
\newcommand{\HydPlantMaxOverMeanLo}{1.23}
\newcommand{\HydPlantMaxOverMeanHi}{1.34}
\newcommand{\HydPlantMinOverMean}{0.59}
\newcommand{\HydPlantMinOverMeanLo}{0.51}
\newcommand{\HydPlantMinOverMeanHi}{0.64}
\newcommand{\DrySeasonRows}{Jan & 2 & 122.3 & 7 & 127.8 & 1.33 & 0.60 \\
Feb & 17 & 135.0 & 27 & 135.0 & 1.25 & 0.62 \\
Mar & 4 & 125.2 & 5 & 136.7 & 1.31 & 0.59 \\
Apr & 10 & 143.2 & 12 & 145.8 & 1.22 & 0.66 \\
May & 17 & 123.1 & 24 & 127.5 & 1.24 & 0.63 \\
Jun & 16 & 108.6 & 22 & 112.8 & 1.28 & 0.59 \\
Jul & 4 & 100.8 & 16 & 117.7 & 1.25 & 0.65 \\
Aug & 5 & 99.9 & 20 & 108.9 & 1.30 & 0.62 \\
Sep & 10 & 105.2 & 14 & 107.5 & 1.34 & 0.51 \\
Oct & 7 & 105.9 & 14 & 104.1 & 1.39 & 0.47 \\
Nov & 10 & 111.3 & 15 & 104.9 & 1.32 & 0.52 \\
Dec & 5 & 120.2 & 9 & 112.1 & 1.30 & 0.47 \\}
\newcommand{\SnowNoRecordDays}{87}
\newcommand{\SnowRefDays}{107}
\newcommand{\SnowNoRecordWinterDays}{28}
\newcommand{\SnowAltDays}{79}
\newcommand{\SnowAltFlow}{110.2}
\newcommand{\SnowBaseFlow}{116.2}
\newcommand{\SnowMinChangeText}{leaves it at 0.59 to two decimals}
\newcommand{\SnowAltDeltaG}{44}
\newcommand{\SnowAltDeltaN}{24}
\newcommand{\SnowFebNoRecord}{135}
\newcommand{\SnowFebRecorded}{148}
\newcommand{\SnowMarNoRecord}{122}
\newcommand{\SnowMarRecorded}{142}
\newcommand{\SnowAprNoRecord}{142}
\newcommand{\SnowAprRecorded}{167}
\newcommand{\SnowMinFebNoRecord}{0.62}
\newcommand{\SnowMinFebRecorded}{0.49}
\newcommand{\SnowMinFebNoRecordDays}{21}
\newcommand{\SnowMinFebRecordedDays}{6}
\newcommand{\SnowMinAprNoRecord}{0.64}
\newcommand{\SnowMinAprRecorded}{0.75}
\newcommand{\SnowMinDecNoRecord}{0.35}
\newcommand{\SnowMinDecRecorded}{0.48}
\newcommand{\SnowMinNoRecord}{0.61}
\newcommand{\SnowMinRecorded}{0.51}
\newcommand{\ZoneCutCount}{14}
\newcommand{\ZoneCount}{14}
\newcommand{\ZoneShareMin}{4.7}
\newcommand{\ZoneShareMax}{8.9}
\newcommand{\TransWPlantMaxDiff}{0.5}
\newcommand{\TransDkMin}{1.0}
\newcommand{\TransDkMax}{5.9}
\newcommand{\TransCandidateSites}{15}
\newcommand{\InletOneZoneCount}{4}
\newcommand{\InletTwoZoneCount}{7}
\newcommand{\InletOneSepCount}{10}
\newcommand{\InletThreeZone}{Z12}
\newcommand{\InletThreeZoneShare}{0.86}
\newcommand{\ForceMainZoneCount}{2}
\newcommand{\PassThroughZones}{Z01, Z04, Z05, Z06, Z07, Z08, Z10, Z11, Z12, Z14}
\newcommand{\PassThroughCount}{10}
\newcommand{\TransMaxTravelH}{47.5}
\newcommand{\TransLateMassPct}{0.03}
\newcommand{\TransMissedMassPct}{0.03}
\newcommand{\TransLateZoneMaxPP}{0.00}
\newcommand{\DesignPlantMaxRank}{3}
\newcommand{\PlantArrivingSewers}{3}
\newcommand{\DesignContrasts}{13}
\newcommand{\DesignInletsSevenPairsPct}{54}
\newcommand{\DesignAllSevenMedianSd}{0.60}
\newcommand{\DesignAllSevenMaxSd}{2.40}
\newcommand{\DesignFullRankSites}{14}
\newcommand{\DesignGreedyFullRankMedianSd}{2.01}
\newcommand{\DesignGreedyFullRankMaxSd}{11.66}
\newcommand{\DesignFullRankLeftOut}{WT1420}
\newcommand{\DesignFullRankWorstZone}{Z07}
\newcommand{\DesignAllOneWorstZoneSd}{6.34}
\newcommand{\DesignAllOnePairsPct}{75}
\newcommand{\DesignTenDays}{10}
\newcommand{\SepThreshold}{2}
\newcommand{\SepConfusePct}{16}
\newcommand{\DesignTenDaysPairsPct}{56}
\newcommand{\DesignTenDaysSites}{9}
\newcommand{\DesignFullSiteDays}{38}
\newcommand{\DesignFullSites}{15}
\newcommand{\DesignLeafDays}{1--2}
\newcommand{\DesignTopSites}{OK48 (6), OK332 (5), and WT160 (4)}
\newcommand{\NoiseInclSelfPct}{20}
\newcommand{\NoiseInclShrinkPct}{27}
\newcommand{\NoiseTrendDates}{4}
\newcommand{\NoiseCLoo}{0.30}
\newcommand{\NoiseLagDays}{4}
\newcommand{\NoisePlantSigmaTwo}{0.72}
\newcommand{\NoisePlantDay}{0.65}
\newcommand{\NoisePlantDays}{534}
\newcommand{\NoiseHospSigmaTwo}{1.00}
\newcommand{\NoisePlantSigmaTwoPost}{0.61}
\newcommand{\NoisePlantSigmaTwoClassicalPost}{0.69}
\newcommand{\NoisePlantQpcrPost}{0.26}
\newcommand{\NoisePlantBiorepPost}{0.36}
\newcommand{\NoisePlantDayPost}{0.55}
\newcommand{\NoisePlantDayLagPost}{0.56}
\newcommand{\NoisePlantSigmaTwoPMMoVPost}{0.75}
\newcommand{\NoisePlantDaysPost}{276}
\newcommand{\NoiseHospSigmaTwoPost}{0.83}
\newcommand{\NoiseHospSigmaTwoClassicalPost}{1.07}
\newcommand{\NoiseHospDayPost}{0.78}
\newcommand{\NoiseHospDayLagPost}{0.67}
\newcommand{\NoiseHospSigmaTwoPMMoVPost}{1.31}
\newcommand{\NoiseTailBoot}{200}
\newcommand{\NoiseTailCalReps}{600}
\newcommand{\NoiseTailCalLo}{1.5}
\newcommand{\NoiseTailCalHi}{50}
\newcommand{\NoiseTailCut}{3}
\newcommand{\NoiseTailNuPlant}{5.6}
\newcommand{\NoiseTailNuPlantLo}{3.1}
\newcommand{\NoiseTailNuPlantHi}{10.7}
\newcommand{\NoiseTailNuPlantRaw}{10.8}
\newcommand{\NoiseTailNuPlantDiff}{5.7}
\newcommand{\NoiseTailDaysPlant}{278}
\newcommand{\NoiseTailDaysPlantDiff}{268}
\newcommand{\NoiseTailBeyondPlant}{1.8}
\newcommand{\NoiseTailBeyondPlantT}{1.9}
\newcommand{\NoiseTailBeyondPlantNormal}{0.4}
\newcommand{\NoiseTailNuHosp}{3.0}
\newcommand{\NoiseTailNuHospLo}{1.7}
\newcommand{\NoiseTailNuHospHi}{7.7}
\newcommand{\NoiseTailNuHospRaw}{6.1}
\newcommand{\NoiseTailNuHospDiff}{2.8}
\newcommand{\NoiseTailDaysHosp}{93}
\newcommand{\NoiseTailDaysHospDiff}{40}
\newcommand{\NoiseTailBeyondHosp}{2.2}
\newcommand{\NoiseTailBeyondHospT}{4.3}
\newcommand{\NoiseTailBeyondHospNormal}{0.5}
\newcommand{\XPMMoVSameRho}{0.33}
\newcommand{\XPMMoVSameLo}{0.16}
\newcommand{\XPMMoVSameHi}{0.48}
\newcommand{\XPMMoVDiffRho}{\ensuremath{-}0.19}
\newcommand{\XNOneRho}{0.18}
\newcommand{\XPMMoVPlantsLo}{0.19}
\newcommand{\XPMMoVPlantsHi}{0.45}
\newcommand{\DilPairedDates}{121}
\newcommand{\DilRatio}{0.40}
\newcommand{\DilQhLo}{250}
\newcommand{\DilQhHi}{1{,}000}
\newcommand{\DilWLo}{0.08}
\newcommand{\DilWHi}{0.31}
\newcommand{\DilShiftLo}{0.4}
\newcommand{\DilShiftHi}{1.6}
\newcommand{\DilExcursionFactor}{6.2}
\newcommand{\DilSlope}{0.14}
\newcommand{\DilSlopeLo}{0.01}
\newcommand{\DilSlopeHi}{0.27}
\newcommand{\BatchRNeasyEnd}{30 March 2023}
\newcommand{\BatchSwitchDate}{3 April 2023}
\newcommand{\BatchRneVxPm}{0.32}
\newcommand{\BatchRneVxNone}{0.49}
\newcommand{\BatchPostVxPm}{0.06}
\newcommand{\BatchPostVxNone}{0.19}
\newcommand{\BatchPostVictPm}{0.39}
\newcommand{\BatchPostVictPmN}{59}
\newcommand{\BatchPostVictNone}{0.14}
\newcommand{\BatchPostVictPmLo}{0.13}
\newcommand{\BatchPostVictPmHi}{0.61}
\newcommand{\BatchPostVictPmDiff}{\ensuremath{-}0.25}
\newcommand{\BatchGrwyPmRepRne}{0.52}
\newcommand{\BatchGrwyPmRepPost}{0.16}
\newcommand{\BatchGrwyPmDayRne}{0.82}
\newcommand{\BatchGrwyPmDayPost}{0.47}
\newcommand{\BatchVictPmDay}{1.10}
\newcommand{\LocGreedyFullCorrect}{70}
\newcommand{\LocAllSevenCorrect}{93}
\newcommand{\LocAllSevenTthree}{79}
\newcommand{\LocAllSevenTau}{83}
\newcommand{\LocPlantCorrect}{7}
\newcommand{\LocInletsCorrect}{28}
\newcommand{\LocChance}{7}
\newcommand{\ConfSepNeighbourPct}{43}
\newcommand{\ConfNeighbourChancePct}{11}
\newcommand{\ConfAllSevenNeighbourPct}{73}
\newcommand{\SplitShareMinPct}{1}
\newcommand{\AdaptKOneDays}{33}
\newcommand{\AdaptKOneCorrect}{55}
\newcommand{\AdaptKTwoSiteDays}{60}
\newcommand{\AdaptKTwoDays}{20}
\newcommand{\AdaptKTwoCorrect}{71}
\newcommand{\AdaptKTwoGivenLoc}{98}
\newcommand{\AdaptKFourDays}{13}
\newcommand{\AdaptKFourCorrect}{82}
\newcommand{\AdaptKTwoMinZone}{21}
\newcommand{\AdaptLevelSd}{0.3}
\newcommand{\LagTurnaround}{2}
\newcommand{\LagSteerDay}{3}
\newcommand{\LagHold}{7}
\newcommand{\LagKTwoSiteDays}{69}
\newcommand{\LagKTwoDays}{24}
\newcommand{\LagKTwoCorrect}{69}
\newcommand{\LagKTwoGivenLoc}{98}
\newcommand{\HeldKOneDays}{37}
\newcommand{\HeldKOneCorrect}{54}
\newcommand{\HeldKTwoSiteDays}{63}
\newcommand{\HeldKTwoDays}{22}
\newcommand{\HeldKTwoCorrect}{71}
\newcommand{\HeldKTwoGivenLoc}{97}
\newcommand{\HeldKFourSiteDays}{65}
\newcommand{\HeldKFourDays}{14}
\newcommand{\HeldKFourCorrect}{83}
\newcommand{\HeldNullFalse}{5}
\newcommand{\HeldLevelCorrect}{69}
\newcommand{\MultiOneFirstCorrect}{63}
\newcommand{\MultiOneFirstGivenNamed}{97}
\newcommand{\MultiOneFirstSiteDays}{45}
\newcommand{\MultiOneFirstDays}{16}
\newcommand{\MultiOneConfirmed}{4}
\newcommand{\MultiTwoFirstNamed}{79}
\newcommand{\MultiTwoFirstGivenNamed}{98}
\newcommand{\MultiTwoPair}{32}
\newcommand{\MultiNullFalse}{0}
\newcommand{\OneZoneTwoHotAlone}{77}
\newcommand{\AdaptMaxDays}{40}
\newcommand{\AdaptTau}{0.3}
\newcommand{\AdaptIRLSSteps}{20}
\newcommand{\AdaptNuPlant}{5}
\newcommand{\AdaptNuUp}{3}
\newcommand{\AdaptHypotheses}{56}
\newcommand{\AdaptHypothesesTwo}{420}
\newcommand{\AdaptNRep}{100}
\newcommand{\AdaptNCampaigns}{1{,}400}
\newcommand{\AdaptNaiveRealGivenLoc}{72}
\newcommand{\AdaptNaiveNullFalse}{86}
\newcommand{\AdaptRobustNullFalse}{5}
\newcommand{\AdaptNullHypNullFalse}{1}
\newcommand{\AdaptNullHypSiteDays}{87}
\newcommand{\AdaptLevelCorrect}{69}
\newcommand{\AdaptTauHalfCorrect}{58}
\newcommand{\AdaptTOnlyGivenLoc}{89}
\newcommand{\AdaptBgOnlyGivenLoc}{78}
\newcommand{\FixRobGreedyCorrect}{57}
\newcommand{\FixRobGreedyConfident}{6}
\newcommand{\FixRobAllSevenCorrect}{82}
\newcommand{\FixRobAllSevenConfident}{39}
\newcommand{\FixRobAllFourteenCorrect}{91}
\newcommand{\FixRobAllFourteenConfident}{63}
\newcommand{\SweepUpLo}{0.50}
\newcommand{\SweepUpHi}{1.00}
\newcommand{\SweepGreedyLo}{18}
\newcommand{\SweepGreedyHi}{54}
\newcommand{\SweepAdaptLo}{27}
\newcommand{\SweepAdaptHi}{81}
\newcommand{\SweepClassicalGreedy}{59}
\newcommand{\SweepClassicalAdapt}{90}
\newcommand{\IncMaxSite}{OS2272}
\newcommand{\IncMaxZone}{Z07}
\newcommand{\IncMaxWPct}{12.3}
\newcommand{\IncNextDiffPct}{2.1}
\newcommand{\IncMaxOwnZone}{Z12}
\newcommand{\IncMaxOwnWPct}{86.0}
\newcommand{\IncMaxOwnPopPct}{97.8}
\newcommand{\IncGreedyPop}{44}
\newcommand{\IncGreedyTransport}{38}
\newcommand{\IncAllSevenPop}{92}
\newcommand{\IncAllSevenTransport}{93}
\newcommand{\RobBiasZero}{38}
\newcommand{\RobBiasOne}{42}
\newcommand{\RobBiasTwo}{48}
\newcommand{\RobBiasThree}{78}
\newcommand{\RobBiasLevelList}{0.1, 0.2, and 0.3}
\newcommand{\RobFloorAllTwo}{1.83}
\newcommand{\RobFloorUpTwo}{1.17}
\newcommand{\RobPanelEightDays}{27}
\newcommand{\RobPanelFourDays}{44}
\newcommand{\RobPanelKHigh}{8}
\newcommand{\RobPanelKLow}{4}
\newcommand{\RobPanelAccPct}{95}
\newcommand{\RobPanelEightDaysNoRef}{28}
\newcommand{\RobPanelFourDaysNoRef}{43}
\newcommand{\PanelLevelStep}{0.1}
\newcommand{\PanelPhi}{0.98}
\newcommand{\PanelZoneSd}{0.25}
\newcommand{\RobBiasCap}{150}
\newcommand{\RobPopTauRobust}{0.04}
\newcommand{\RobPopTauSd}{0.11}
\newcommand{\RobPopTauHalf}{0.08}
\newcommand{\RobPopAccLo}{91.8}
\newcommand{\RobPopAccHi}{92.9}
\newcommand{\RobPopNoneOne}{92.9}
\newcommand{\RobPopNMC}{300}
\newcommand{\RobPopSEPts}{0.6}
\newcommand{\ZoneResBudget}{30}
\newcommand{\ZoneResFour}{100}
\newcommand{\ZoneResEight}{85}
\newcommand{\ZoneResThirteen}{73}
\newcommand{\ZoneResTwenty}{63}
\newcommand{\ZoneResTwentySix}{48}
\newcommand{\ZoneResThirteenCurrent}{67}
\newcommand{\ZoneResFourN}{4}
\newcommand{\ZoneResEightN}{8}
\newcommand{\ZoneResThirteenN}{14}
\newcommand{\ZoneResTwentyN}{20}
\newcommand{\ZoneResTwentySixN}{26}
\newcommand{\ZoneLargeCandidates}{115}
\newcommand{\SubZoneSiteDays}{100}
\newcommand{\SubZoneHot}{26}
\newcommand{\SubZoneLoad}{73}
\newcommand{\DecayHighMinRatio}{0.14}
\newcommand{\DecayHighMaxRatio}{2.00}
\newcommand{\DecayOneMaxDiff}{1.5}
\newcommand{\DecayOneK}{1.2}
\newcommand{\DecayKLo}{0.1}
\newcommand{\DecayKHi}{13}
\newcommand{\DecayGreedyAtKLo}{38}
\newcommand{\DecayGreedyAtKHi}{26}
\newcommand{\NoiseScaleSlope}{\ensuremath{-}0.09}
\newcommand{\NoiseScaleSites}{5}
\newcommand{\NoiseOtherPlants}{5}
\newcommand{\RobTableRows}{As designed (Gaussian, robust $\sigma$) & 38 \\
Student-$t$ likelihood analysis & 46 \\
Persistent site bias of 0.1 (log scale) & 42 \\
Persistent site bias of 0.2 (log scale) & 48 \\
Gaussian least squares of $t_3$ errors & 84 \\
N1/PMMoV instead of flow-known N1 & 82 \\
Loss rate 0.1\,d$^{-1}$ & 38 \\
Loss rate 0.247\,d$^{-1}$ (as modelled) & 36 \\
Loss rate 1.2\,d$^{-1}$ & 36 \\
Loss rate 5\,d$^{-1}$ & 32 \\
Loss rate 13\,d$^{-1}$ & 26 \\}
\newcommand{\DataIssues}{32}
\newcommand{\DataIssuesOpen}{4}
\newcommand{\DataIssuesProvisional}{15}
\newcommand{\DataIssuesResolved}{13}
\newcommand{\AltZoneLoPct}{5}
\newcommand{\AltZoneHiPct}{15}
\newcommand{\EqMatBetween}{0.45}
\newcommand{\EqMatWithin}{0.92}
\newcommand{\EqMatQFiveLo}{2}
\newcommand{\EqMatQFiveHi}{59}
\newcommand{\EqRhoMat}{0.13}
\newcommand{\EqPMat}{0.67}
\newcommand{\EqRhoAge}{0.30}
\newcommand{\EqPAge}{0.30}
\newcommand{\EqRhoHouse}{0.43}
\newcommand{\EqPHouse}{0.13}
\newcommand{\EqRhoRace}{0.02}
\newcommand{\EqPRace}{0.96}
\newcommand{\EqRhoDf}{12}
\newcommand{\EqOwnCount}{4}
\newcommand{\EqDiffCount}{10}
\newcommand{\EqOwnSdLo}{1.04}
\newcommand{\EqOwnSdHi}{1.05}
\newcommand{\EqDiffSdLo}{1.32}
\newcommand{\EqDiffSdHi}{11.66}
\newcommand{\EqOwnMat}{0.00}
\newcommand{\EqDiffMat}{0.31}
\newcommand{\EqFactorThreeSd}{1.10}
\newcommand{\EqFactorThreeDs}{517}
\newcommand{\EqFactorThreeMm}{177}
\newcommand{\EqFactorTwoDs}{1{,}281}
\newcommand{\EqFactorTwoMm}{519}
\newcommand{\EqStart}{14}
\newcommand{\EqRefBudget}{45}
\newcommand{\EqWorstMmFortyFive}{2.24}
\newcommand{\EqBestDsFortyFive}{0.46}
\newcommand{\EqBestMmFortyFive}{0.62}
\newcommand{\EqWorstMmTwoHundred}{1.05}
\newcommand{\EqRatioDsFrom}{30}
\newcommand{\EqRatioMmFrom}{45}
\newcommand{\EqRatioDsLo}{7.2}
\newcommand{\EqRatioDsHi}{8.5}
\newcommand{\EqRatioMmLo}{3.5}
\newcommand{\EqRatioMmHi}{3.8}
\newcommand{\EqCIDsLo}{\ensuremath{-}0.05}
\newcommand{\EqCIDsHi}{0.01}
\newcommand{\EqCIMmLo}{\ensuremath{-}0.19}
\newcommand{\EqCIMmHi}{0.00}
\newcommand{\EqRelaxGapLo}{3}
\newcommand{\EqRelaxGapHi}{7}
\newcommand{\EqRelaxFortyFive}{2.10}
\newcommand{\EqRelaxFourteen}{3.85}
\newcommand{\EqGreedyFourteen}{11.66}
\newcommand{\EqMmTopSites}{WT1420, OK332, WT160}
\newcommand{\EqMmTopDays}{270}
\newcommand{\EqRTwoMaxDays}{200}
\newcommand{\EqMmMaxDays}{519}
\newcommand{\EqRTwoBestRatio}{2.45}
\newcommand{\EqRTwoWorstTwoHundred}{1.81}
\newcommand{\EqRTwoBestTwoHundred}{0.74}
\newcommand{\EqWithinMainPct}{79}
\newcommand{\EqRSqMain}{0.21}
\newcommand{\EqRSqOnm}{0.23}
\newcommand{\EqOnmZones}{14}
\newcommand{\EqOnmMaxMean}{0.97}
\newcommand{\EqRSqOnmThree}{0.32}
\newcommand{\EqRSqOnmTwo}{0.33}
\newcommand{\EqMainMaxMean}{0.96}
\newcommand{\EqStudentDAs}{5}
\newcommand{\EqStudentPeople}{2{,}600}
\newcommand{\EqStudentMedianShare}{12}
\newcommand{\EqStudentZone}{Z03}
\newcommand{\EqStudentZoneShare}{10}
\newcommand{\EqStudentMat}{0.18}
\newcommand{\EqOtherMat}{0.23}
\newcommand{\EqStudentThresholdPct}{35}
\newcommand{\EqTargetTight}{2}
\newcommand{\EqTargetLoose}{3}
\newcommand{\EqRatioTarget}{2}
\newcommand{\EqPoolMinPop}{5{,}000}
\newcommand{\AltOnmSites}{15}
\newcommand{\AltOnmStartRatio}{10.3}
\newcommand{\AltOnmStartWorstZone}{E08}
\newcommand{\AltOnmStartCI}{\ensuremath{-}0.43}
\newcommand{\AltOnmStartRho}{\ensuremath{-}0.05}
\newcommand{\AltOnmStartRhoP}{0.85}
\newcommand{\AltOnmMmFactorThree}{221}
\newcommand{\AltOnmRelaxFortyFive}{2.25}
\newcommand{\AltOnmHotSiteDays}{48}
\newcommand{\AltOnmHotSites}{15}
\newcommand{\AltPoolMmFactorThree}{113}
\newcommand{\AltPoolMmFactorTwo}{358}
\newcommand{\AltPoolRelaxFortyFive}{1.36}
\newcommand{\AltPoolHotSiteDays}{27}
\newcommand{\AltPoolHotSites}{19}
\newcommand{\PoolCandidates}{154}
\newcommand{\PoolDropped}{25}
\newcommand{\PoolPumps}{3}
\newcommand{\PoolFlowMonitors}{16}
\newcommand{\PoolOffRoad}{94}
\newcommand{\PoolSeePct}{80}
\newcommand{\PoolFigSiteDays}{100}
\newcommand{\PoolNoEightyZones}{Z05, Z06, and Z11}
\newcommand{\PoolTopTwoSites}{OK332 and OK48}
\newcommand{\PoolTopTwoPct}{54}
\newcommand{\PoolHotNewSites}{10}
\newcommand{\AltMainRelaxFortyFive}{2.10}
\newcommand{\AltMainStartCI}{\ensuremath{-}0.01}
\newcommand{\AltOnmTopZone}{E09}
\newcommand{\AltOnmTopScore}{0.97}
\newcommand{\AltOnmTopSd}{1.33}
\newcommand{\DetLOD}{1{,}000}
\newcommand{\DetLOQ}{2{,}500}
\newcommand{\DetLODmL}{1.0}
\newcommand{\DetLOQmL}{2.5}
\newcommand{\DetCpMin}{300}
\newcommand{\DetCpMax}{16{,}000}
\newcommand{\DetNRep}{100}
\newcommand{\DetLevelPriorSd}{5}
\newcommand{\DetShedLow}{2\times10^{8}}
\newcommand{\DetShedHigh}{2\times10^{10}}
\newcommand{\DetShedRatio}{100}
\newcommand{\DetRhoLo}{0.72}
\newcommand{\DetRhoHi}{1.22}
\newcommand{\DetPlantDates}{281}
\newcommand{\DetPlantQuant}{96}
\newcommand{\DetPlantQFive}{2{,}700}
\newcommand{\DetPlantMedian}{19{,}400}
\newcommand{\DetHospDates}{111}
\newcommand{\DetHospQuant}{74}
\newcommand{\DetHospDNQ}{13}
\newcommand{\DetHospBelowLOD}{14}
\newcommand{\DetHospMedian}{6{,}900}
\newcommand{\DetAdaptThreeHundredCorrect}{51}
\newcommand{\DetAdaptThousandCorrect}{68}
\newcommand{\DetAdaptNoLimitCorrect}{71}
\newcommand{\DetAllThreeHundredCorrect}{24}
\newcommand{\DetAllThreeHundredND}{86}
\newcommand{\DetAllThousandCorrect}{35}
\newcommand{\DetAllNoLimitCorrect}{37}
\newcommand{\DetAdaptHighLo}{68}
\newcommand{\DetAdaptHighHi}{72}
\newcommand{\DetPrevThousand}{0.3}
\newcommand{\DetPrevHighThousand}{0.003}
\newcommand{\DetHypothesesMillions}{16}
\newcommand{\DetEvidenceText}{all were finite}
\newcommand{\DetLoqAdaptThreeHundredCorrect}{15}
\newcommand{\DetLoqAdaptThousandCorrect}{60}
\newcommand{\DetLoqAdaptTwoThousandCorrect}{70}
\newcommand{\DetLoqAdaptSixteenThousandCorrect}{71}
\newcommand{\KappaAdaptTwoCorrect}{8}
\newcommand{\KappaAdaptTwoInconclusive}{89}
\newcommand{\KappaAdaptTwoWrong}{3}
\newcommand{\KappaAdaptThreeCorrect}{33}
\newcommand{\KappaAdaptTenCorrect}{95}
\newcommand{\KappaAllTwoCorrect}{3}
\newcommand{\KappaAllTenCorrect}{76}
\newcommand{\KappaGreedyTwoCorrect}{0}
\newcommand{\KappaGreedyTenCorrect}{23}
\newcommand{\KappaEightyPct}{6.1}
\newcommand{\KappaBgEightyPct}{8.0}
\newcommand{\KappaTargetPct}{80}
\newcommand{\KappaPlantRiseLo}{1.19}
\newcommand{\KappaPlantRiseHi}{1.35}
\newcommand{\ExZone}{Z09}
\newcommand{\ExSiteDays}{63}
\newcommand{\ExNamedDay}{23}
\newcommand{\ExSeeds}{100}
\newcommand{\ExSeedsNamed}{86}
\newcommand{\AdaptStopPct}{95}
\newcommand{\AdaptStopOdds}{19}
\newcommand{\AdaptKappaList}{2, 3, 5, and 10}
\newcommand{\LagKappaList}{2, 3, 5, 7, and 10}
\newcommand{\AdaptLevelPrecision}{10^{-8}}
\newcommand{\AdaptPTwoPct}{50}
\newcommand{\LocNRep}{1{,}000}
\newcommand{\LocTau}{0.3}
\newcommand{\LocTNu}{3}
\newcommand{\GreedyBudgetPerSite}{3}
\newcommand{\GreedyRidge}{10^{-9}}
\newcommand{\GreedyHotCap}{120}
\newcommand{\WkMorningOne}{4}
\newcommand{\WkMorningTwo}{5}
\newcommand{\WkMorningNamed}{23}
\newcommand{\WkCompositesOne}{3}
\newcommand{\WkLogdetSpreadOne}{0.01}
\newcommand{\WkCompositesTwo}{6}
\newcommand{\WkCompositesNamed}{60}
\newcommand{\WkLogdetSpreadNamed}{0.09}
\newcommand{\WkLowZone}{Z12}
\newcommand{\WkLowP}{2.1}
\newcommand{\WkLowSite}{OS2272}
\newcommand{\WkLowSiteRel}{\ensuremath{-}0.20}
\newcommand{\WkLowShare}{0.86}
\newcommand{\WkLowMisfit}{0.61}
\newcommand{\WkOtherMisfit}{0.03}
\newcommand{\WkHotZone}{Z09}
\newcommand{\WkHotP}{97.0}
\newcommand{\WkHotKappa}{5}
\newcommand{\WkHotMisfit}{39.2}
\newcommand{\WkNextMisfit}{44.4}
\newcommand{\WkCompositeRows}{WT6011 & $0.00$ & each zone 0.05--0.09 \\
OS2272 & $\ensuremath{-}0.20$ & Z12 0.86, Z07 0.12, Z01 0.02 \\
WT2203 & $\ensuremath{-}0.02$ & Z08 0.26, Z10 0.25, Z09 0.25, Z11 0.24 \\}
\newcommand{\WkTermRows}{Z01 & 2 & 0.04 & 7.9 & 2 & 0.13 & 7.9 & 2 & 44.54 & 0.3 \\
Z02 & 2 & 0.03 & 7.9 & 2 & 0.13 & 7.4 & 2 & 45.84 & 0.1 \\
Z03 & 3 & 0.03 & 8.1 & 2 & 0.12 & 8.0 & 2 & 44.74 & 0.3 \\
Z04 & 2 & 0.03 & 7.8 & 2 & 0.13 & 7.3 & 2 & 45.54 & 0.1 \\
Z05 & 3 & 0.03 & 8.0 & 2 & 0.12 & 8.0 & 2 & 44.85 & 0.2 \\
Z06 & 3 & 0.03 & 8.1 & 2 & 0.12 & 8.0 & 2 & 44.62 & 0.3 \\
Z07 & 2 & 0.08 & 6.7 & 2 & 0.14 & 7.8 & 2 & 44.37 & 0.5 \\
Z08 & 2 & 0.03 & 6.7 & 2 & 0.04 & 8.2 & 2 & 45.37 & 0.1 \\
Z09 & 2 & 0.03 & 6.8 & 2 & 0.04 & 8.4 & 5 & 39.19 & 97.0 \\
Z10 & 2 & 0.03 & 6.7 & 2 & 0.04 & 8.3 & 2 & 44.92 & 0.2 \\
Z11 & 2 & 0.03 & 6.9 & 2 & 0.04 & 8.5 & 2 & 44.86 & 0.2 \\
Z12 & 2 & 0.61 & 2.1 & 2 & 0.61 & 2.7 & 2 & 45.46 & 0.1 \\
Z13 & 3 & 0.03 & 8.1 & 2 & 0.34 & 4.6 & 2 & 45.46 & 0.1 \\
Z14 & 3 & 0.03 & 8.2 & 2 & 0.31 & 5.0 & 2 & 44.49 & 0.4 \\}
\newcommand{\AdaptTauCautious}{0.5}
\newcommand{\MisRep}{100}
\newcommand{\MisTauHigh}{0.8}
\newcommand{\MisBiasNonzero}{0.1, 0.2, and 0.3}
\newcommand{\MisTauList}{0.2, 0.3, 0.5, and 0.8}
\newcommand{\MisKappaList}{2, 3, 5, and 10}
\newcommand{\MisBiasList}{0, 0.1, 0.2, and 0.3}
\newcommand{\MisCorrectSEMax}{1.3}
\newcommand{\MisGivenLocSEMax}{4}
\newcommand{\MisTwoTauThreeBiasZeroGivenLoc}{72}
\newcommand{\MisTwoTauThreeBiasZeroInconclusive}{89}
\newcommand{\MisFiveTauThreeBiasZeroCorrect}{71}
\newcommand{\MisFiveTauThreeBiasZeroGivenLoc}{97}
\newcommand{\MisFiveTauThreeBiasOneGivenLoc}{97}
\newcommand{\MisFiveTauThreeBiasTwoGivenLoc}{96}
\newcommand{\MisFiveTauThreeBiasThreeGivenLoc}{92}
\newcommand{\MisTenTauThreeBiasZeroCorrect}{95}
\newcommand{\MisTwoTauFiveBiasZeroGivenLoc}{48}
\newcommand{\MisFiveTauFiveBiasZeroGivenLoc}{91}
\newcommand{\MisTenTauFiveBiasZeroGivenLoc}{97}
\newcommand{\MisTwoTauEightBiasZeroGivenLoc}{24}
\newcommand{\MisTwoTauEightBiasZeroInconclusive}{44}
\newcommand{\MisFiveTauEightBiasZeroGivenLoc}{63}
\newcommand{\MisCFiveTauThreeBiasZeroCorrect}{42}
\newcommand{\MisCTenTauThreeBiasZeroCorrect}{90}
\newcommand{\MisCFiveTauEightBiasZeroGivenLoc}{75}
\newcommand{\MisTableRows}{2 & 0.2 & 0 & 7 & 77 & 120 & 1 & 67 & 120 \\
2 & 0.2 & 0.1 & 9 & 85 & 120 & 1 & 59 & 120 \\
2 & 0.2 & 0.2 & 10 & 73 & 120 & 2 & 56 & 120 \\
2 & 0.2 & 0.3 & 12 & 55 & 120 & 3 & 48 & 120 \\\addlinespace
2 & 0.3 & 0 & 8 & 72 & 120 & 1 & 63 & 120 \\
2 & 0.3 & 0.1 & 10 & 78 & 120 & 2 & 77 & 120 \\
2 & 0.3 & 0.2 & 12 & 67 & 120 & 2 & 53 & 120 \\
2 & 0.3 & 0.3 & 13 & 52 & 120 & 3 & 47 & 120 \\\addlinespace
2 & 0.5 & 0 & 13 & 48 & 120 & 4 & 58 & 120 \\
2 & 0.5 & 0.1 & 13 & 48 & 120 & 4 & 57 & 120 \\
2 & 0.5 & 0.2 & 13 & 41 & 120 & 4 & 49 & 120 \\
2 & 0.5 & 0.3 & 13 & 34 & 120 & 5 & 42 & 120 \\\addlinespace
2 & 0.8 & 0 & 13 & 24 & 99 & 7 & 30 & 120 \\
2 & 0.8 & 0.1 & 13 & 23 & 99 & 8 & 31 & 120 \\
2 & 0.8 & 0.2 & 13 & 23 & 87 & 8 & 28 & 120 \\
2 & 0.8 & 0.3 & 13 & 22 & 81 & 8 & 27 & 120 \\\addlinespace
3 & 0.2 & 0 & 35 & 97 & 120 & 7 & 94 & 120 \\
3 & 0.2 & 0.1 & 36 & 97 & 120 & 6 & 94 & 120 \\
3 & 0.2 & 0.2 & 37 & 92 & 120 & 9 & 88 & 120 \\
3 & 0.2 & 0.3 & 35 & 82 & 120 & 11 & 78 & 120 \\\addlinespace
3 & 0.3 & 0 & 33 & 92 & 120 & 10 & 90 & 120 \\
3 & 0.3 & 0.1 & 33 & 93 & 120 & 10 & 91 & 120 \\
3 & 0.3 & 0.2 & 34 & 89 & 120 & 10 & 82 & 120 \\
3 & 0.3 & 0.3 & 33 & 79 & 120 & 12 & 77 & 120 \\\addlinespace
3 & 0.5 & 0 & 29 & 75 & 120 & 13 & 82 & 120 \\
3 & 0.5 & 0.1 & 30 & 73 & 120 & 15 & 86 & 120 \\
3 & 0.5 & 0.2 & 30 & 67 & 120 & 14 & 74 & 120 \\
3 & 0.5 & 0.3 & 28 & 59 & 120 & 14 & 69 & 120 \\\addlinespace
3 & 0.8 & 0 & 24 & 41 & 87 & 15 & 50 & 120 \\
3 & 0.8 & 0.1 & 26 & 44 & 84 & 16 & 50 & 120 \\
3 & 0.8 & 0.2 & 24 & 40 & 75 & 16 & 50 & 120 \\
3 & 0.8 & 0.3 & 22 & 36 & 69 & 15 & 43 & 120 \\\addlinespace
5 & 0.2 & 0 & 76 & 99 & 57 & 44 & 98 & 120 \\
5 & 0.2 & 0.1 & 73 & 99 & 60 & 43 & 99 & 120 \\
5 & 0.2 & 0.2 & 72 & 97 & 60 & 42 & 97 & 120 \\
5 & 0.2 & 0.3 & 68 & 93 & 63 & 40 & 94 & 120 \\\addlinespace
5 & 0.3 & 0 & 71 & 97 & 63 & 42 & 98 & 120 \\
5 & 0.3 & 0.1 & 70 & 97 & 63 & 42 & 98 & 120 \\
5 & 0.3 & 0.2 & 68 & 96 & 63 & 40 & 96 & 120 \\
5 & 0.3 & 0.3 & 63 & 92 & 69 & 38 & 93 & 120 \\\addlinespace
5 & 0.5 & 0 & 59 & 91 & 69 & 39 & 94 & 120 \\
5 & 0.5 & 0.1 & 59 & 89 & 69 & 38 & 96 & 120 \\
5 & 0.5 & 0.2 & 57 & 86 & 69 & 38 & 93 & 120 \\
5 & 0.5 & 0.3 & 54 & 80 & 63 & 36 & 87 & 120 \\\addlinespace
5 & 0.8 & 0 & 44 & 63 & 57 & 32 & 75 & 120 \\
5 & 0.8 & 0.1 & 42 & 62 & 57 & 32 & 74 & 120 \\
5 & 0.8 & 0.2 & 42 & 60 & 57 & 31 & 72 & 120 \\
5 & 0.8 & 0.3 & 41 & 56 & 54 & 31 & 67 & 120 \\\addlinespace
10 & 0.2 & 0 & 96 & 99 & 30 & 94 & 99 & 39 \\
10 & 0.2 & 0.1 & 96 & 99 & 30 & 93 & 100 & 39 \\
10 & 0.2 & 0.2 & 94 & 99 & 33 & 91 & 99 & 39 \\
10 & 0.2 & 0.3 & 90 & 97 & 32 & 85 & 97 & 39 \\\addlinespace
10 & 0.3 & 0 & 95 & 99 & 33 & 90 & 99 & 39 \\
10 & 0.3 & 0.1 & 94 & 99 & 30 & 89 & 100 & 39 \\
10 & 0.3 & 0.2 & 91 & 98 & 33 & 86 & 99 & 39 \\
10 & 0.3 & 0.3 & 88 & 96 & 33 & 82 & 97 & 42 \\\addlinespace
10 & 0.5 & 0 & 87 & 97 & 33 & 80 & 99 & 44 \\
10 & 0.5 & 0.1 & 86 & 97 & 33 & 79 & 99 & 45 \\
10 & 0.5 & 0.2 & 84 & 96 & 33 & 77 & 98 & 45 \\
10 & 0.5 & 0.3 & 80 & 93 & 33 & 73 & 96 & 45 \\\addlinespace
10 & 0.8 & 0 & 70 & 83 & 36 & 63 & 92 & 54 \\
10 & 0.8 & 0.1 & 70 & 82 & 33 & 62 & 92 & 54 \\
10 & 0.8 & 0.2 & 68 & 80 & 33 & 62 & 90 & 54 \\
10 & 0.8 & 0.3 & 66 & 77 & 33 & 60 & 87 & 54 \\\addlinespace}
\newcommand{\TwoKappaFirstFiveOne}{63}
\newcommand{\TwoKappaSetTenOne}{27}
\newcommand{\TwoKappaFirstFiveTwo}{78}
\newcommand{\TwoKappaSetTenTwo}{73}
\newcommand{\TwoStressNullFalse}{0.1}
\newcommand{\TwoStressPairTen}{74}
\newcommand{\ExMultiZone}{Z09}
\newcommand{\ExMultiSeeds}{100}
\newcommand{\ExMultiSeedsNamed}{79}
\newcommand{\ExMultiSiteDays}{45}
\newcommand{\ExMultiNamedDay}{17}
\newcommand{\TwoMisTauMax}{0.8}
\newcommand{\TwoMisFirstHiLo}{22}
\newcommand{\TwoMisFirstHiHi}{78}
\newcommand{\KSweepList}{1, 2, 3, 4, 6, 8, and 14}
\newcommand{\KSweepMax}{14}
\newcommand{\KSweepCorrectLo}{83}
\newcommand{\KSweepCorrectHi}{88}
\newcommand{\KSweepHeldBestK}{2}
\newcommand{\KSweepHeldBestSiteDays}{63}
\newcommand{\KSweepHeldMaxSiteDays}{150}
\newcommand{\KSweepLagMaxCorrect}{87}
\newcommand{\KSweepLagMaxDays}{11}
\newcommand{\KSweepLagMaxSiteDays}{150}
\newcommand{\KSweepLagFourSiteDays}{75}

\newcommand{\PaperTitle}{Which sewer samples can locate a neighbourhood outbreak? Identifiability and
design of wastewater sampling plans on a city network}
\title{\PaperTitle}

\author{%
  Christopher T. DeGroot\textsuperscript{1}\thanks{Corresponding author: \texttt{christopher.degroot@uwo.ca}} \quad
  Anthony P.\,R. Sherratt\textsuperscript{1} \quad
  Ana C.\ Ruiz Pardo\textsuperscript{2} \\[0.6em]
  {\normalsize \textsuperscript{1}Department of Mechanical and Materials Engineering, Western University, London, ON N6A 5B9, Canada} \\
  {\normalsize \textsuperscript{2}Ivey Business School, Western University, London, ON N6G 0N1, Canada}
}

\date{\today}
\runningheader{Identifiability of wastewater sampling plans on a city network}

\ExternalParts
\begin{document}
\ifbuildpaper
\begin{bibunit}[plainnat]
\maketitle

\begin{abstract}
Wastewater samples from a treatment plant cannot say which neighbourhood a rise in shedding comes from. Here the choice of upstream sampling sites, days, and composite type is treated as experimental design. A hydraulic model of \NetNodes\ nodes covers the \NetPopulation\ people of the Greenway catchment in London, Ontario. In dry weather, the log concentration of a 24\,h composite depends on neighbourhood shedding through representation fractions, and the Fisher information of a plan shows which contrasts it identifies. Plant samples identify none of the \DesignContrasts\ neighbourhood contrasts, and the plant with its arriving sewers at most \DesignPlantMaxRank, on any number of days. With the heavy-tailed errors and persistent neighbourhood differences in the data, a fixed plan of \DesignFullSiteDays\ site-days names a \HotSpotFactor-fold hot spot among \ZoneCount\ neighbourhoods with \AdaptStopPct\,\% confidence in only \FixRobGreedyConfident\,\% of campaigns. Choosing sites adaptively, with a \LagTurnaround-day turnaround, does so in \HeldKTwoCorrect\,\% of campaigns, in a median of \HeldKTwoSiteDays\ site-days, and \HeldKTwoGivenLoc\,\% of its names are right. Two- or three-fold hot spots are named in at most \KappaAdaptThreeCorrect\,\% of campaigns. These results assume that the persistent differences have a standard deviation of \AdaptTau\ on the log scale, an assumed value, since no data yet measure it. If it is \MisTauHigh, only \MisFiveTauEightBiasZeroGivenLoc\,\% of names are right. Designing for the worst-estimated neighbourhood brings every one within a factor of \EqTargetLoose\ in \EqFactorThreeMm\ site-days instead of \EqFactorThreeDs. Measured log standard deviations are \NoisePlantSigmaTwoPost\ at the plant and \NoiseHospSigmaTwoPost\ upstream. 
\end{abstract}

\section*{Highlights}
\begin{itemize}\setlength\itemsep{1pt}
  \item Plant samples cannot locate a neighbourhood hot spot, however many days are taken
  \item Adaptive sampling with held composites beats fixed plans at naming the hot zone
  \item Two- or three-fold hot spots are named in at most \KappaAdaptThreeCorrect\,\% of campaigns
  \item Names fail if ordinary differences between neighbourhoods are underestimated
  \item Zones without their own site are estimated worst, whatever their marginalization
\end{itemize}

\section*{Graphical abstract}
\begin{center}
\includegraphics[width=\linewidth]{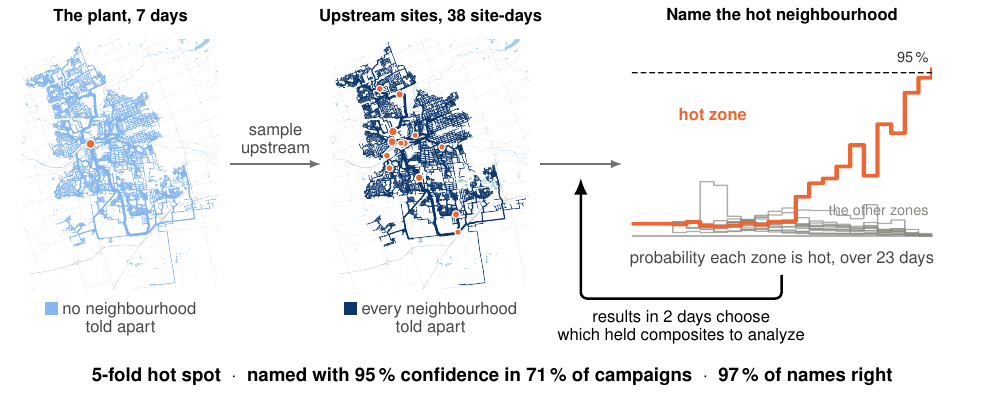}
\end{center}

\section{Introduction}
\label{sec:intro}

Wastewater surveillance measures biomarkers in sewage to follow trends in the population that produced them, most often for viral infections such as SARS-CoV-2 \citep{daoust2024}. Most programs sample the influent of a wastewater treatment plant, so a single sample pools the stool of tens or hundreds of thousands of people, making sampling inexpensive per person served. The same pooling is a limitation, since a plant sample reports one value for the whole catchment and cannot say where within it a change in shedding comes from. Public health action is local, so the location of a rise matters as much as its size.

Whether a plant composite represents every part of its catchment equally is unsettled. In Reno--Sparks, the plant influent tracked the upstream sites nearest to it and missed surges at the most distant ones, which \citet{haak2022} read as a spatial bias of plant data. \citet{wiesnerfriedman2023} estimated a 90\,\% loss of the crAssphage signal after about 10\,h of travel in sewers. Laboratory decay rates of SARS-CoV-2 RNA, in contrast, imply little loss over a few hours in sewers \citep{ahmed2020, mercier2025}, or up to about a third over half a day \citep{guo2023}.

Sampling upstream in the sewer network recovers some of the spatial information that the plant loses. Cities have run sub-sewershed programs containing five to several dozen upstream sites, for example in Lincoln \citep{barrios2021}, Toronto \citep{oswald2025}, Reno--Sparks \citep{haak2022}, Louisville \citep{yeager2021}, Atlanta \citep{wang2023}, Seattle \citep{saingam2024}, and Boston \citep{cowger2025}. Their sites were chosen by heuristics, such as one per postal area or just upstream of the junctions of larger sewers \citep{haak2022, barrios2021, yeager2021}, and even the most detailed protocol said which sewers to sample but not how many \citep{yeager2021}. In Hong Kong and Shenzhen, the sites kept when programs were reduced were those that preserved the city-wide trend \citep{lo2025, zheng2026}, a criterion that does not protect the ability to locate a rise. How many sites a program needs, where to put them, and on how many days to sample them are therefore rarely asked as quantitative questions (Supplementary Information (SI) Section~\ref{si:priorwork}), and the answer depends on the noise of a composite, which is seldom measured upstream and at the plant in one laboratory over the same period.

Models of transport in sewers have been used to predict a signal, not to design a plan. Hydraulic models with first-order decay show that 24\,h composites track infection far better than grab samples, but at a single outlet \citep{mccall2017, konig2023, ban2025}. Statistical models of surveillance data take the sites as given and disaggregate plant data to small areas by population share \citep{torres2026} or smooth across plants by map distance \citep{li2023spatial}. In drinking-water networks, backward (adjoint) runs give the sensitivity of each sensor reading to a release at every node and time \citep{wagner2015}. The same linear operator from sources to samples can be built for a sewer network, but, to the authors' knowledge, it has not been used to ask which differences between neighbourhoods a set of wastewater samples can identify.

Studies of sampler placement have posed the question with other objectives. Some place sites to cover the network or to divide it into equal parts \citep{calle2021, kim2022}, some maximize the chance of detecting a source \citep{gkatzioura2023, banik2017}, and others use an information measure from optimal experimental design \citep{atkinson2007}, which chooses the conditions of an experiment to make its estimates as precise as possible \citep{banik2015, yao2024, crowley2025, salem2024}. Two findings recur: (i) sites far downstream see more of the network but separate sources less precisely \citep{yao2024, salem2024, wang2023}, and (ii) sites nested on one flow path are treated as overlap \citep{calle2021} or avoided because a positive at both cannot be attributed \citep{wang2023}. Yet the difference between two nested composites carries the shedding of the area between them.

A parallel line of work searches the network adaptively, choosing each sample from the results so far, which experimental design calls a sequential design \citep{atkinson2007}. For SARS-CoV-2, \citet{larson2020}, \citet{nourinejad2021}, and \citet{calle2021} bisect the sewer tree one maintenance hole at a time to find a first case or a hot spot, and for antibiotic-resistance genes \citet{yao2025} eliminate sub-catchments by Bayes' rule to find one main source. These searches seek a single source with a test that is binary or nearly free of noise, its result known before the next choice. Locating a rise in shedding across a city is a different problem, because shedding comes from every neighbourhood at once, neighbourhoods differ even when none is hot, composites are noisy, and the laboratory reports days later.

Equity has entered wastewater surveillance through the choice and description of sites, for example by over-sampling neighbourhoods underserved by clinical testing or describing sites by the income of the areas they drain \citep{yeager2021, saingam2024, cowger2025}, and a recent review frames inference below the scale of the plant as an equity question \citep{cuadros2026}. How upstream data are analyzed can itself be unequal. In Roxbury and Dorchester, two Boston neighbourhoods of higher social vulnerability than the rest of the city, alert levels set separately for each site reached the top level 28 and 31 days later than alert levels on one scale shared by all sites \citep{cowger2025}. To the authors' knowledge, no design study has asked whether the sewer network itself makes a plan's precision uneven across neighbourhoods.

The parts of the problem have therefore been studied separately (Table~\ref{tab:intro-lit}), and no study in the table has more than two of its features in full. \citet{impalli2025} call the balance between the number of sites and the sampling frequency a crucial gap, and \citet{cuadros2026} name sub-sewershed inference under network aggregation as unresolved.

\begin{table}[htbp]
\centering
\small
\caption{Prior work on choosing sampling sites or locating sources in sewer and water networks, by the features that a plan for locating shedding needs. $\bullet$, the feature is part of the study; $\circ$, in part; --, absent. \textit{Noise}, a statistical model of measurement error. \textit{Transport}, flow or travel through the network. \textit{Distributed}, sources in every area at once rather than one point source. \textit{Days}, repeat samples or sampling frequency as a design variable. \textit{Identifiability}, a test of whether the samples can separate the unknowns at all. \textit{Adaptive}, each sample chosen from earlier results. \textit{Even}, the evenness of precision across areas as a design goal. SI Section~\ref{si:litratings} explains each rating.}
\label{tab:intro-lit}
\footnotesize
\setlength{\tabcolsep}{3pt}
\begin{tabular}{@{}>{\raggedright\arraybackslash}p{3.1cm}>{\raggedright\arraybackslash}p{3.9cm}ccccccc@{}}
\toprule
Study & Objective & Noise & Transport & Distrib. & Days & Identif. & Adaptive & Even \\
\midrule
\citet{calle2021} & Coverage; binary search & -- & -- & $\circ$ & -- & -- & $\bullet$ & $\circ$ \\
\citet{kim2022} & Equal monitored areas; zoom-in & -- & -- & -- & -- & -- & $\circ$ & $\circ$ \\
\citet{larson2020} & Binary search of the sewer tree & -- & -- & $\circ$ & -- & -- & $\bullet$ & -- \\
\citet{nourinejad2021} & Sensor placement for binary search & -- & -- & $\circ$ & -- & -- & $\bullet$ & $\circ$ \\
\citet{gkatzioura2023} & Detection & -- & $\bullet$ & -- & -- & -- & -- & -- \\
\citet{banik2017} & Detection; entropy & -- & $\bullet$ & -- & -- & -- & -- & -- \\
\citet{banik2015} & Joint entropy & -- & $\bullet$ & -- & -- & -- & -- & -- \\
\citet{yao2024} & Entropy of detects & -- & $\circ$ & -- & -- & -- & -- & -- \\
\citet{yao2025} & Entropy; Bayesian elimination & $\circ$ & $\circ$ & -- & -- & -- & $\bullet$ & -- \\
\citet{salem2024} & Accuracy of an inverse model & -- & $\bullet$ & $\circ$ & -- & -- & -- & -- \\
\citet{crowley2025} & Mutual information on the hydraulic state & $\bullet$ & $\circ$ & -- & -- & -- & -- & -- \\
\citet{yang2024} & Bayesian inversion, point sources & $\bullet$ & $\bullet$ & $\circ$ & -- & $\circ$ & $\circ$ & -- \\
\citet{wagner2015} & Adjoint inversion, point source & $\bullet$ & $\bullet$ & -- & -- & -- & -- & -- \\
\citet{xie2015} & D-optimal, decay coefficients & $\circ$ & $\bullet$ & -- & -- & $\bullet$ & -- & -- \\
\citet{khorshidi2018} & Value of information and transinformation & -- & $\bullet$ & $\circ$ & -- & -- & -- & -- \\
\citet{torres2026} & Disaggregation of plant data & $\bullet$ & -- & $\bullet$ & -- & -- & -- & -- \\
\citet{impalli2025} & Expected cost, sampling frequency & $\circ$ & -- & -- & $\bullet$ & -- & -- & -- \\
\midrule
This study & Fisher information; probability of naming the hot zone & $\bullet$ & $\bullet$ & $\bullet$ & $\bullet$ & $\bullet$ & $\bullet$ & $\bullet$ \\
\bottomrule
\end{tabular}
\end{table}

This study treats the choice of upstream sites and sampling days as an experimental design on the Greenway catchment in London, Ontario, in dry weather, divided into zones that each drain through one sewer. It asks (i) what plant samples, with and without the sewers arriving at the plant, can tell about where shedding rises; (ii) how many upstream site-days a fixed plan needs to name a hot zone, and how much adaptive sampling with held composites saves; (iii) how far these answers depend on the noise of a composite and on the differences between zones that the analysis must assume; and (iv) whether a plan's precision falls evenly across neighbourhoods of different marginalization.

\section{Methods}
\label{sec:methods}

Fig.~\ref{fig:workflow} shows the workflow, from the City's open data to a Storm Water Management Model (SWMM), the transport of the biomarker, and the evaluation of sampling plans. The details of these methods are given in the sections to follow. The abbreviations and symbols used in the paper are listed in SI Section~\ref{si:nomenclature}.

\begin{figure}[htbp]
  \centering
  \begin{tikzpicture}[
      node distance=6mm and 14mm,
      box/.style={draw, rounded corners, align=center, inner sep=4pt,
                  font=\small, fill=blue!4, text width=40mm},
      stat/.style={draw, rounded corners, align=center, inner sep=4pt,
                   font=\small, fill=green!8, text width=40mm},
      io/.style={draw, dashed, rounded corners, align=center, inner sep=4pt,
                 font=\small, fill=gray!8, text width=38mm},
      reg/.style={draw, rounded corners, align=center, inner sep=4pt,
                  font=\small, fill=orange!22, text width=34mm},
      arr/.style={->, >=latex, semithick},
      aux/.style={->, >=latex, semithick, densely dashed, gray!60!black},
      lbl/.style={font=\footnotesize, fill=white, inner sep=1.2pt},
      halo/.style={preaction={draw, white, line width=3pt, -}},
    ]
    \node[box] (sb) {\texttt{swmmbuilder}\\[-1pt]{\footnotesize select built sanitary pipes;}\\[-2pt]{\footnotesize split reused IDs, merge nodes;}\\[-2pt]{\footnotesize extract the catchment;}\\[-2pt]{\footnotesize fill and flag gaps;}\\[-2pt]{\footnotesize allocate population;}\\[-2pt]{\footnotesize pumps and loading}};
    \node[box, below=9mm of sb] (swmm) {SWMM, dynamic wave\\[-1pt]{\footnotesize three dry days; day 3 kept}};
    \node[box, below=of swmm] (op) {Transport operator $G(k)$\\[-1pt]{\footnotesize parcels tracked on the flows;}\\[-2pt]{\footnotesize splits by flow; decay $e^{-k t_{\mathrm{tr}}}$}};
    \node[box, below=of op] (w) {Representation fractions $W$\\[-1pt]{\footnotesize zone shares in each}\\[-2pt]{\footnotesize 24\,h composite}};
    \node[stat, below=of w] (fi) {Fisher information\\[-2pt]of a fixed plan\\[-1pt]{\footnotesize rank; $D_s$; hot-spot separation}};
    \node[stat, below=of fi] (plan) {Sampling plan\\[-1pt]{\footnotesize sites $\times$ days,}\\[-2pt]{\footnotesize fixed or adaptive}};
    \node[io, left=of sb.north west, anchor=north east] (gis) {City open data\\[-1pt]{\footnotesize pipes and drain connections,}\\[-2pt]{\footnotesize maintenance holes, stations,}\\[-2pt]{\footnotesize outfalls; zoning areas}};
    \node[io, below=4mm of gis] (pop) {Census population\\[-1pt]{\footnotesize 2021 dissemination blocks}};
    \node[io, below=4mm of pop] (plant) {Plant flow and rainfall\\[-1pt]{\footnotesize dry days of the plant}\\[-2pt]{\footnotesize summaries}};
    \node[reg, right=of sb] (reg) {Data cleaning and\\[-2pt]verification\\[-1pt]{\footnotesize fills and assumptions in a}\\[-2pt]{\footnotesize register (Table~\ref{tab:si-dataissues}),}\\[-2pt]{\footnotesize each with its status}};
    \node[io, right=of w] (zones) {Shedding zones\\[-1pt]{\footnotesize areas draining to cut nodes;}\\[-2pt]{\footnotesize ON-Marg alternative}};
    \node[io, right=of fi] (onmarg) {ON-Marg 2021\\[-1pt]{\footnotesize DA marginalization}\\[-2pt]{\footnotesize scores}};
    \node[stat, right=of plan, text width=38mm] (equity) {Equity of precision\\[-1pt]{\footnotesize zone precision by score;}\\[-2pt]{\footnotesize fair (minimax) plan}};
    \node[io, left=of w] (odm) {Monitoring composites\\[-1pt]{\footnotesize Greenway, hospital, and}\\[-2pt]{\footnotesize other plants, 2020--2024}};
    \node[stat, left=of fi, text width=38mm] (noise) {Noise model\\[-1pt]{\footnotesize variance components;}\\[-2pt]{\footnotesize heavy tails}};
    \node[stat, left=of plan, text width=38mm] (adapt) {Adaptive campaigns\\[-1pt]{\footnotesize daily site choice;}\\[-2pt]{\footnotesize laboratory limits}};

    \draw[arr] ([yshift=-3mm]w.west) -- ++(-5mm,0) |- ([yshift=3mm]adapt.east);
    \draw[arr] (gis.east) -- (gis.east -| sb.west);
    \draw[arr] (pop.east) -- (pop.east -| sb.west);
    \draw[arr] (sb) -- (swmm);
    \draw[aux] (plant) -- (swmm) node[lbl, midway, above] {calibrate};
    \draw[aux] (swmm.east) -- ++(5mm,0) |- ([yshift=-12mm]sb.east) node[lbl, pos=0.25, right] {$Q_{\mathrm{I}}$, $Q_{\mathrm{N}}$};
    \draw[arr] (swmm) -- (op) node[lbl, midway, right=1mm] {$Q(t)$, $v(t)$};
    \draw[arr] (op) -- (w);
    \draw[arr] (w) -- (fi);
    \draw[arr] (fi) -- (plan);
    \draw[arr] (zones) -- (w);
    \draw[arr, halo] (noise) -- (fi);
    \draw[arr] (noise) -- (adapt);
    \draw[arr] (adapt) -- (plan);
    \draw[arr] (odm) -- (noise);
    \draw[arr] (onmarg) -- (equity);
    \draw[aux] (onmarg) -- (zones) node[lbl, midway, right] {cuts};
    \draw[arr] (fi) -- (equity);
    \draw[arr] (equity) -- (plan);
    \draw[aux] ([yshift=4mm]sb.east) -- ([yshift=4mm]sb.east -| reg.west) node[lbl, midway, above] {gaps};
    \draw[aux] ([yshift=-4mm]sb.east -| reg.west) -- ([yshift=-4mm]sb.east) node[lbl, midway, below] {fills};
  \end{tikzpicture}
  \caption{Workflow, from the City's open data to the sampling plans. Dashed boxes are data, blue boxes build the model, green boxes are the statistical design, and the orange box is the register of data issues (SI Section~\ref{si:dataissues}). Dashed arrows are the calibration, the fills of the register, and the cuts of the alternative zoning. $Q_{\mathrm{I}}$ and $Q_{\mathrm{N}}$ are the calibrated infiltration and non-residential flow, and $Q(t)$ and $v(t)$ the flow and velocity of each link.}
  \label{fig:workflow}
\end{figure}
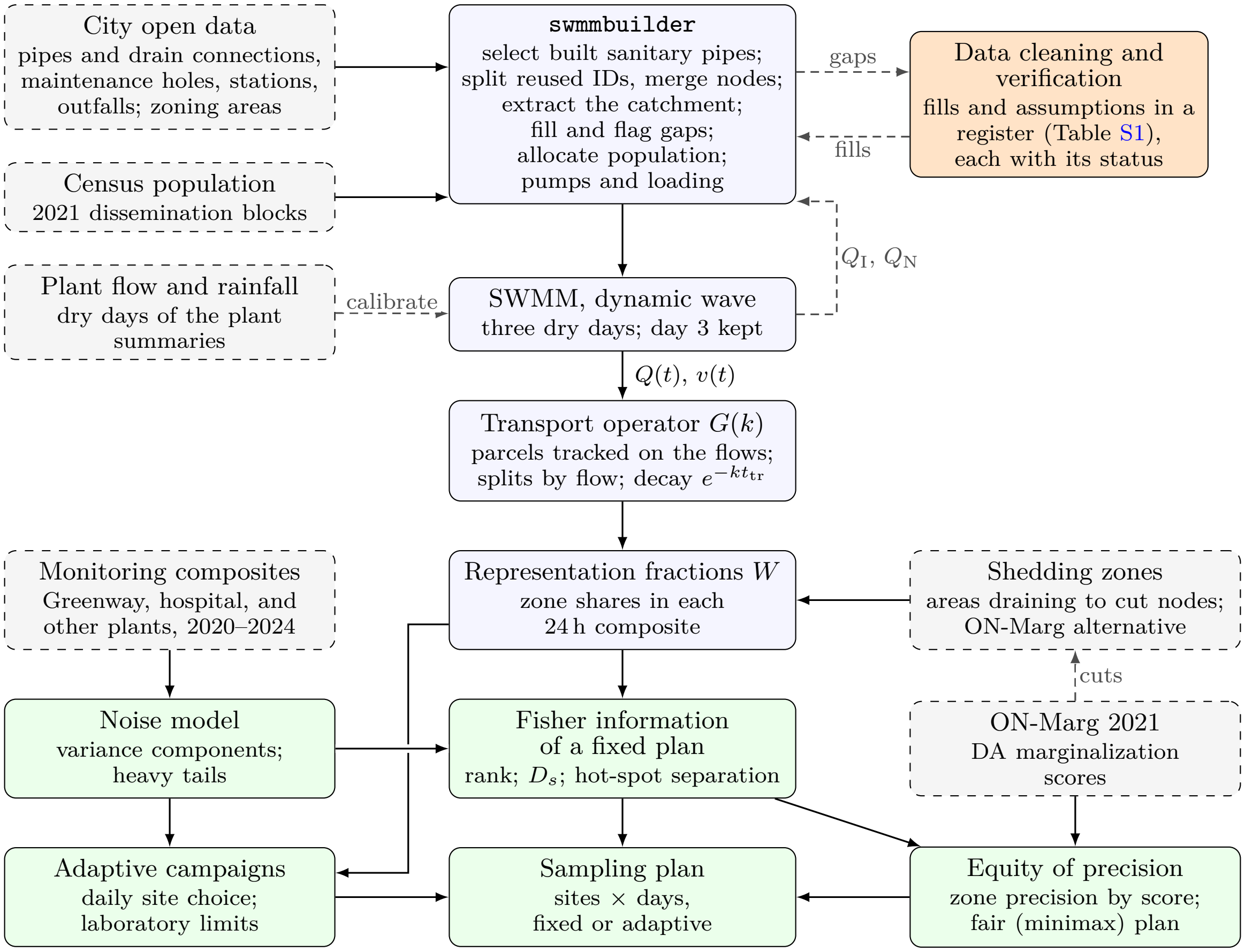

\subsection{Catchment and data}
\label{sec:methods-catchment}\label{sec:methods-monitoring}\label{sec:methods-noise}

The Greenway Wastewater Treatment Plant is the largest of the five treatment plants in London, Ontario, and treats about 60\,\% of the city's wastewater \citep{london2021greenway}. The City of London's open data give the sanitary pipes, maintenance holes, pumping stations, and zoning areas \citep{londonopendata}, and the 2021 census gives the population of the dissemination blocks (DBs) \citep{statcan2022gaf} and of the larger dissemination areas (DAs) \citep{statcan2022census}. SI Section~\ref{si:data} gives these and the other data sets, among them the 2021 Ontario Marginalization Index (ON-Marg) \citep{onmarg2023}, lidar elevations \citep{nrcan2026hrdem}, and weather records \citep{eccc2026climate}. The monitoring data are the 24\,h composites collected by the authors' group from December 2020 to August 2024 at the plant, at a sewershed sampler at Victoria Hospital, and at \NoiseOtherPlants\ other plants in Southwestern Ontario, measured for the SARS-CoV-2 N1 and N2 gene targets and for pepper mild mottle virus (PMMoV), a plant virus shed by most people that marks the human fecal content of a sample. The noise of a composite, which sets $\sigma_s$ in the design, is estimated from the plant and hospital composites, split into day-to-day, replicate, and quantitative polymerase chain reaction (qPCR) parts about a running trend (SI Section~\ref{si:noise}).

\subsection{Hydraulic network model}
\label{sec:methods-network}

\label{sec:methods-network-build}

The network model is built from the City's open data with \texttt{swmmbuilder} \citep{swmmbuilder}, an open-source Python package that converts municipal sewer layers into a SWMM input file \citep{rossman2022manual}. The Greenway catchment has \NetNodes\ nodes and \NetPipes\ pipes, with \NetSplits\ flow splits, \NetCycles\ cycles, and \NetForceMainPipes\ force-main pipes. The open data needed \DataIssues\ corrections to give a connected and plausible network (SI Sections~\ref{si:network} and~\ref{si:dataissues}). Each of the \NetPumps\ pumping stations is taken as an ideal pump, which passes its inflow without storage, and SWMM is run with dynamic-wave routing for three days of repeating dry-weather loading, of which the third is analyzed.

\label{sec:methods-population}

The number of people connected to each sewer is estimated from the 2021 census DBs, each representing roughly a city block, which are shared among the built gravity sanitary pipes within \BlockPipeDistance\,m of the DB, in proportion to their private drain connection counts, and placed at each pipe's upstream node. This places \NetPopulation\ people at \NetLoadedNodes\ nodes that drain to the Greenway plant (SI Section~\ref{si:network}).

\label{sec:methods-loading}\label{sec:methods-plantflow}\label{sec:methods-calibration}

Residential flow is taken as \LitresPerCapita\,L per person per day, the average residential use of drinking water in Ontario in 2024 \citep{statcan2026water}, following an hourly household pattern \citep{abubakar2021}. Non-residential flow enters in the City's commercial, institutional, and industrial zones and is taken to carry no biomarker, and flows from outside the catchment are omitted (SI Sections~\ref{si:network} and~\ref{si:diurnal}). Groundwater infiltration and the total non-residential flow are not measured, so both are calibrated to the plant's median dry-day flow and its lowest daily rate relative to the mean, by the minimum night-flow method \citep{epa2014ii} (SI Sections~\ref{si:dryweather} and~\ref{si:calibration}).

\subsection{Biomarker sources and transport}
\label{sec:methods-transport}\label{sec:methods-transport-model}\label{sec:methods-operator}\label{sec:methods-zones}\label{sec:methods-source}

The catchment is divided into $N_{\mathrm{zones}}$ zones whose shedding is to be told apart. Each zone is the area draining to a cut node less any zones above it, and a cut node must be one that could be sampled, a pumping station or a maintenance hole without a drop structure (SI Section~\ref{si:cutnodes}). The \PlantArrivingSewers\ sewers that arrive at the plant, and a pumping station whose force main reaches the plant with no other inflow, are cut where they arrive and divided on their own. At \NetSplits\ nodes the flow divides between two or more pipes. For drawing the zones only, each such node is assigned to the pipe that carries the most flow in the hydraulic model, so that every node drains along a single path to the plant and the network of each arriving sewer becomes a tree. The transport model keeps the real splits, so flow that leaves a zone by a smaller pipe is still counted in the representation fractions (Section~\ref{sec:methods-observation}). The cuts make the zone populations as nearly equal as the network allows, by minimizing the difference between the largest and the smallest zone, the most uniform partition of \citet{lucertini1993}, found here by dynamic programming (SI Section~\ref{si:zoning}).

The source at node $n$ is the biomarker shed by the people allocated to it,
\begin{equation}
  R_n(t) = \lambda\, f_{z(n)}\, P_n\, g(t),
  \label{eq:source}
\end{equation}
where $P_n$ is the population at the node, $g(t)$ the diurnal pattern of household water use with a mean of one, $\lambda$ a shedding rate per person, and $f_{z(n)}$ the shedding factor of the node's zone, one when shedding is uniform.

The biomarker is treated as a dissolved tracer that moves with the time-varying flow, without dispersion, decays at a first-order rate $k$, and mixes completely where flows join. Advection, decay, and mixing are all linear in the mass released, so the concentration at a site is the sum of the contributions of every release, at every node and time, through an operator computed once from the hydraulics (\citealp{shang2002}; SI Section~\ref{si:operator}). The decay rate of SARS-CoV-2 RNA is $k = k_{20}\,\theta^{T_{\mathrm{w}}-20}$ with $k_{20}=\KRefRNA$\,d$^{-1}$ and $\theta=\ThetaRNA$ at a sewer temperature $T_{\mathrm{w}}$ of \SewerTemp\,\textdegree{}C. The rate is the pooled estimate of \citet{guo2023}, and the temperature coefficient lies in the range reported by \citet{ahmed2020} and \citet{mccall2022}.

\subsection{Observation model, inference, and sampling design}
\label{sec:methods-sampling}

\subsubsection{Composite observations}
\label{sec:methods-observation}

A 24\,h composite $c$ at site $s$ is time-proportional, as they are in the collected data, and measures the mean concentration over the day $T$ as
\begin{equation}
  \bar C_c = \frac{1}{T}\int_T C_s\,\mathrm{d}t
          = \sum_{z'} f_{z'}\, C_{s,z'}(k),
  \label{eq:composite}
\end{equation}
where $C_{s,z}(k)$ is the daily mean concentration that zone $z$ alone gives at site $s$ with $f_z=1$, from the transport operator (SI Eq.~\ref{eq:operator}). It depends on the decay rate $k$ through the travel times from the zone to the site. The measurement error is taken to be multiplicative, as for qPCR and concentration steps, so the log of the measured value is modelled as normal,
\begin{equation}
  y_c = \ln \bar C_c + \varepsilon_c, \qquad \varepsilon_c \sim \mathcal{N}(0, \sigma_s^2),
  \label{eq:obs}
\end{equation}
with errors independent between composites and a standard deviation $\sigma_s$ that depends on the site $s$. From the monitoring data, $\sigma_s=\SigmaPlant$ at the plant and its arriving sewers and $\sigma_s=\SigmaUpstream$ at upstream sites (SI Section~\ref{si:noise}). Plans are designed with the normal error of Eq.~\eqref{eq:obs}, and the posterior of Section~\ref{sec:methods-scoring} replaces it with the heavier-tailed error that the monitoring data show.

The sensitivity of the log composite to the log shedding factor of a zone is its representation fraction,
\begin{equation}
  W_{s,z} = \frac{\partial \ln \bar C_c}{\partial \ln f_z} = \frac{f_z}{\bar C_c}\,\frac{\partial \bar C_c}{\partial f_z} = \frac{f_z\, C_{s,z}}{\sum_{z'} f_{z'}\, C_{s,z'}},
  \label{eq:representation}
\end{equation}
the share of the composite's biomarker that comes from zone $z$. The fractions of a composite sum to one and are evaluated at uniform shedding.

\subsubsection{Contrasts and nuisance parameters}
\label{sec:methods-contrasts}

Only differences between zones can be learned from the samples, because anything that multiplies the shedding of every zone, such as the prevalence or the shedding rate per person $\lambda$, multiplies every concentration alike, so neither needs a value. The log shedding rates of the zones are therefore split into an overall level $m$ and contrasts $\boldsymbol{\beta}$ between zones,
\begin{equation}
  \ln\lambda\,\mathbf{1} + \ln\mathbf{f} = m\mathbf{1} + \mathbf{H}\boldsymbol{\beta},
  \label{eq:contrasts}
\end{equation}
where $\mathbf{1}$ is a vector of ones and the columns of $\mathbf{H}$ are $N_{\mathrm{zones}}-1$ orthonormal directions that each sum to zero across the zones, so that every contrast is on the same scale and $\boldsymbol{\beta}=\mathbf{0}$ under uniform shedding. The contrasts are what a plan should estimate. The level and the decay rate $k$ are nuisance parameters, estimated with the contrasts but not of interest. The decay rate changes the signal only through the travel times (SI Section~\ref{si:schur}), and it is given a log-normal prior that spans a factor of \KPriorFactor\ either way, the reported range of decay rates \citep{burnet2023, ahmed2020, guo2023, li2023}.

\subsubsection{Information before sampling}
\label{sec:methods-design}\label{sec:methods-measures}\label{sec:methods-greedy}

A plan sets the number of days, $n_s$, at each candidate site, and its effort is counted in site-days, each one 24\,h composite collected at one site and analyzed. Before any sample is taken, plans are compared by their Fisher information, which measures how closely a plan's composites, given their noise, can fix the unknowns. Because the hydraulics repeat from day to day, every composite at a site adds the same information, weighted by the inverse of the site's noise variance. The shedding of the zones is also taken as steady over the plan, so a fixed plan is only a count of days at each site, and its days may be consecutive, spread out, or sampled in parallel at several sites. The information left for the contrasts once the nuisance parameters are estimated is the Schur complement $\mathbf{S}$, and its inverse is the smallest covariance of the contrasts that any unbiased analysis of the plan can reach, the Cram\'er--Rao bound (SI Section~\ref{si:schur}).

A contrast is identified if the plan's sites could fix it given enough days, however noisy each composite. The number of identified contrasts is the rank of $\mathbf{S}$, which depends on which sites are sampled but not on how often or how noisily, because repeat days and noise only scale the information a site adds. When every contrast is identified, the standard deviation of zone $z$'s log shedding factor relative to the mean of the zones is the square root of the $z$-th diagonal entry of $\mathbf{H}\mathbf{S}^{-1}\mathbf{H}^\top$, and the $D_s$ criterion, $\ln\det\mathbf{S}$, condenses the precision of all the contrasts into one number \citep{atkinson2007}.

For a hot spot, hypothesis $i$ has zone $i$ shedding $\kappa$ times as much as the others, which raises the log composite at site $s$ by $Y_{s,i} = \ln\left(1 + (\kappa-1)W_{s,i}\right)$. The level is unknown, so hypotheses $i$ and $j$ are told apart only by the pattern of $\Delta_s = Y_{s,i} - Y_{s,j}$ across the sites, and their separation is
\begin{equation}
  \delta_{ij}^2 = \sum_s \omega_s \Delta_s^2 - \frac{\left(\sum_s \omega_s \Delta_s\right)^2}{\sum_s \omega_s},
  \qquad \omega_s = \frac{n_s}{\sigma_s^2},
  \label{eq:separation}
\end{equation}
the size of that pattern in units of the noise once its weighted mean is removed. Two zones are taken as distinguishable when $\delta_{ij}\ge \SepThreshold$, a chosen threshold at which they are still confused about \SepConfusePct\,\% of the time, the normal probability $\Phi(-\delta_{ij}/2)$. The design uses $\kappa=\HotSpotFactor$, a strong, early local outbreak (SI Section~\ref{si:kappa}), and the results are also given as a function of $\kappa$.

Plans are built by a greedy search, as in sensor placement for sewers and water networks \citep{banik2017, yao2024, crowley2025}. Starting from one day at the plant, each step adds the site-day that most improves the plan, and earlier choices are not revisited. The precision plan maximizes, at each step, the number of identified contrasts and then $D_s$. The separation plan maximizes the number of zone pairs separated (SI Section~\ref{si:greedy}). SI Section~\ref{si:alternatives} checks the greedy search against the exact optimum of a relaxed problem.

\subsubsection{Naming hot zones from the composites}
\label{sec:methods-scoring}\label{sec:methods-posterior}

Once composites are measured, the probability that each zone is hot is found by Bayes' rule over a set of hypotheses. Each hypothesis $h$ names a set $\mathcal{G}_h$ of hot zones and a hot-spot factor $\kappa_h$ from \AdaptKappaList, since the strength of a real hot spot is not known. The analysis allows each zone on its own, and so assumes there is exactly one hot spot. SI Section~\ref{si:two-zone} gives an analysis that also allows two.

Under hypothesis $h$, the observation model of Eq.~\eqref{eq:obs} is written with $\ln\bar C_c$ split into a city-wide level, the pattern the hypothesis predicts, and persistent backgrounds of the zones, and with the normal error $\varepsilon_c$ replaced by a heavier-tailed error $e_c$,
\begin{equation}
  y_c = \mu + Y_{s,h} + \sum_z \hat W_{h,s,z}\, u_z + e_c.
  \label{eq:post-obs}
\end{equation}
The level $\mu$ absorbs the shedding rate per person $\lambda$ and the prevalence, like $m$ in Eq.~\eqref{eq:contrasts}, but is measured from the zones that $h$ leaves at one. The pattern $Y_{s,h} = \ln\sum_z W_{s,z}f_{h,z}$ is what the hypothesis predicts, with $f_{h,z}$, the shedding factor of zone $z$ under $h$, equal to $\kappa_h$ in the hot zones $\mathcal{G}_h$ and one elsewhere. The background $u_z$ allows for the ordinary differences between zones when no zone is hot. It is the amount by which zone $z$'s log shedding factor differs from the level, normal with standard deviation $\tau=\AdaptTau$ across the zones, an assumed value because no data yet measure it. It is fixed for the whole campaign and reaches site $s$ in proportion to the zone's representation fraction there under $h$, $\hat W_{h,s,z}$. Because it does not change from day to day, repeat days do not average it out, and a site that reads high can be explained by a zone that always runs a little high rather than by a hot spot. The error $e_c$ is Student-$t$ with $\nu_s$ degrees of freedom, \AdaptNuPlant\ at the plant and \AdaptNuUp\ upstream (SI Section~\ref{si:noise-tails}), scaled to the same median absolute deviation as $\varepsilon_c$, so that one wild composite can be put down to an outlier rather than to a hot zone.

The level and the backgrounds are not known, so the evidence for $h$ averages the probability of the measured composites $\mathbf{y}$ over all their values, weighted by their priors,
\begin{equation}
  p(\mathbf{y}\mid h) = \int p(\mathbf{y}\mid h, \mu, \mathbf{u})\, p(\mathbf{u})\, \mathrm{d}\mu\, \mathrm{d}\mathbf{u},
  \label{eq:evidence}
\end{equation}
where $p(\mathbf{y}\mid h,\mu,\mathbf{u})$ is the product of the Student-$t$ densities of the residuals of Eq.~\eqref{eq:post-obs}. The evidence therefore depends on the hypothesis and on the spread $\tau$ assumed for the backgrounds, but not on any particular values of $\mu$ or $\mathbf{u}$, which never need to be estimated. Averaging, rather than taking the best-fitting values, penalizes a hypothesis that fits only if one or more zones happen to run high. The level has a flat prior, so only the pattern across the sites counts, and the integral is evaluated by Laplace's approximation (SI Section~\ref{si:posterior}). Bayes' rule then gives
\begin{equation}
  p_h = \frac{\pi_h\, p(\mathbf{y}\mid h)}{\sum_{h'} \pi_{h'}\, p(\mathbf{y}\mid h')},
  \qquad
  P_z = \sum_{h:\, z \in \mathcal{G}_h} p_h,
  \label{eq:bayes}
\end{equation}
where $\pi_h$ is the prior probability of $h$ and $P_z$ is the probability that zone $z$ is hot. The best guess is the most probable set of hot zones, whose probability $P_{\mathcal{G}}$ is the sum of $p_h$ over the hypotheses with $\mathcal{G}_h=\mathcal{G}$. A zone is named when its $P_z$ reaches \AdaptStopPct\,\%. Because every zone has the same prior probability in the one-zone analysis, the ratio of two zones' posterior probabilities is the Bayes factor between them, the ratio of their evidences averaged over $\kappa_h$. Naming a zone at \AdaptStopPct\,\% therefore requires posterior odds of at least \AdaptStopOdds\ to 1 for that zone against all other hypotheses together.

\subsubsection{Scoring plans by simulation}
\label{sec:methods-simulation}

How often a plan names the right zone is found by simulation. A hot spot is placed in each zone in turn, composites are drawn with the site's noise, and they are analyzed as in Section~\ref{sec:methods-scoring}. The share of runs that name the right zone measures how often a plan succeeds, and the share of names that are right measures how far a name can be trusted. Fixed plans are also scored by their best guess. They are simulated first with normal errors, no background, and $\kappa$ known (\LocNRep\ runs per zone), and then with the errors and background of Section~\ref{sec:methods-scoring}. SI Section~\ref{si:robustness} gives further variants.

\subsection{Adaptive campaigns}
\label{sec:methods-adaptive}\label{sec:methods-sitechoice}\label{sec:methods-turnaround}\label{sec:methods-adaptive-tests}\label{sec:methods-detection}

An adaptive campaign chooses each day's sites from the results so far, where the plant and $K$ upstream sites are sampled each day. The plant is sampled every day because most monitoring programs already sample it. Each morning the probabilities of Section~\ref{sec:methods-scoring} are updated with the results that have arrived. The campaign stops when a zone is named, or after \AdaptMaxDays\ days without a name.

Sites are chosen one at a time, each the candidate site $s$ with the largest score
\begin{equation}
  U(s) = \sum_{h,h'} p_h\, p_{h'} \left[1 - \exp\!\left(-\frac{\delta_{hh'}(s)^2}{8}\right)\right],
  \label{eq:sitechoice}
\end{equation}
where the sum runs over pairs of hypotheses $h, h'$ that name different sets of hot zones, $p_h$ is the current probability of $h$, and $\delta_{hh'}(s)$ is the separation of Eq.~\eqref{eq:separation} between $h$ and $h'$ from every composite chosen so far and one more at site $s$, with the background added to each site's variance so that repeat days do not average it out (SI Section~\ref{si:posterior}). The exponential is the overlap (Bhattacharyya coefficient) of two normal distributions $\delta$ standard deviations apart, so the term in square brackets is zero when the composites cannot tell $h$ from $h'$ and approaches one as they separate them fully. Weighting each pair by $p_h p_{h'}$ makes the choice serve the probable pairs not yet separated.

Two further versions add the laboratory's turnaround, with a fixed sampler at every candidate site and each result known on the morning \LagTurnaround\ days after its analysis starts, in time for that morning's choice of sites. In the same-day version, each morning's probabilities choose the sites that collect that day. In the held version, every sampler collects every day and its composites are kept refrigerated for up to \LagHold\ days. Each morning the laboratory analyzes the plant's latest composite and the freshest held composites of the $K$ upstream sites chosen that morning, so a chosen site is analyzed at once rather than after it next collects. Shedding does not change during a simulated campaign, so an older held composite carries the same information as a fresh one, and a site may be chosen twice in a day if two of its composites are held. Site-days count the analyses started before the campaign stops, and the time to answer runs from the first collection to the morning the deciding result is known.

When the simulated truth matches the analysis model, about \AdaptStopPct\,\% of the zones named at \AdaptStopPct\,\% are right by construction, so reliability is tested with truths that the analysis does not expect (SI Section~\ref{si:mismatch}). The main campaigns have the errors and background of the analysis model and a \HotSpotFactor-fold hot spot, with \AdaptNRep\ campaigns per zone.

Composites below the laboratory's limits of detection and quantification are known only to lie below them, and enter the posterior through the probability of that interval (SI Section~\ref{si:limits}).

\subsection{Equity of zone precision}
\label{sec:methods-equity}\label{sec:methods-onmarg}\label{sec:methods-equity-measures}\label{sec:methods-minimax}\label{sec:methods-alternatives}

Whether a plan estimates marginalized neighbourhoods as precisely as the others is judged with the 2021 ON-Marg scores \citep{onmarg2023}. ON-Marg scores each DA on four dimensions, each a factor of census indicators with zero at the Ontario average and higher scores more marginalized. The main axis is material resources, which covers low income, unemployment, lone-parent families, education, and housing in need of repair. A zone's score is the mean of its DAs' scores, weighted by the people each DA places in the zone, so the results describe zones, not households (SI Section~\ref{si:alternatives}).

Fair is taken to mean equal precision, with every zone estimated as well as the others. Inequality is summarized by the ratio of the largest to the smallest zone standard deviation, by Spearman's rank correlation between a zone's standard deviation and its score, and by the concentration index of zone variance \citep{wagstaff1991}, which is zero when the variance is spread evenly over people ranked by their zone's score and positive when it gathers among the more marginalized. Two targets set the precision needed, every zone's shedding factor known within a factor of \EqTargetLoose\ or of \EqTargetTight\ at one standard deviation.

The fair plan aims at equal precision directly. It is a minimax design, which makes the worst case as good as possible, adding at each step the site-day that most reduces the largest zone standard deviation rather than the one that most raises $D_s$, so the worst-estimated zone improves first. The precision and fair plans both start from the first full-rank precision plan, one day at each of \EqStart\ sites, and add site-days until every zone meets the factor-\EqTargetTight\ target. SI Section~\ref{si:alternatives} gives two further designs used as checks.

A wider pool of candidate sites tests whether the results depend on the sites. It keeps the main zoning and adds candidate sites inside its zones, beyond their outlets, screened like the cut nodes for features that make sampling practical (SI Section~\ref{si:alternatives}). The fixed plans and the fair plan are built again with this larger set of sites, and the adaptive campaigns are not run on it. SI Section~\ref{si:alternatives} also tests a zoning cut by material resources.

\section{Results}
\label{sec:results}

\subsection{The plant represents every zone in proportion to its population}
\label{sec:results-representation}\label{sec:results-hydraulics}
The zoning of Section~\ref{sec:methods-zones} gives \ZoneCutCount\ zones, which hold \ZoneShareMin--\ZoneShareMax\,\% of the population each (Fig.~\ref{fig:zones}). There are a few nodes between the arriving sewers and the plant, but these hold no population and therefore belong to no zone. The \TransCandidateSites\ candidate sites are the plant and the \ZoneCutCount\ cut nodes, which include the \PlantArrivingSewers\ arriving sewers and the pumping station. In the calibrated hydraulic model, each composite represents the zones upstream of its site in proportion to their populations, within \TransWPlantMaxDiff\ percentage points at the plant and \IncNextDiffPct\ at the other sites. The one exception is at \IncMaxSite, the outlet of \IncMaxOwnZone, where a flat pipe that flows against its drawn direction brings in \IncMaxWPct\,\% from \IncMaxZone, so in the model only \IncMaxOwnWPct\,\% of the biomarker in a composite there comes from \IncMaxOwnZone, although \IncMaxOwnZone\ holds \IncMaxOwnPopPct\,\% of the people upstream of the site in the network (SI Section~\ref{si:operator}). For 24\,h composites, the shares therefore depend on the network's connectivity, population, and flow splits more than on its time-varying hydraulics, and decay changes the log composite by only \TransDkMin--\TransDkMax\,\% per unit change in $\ln k$. To a plant sample, a \HotSpotFactor-fold hot spot in one zone is a rise of \KappaPlantRiseLo--\KappaPlantRiseHi\ times, depending on the zone's population, which is less than the noise of one plant composite. Upstream, \PassThroughCount\ of the zones (\PassThroughZones) are pass-through zones, whose outlet also carries zones from further upstream (SI Fig.~\ref{fig:zone-tree}a).

\begin{figure}[htbp]
  \centering
  \includegraphics[width=0.8\linewidth]{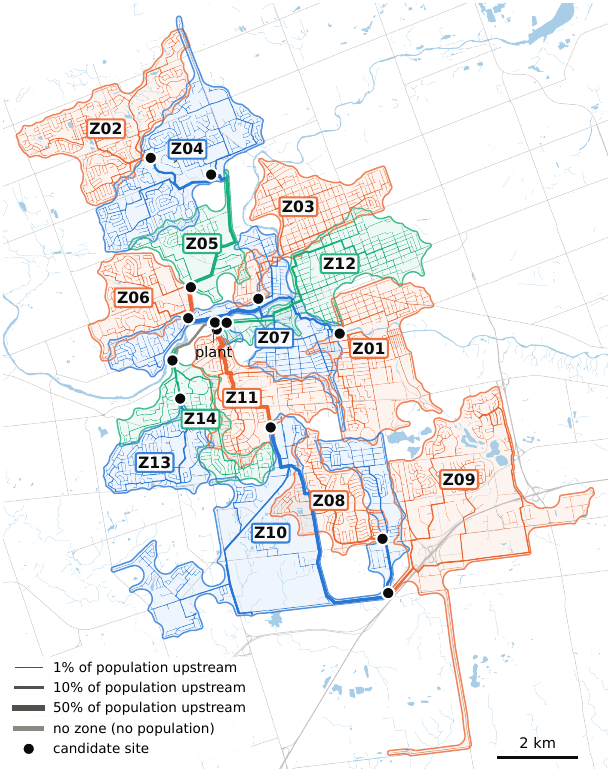}
  \caption{The \ZoneCount\ shedding zones and the \TransCandidateSites\ candidate sites on the Greenway network. Pipe width shows the population upstream, zones that touch have different colours, and grey pipes, between the arriving sewers and the plant, belong to no zone.}
  \label{fig:zones}
\end{figure}

\subsection{Separating every pair of zones takes \DesignFullSiteDays\ site-days, and plant days add nothing}
\label{sec:results-plant}\label{sec:results-precision}
The rank of the contrast information $\mathbf{S}$ counts how many of the \DesignContrasts\ differences between zones a plan carries any information about. Samples at the plant and its arriving sewers carry information about at most \DesignPlantMaxRank\ of them, however many days are sampled (Fig.~\ref{fig:design}a). The plant alone carries none, because the overall level absorbs its single direction. Its arriving sewers mix the zones in different proportions, but none of them isolates a single zone, and a repeat day measures the same mix again, which reduces the noise on that mix but cannot separate zones that the site mixes in fixed proportions. Every contrast is identified once the precision plan has one day at each of \DesignFullRankSites\ sites, the plant and every other candidate site but \DesignFullRankLeftOut. The nodes between the arriving sewers and the plant hold no people, so the plant composite is the flow-weighted mix of the composites from the \PlantArrivingSewers\ arriving sewers and the pumping station. Once the plant and all but one of these are sampled, the last adds no contrast, and the precision plan, which starts at the plant, leaves out \DesignFullRankLeftOut.

The separation of Eq.~\eqref{eq:separation} asks more of a plan, namely whether a \HotSpotFactor-fold hot spot in one zone gives composites that differ from those of a hot spot in any other zone by at least \SepThreshold\ times the noise. A plan of \DesignTenDays\ site-days at \DesignTenDaysSites\ sites separates \DesignTenDaysPairsPct\,\% of the zone pairs, and separating every pair takes \DesignFullSiteDays\ site-days at \DesignFullSites\ sites (Fig.~\ref{fig:design}b). Seven days at each of the \PlantArrivingSewers\ arriving sewers separate \DesignInletsSevenPairsPct\,\%, and one day at every candidate site \DesignAllOnePairsPct\,\%. The outlet of a zone that carries only that zone gets \DesignLeafDays\ site-days of this plan. Apart from the starting day at the plant, the other site-days go to the outlets of the pass-through zones, the most to \DesignTopSites.

Precision, the standard deviation of each zone's log shedding factor (Section~\ref{sec:methods-design}), keeps improving with repeat days, unlike the rank. With one day at each of the \DesignFullRankSites\ sites the median standard deviation of a zone's log shedding factor is \DesignGreedyFullRankMedianSd, and the largest \DesignGreedyFullRankMaxSd, in natural-log units. The largest is that of \DesignFullRankWorstZone, a pass-through zone whose outlet is \DesignFullRankLeftOut. It is a small part of every composite that carries it, and without \DesignFullRankLeftOut\ it is found only by differencing the plant against every other zone. One day at \DesignFullRankLeftOut\ reduces its standard deviation to \DesignAllOneWorstZoneSd, still the largest. Seven days at all sites reduce them to \DesignAllSevenMedianSd and \DesignAllSevenMaxSd. The pass-through zones, estimated by differencing two noisy composites, remain the least certain (Fig.~\ref{fig:map-uncertainty}).

\begin{figure}[htbp]
  \centering
  \includegraphics[width=\linewidth]{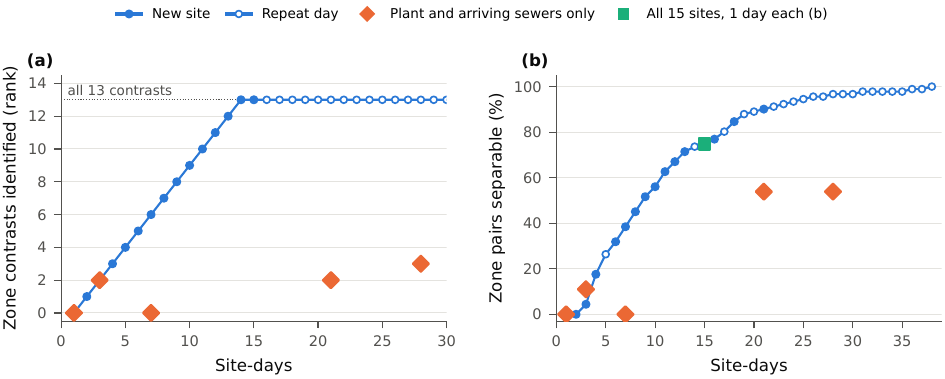}
  \caption{Information against sampling effort, for the precision and separation plans, plans at the plant and its arriving sewers, and one day at each of the \TransCandidateSites\ candidate sites. Each starts from one day at the plant. A filled dot adds a new site, and an open dot adds a repeat day at a site already in the plan. (a) Number of the \DesignContrasts\ zone contrasts identified (the rank of the contrast information), for the precision plan. (b) Share of zone pairs that a \HotSpotFactor-fold hot spot separates by at least $\SepThreshold\sigma$, for the separation plan.}
  \label{fig:design}
\end{figure}

\subsection{Fixed plans name the hot zone less often than pair separation suggests}
\label{sec:results-hotspot}
Separating every pair of zones by $\SepThreshold\sigma$ does not mean that a plan names the hot zone (Fig.~\ref{fig:localization}a). A hot spot separated from one rival by $\SepThreshold\sigma$ is still mistaken for it about \SepConfusePct\,\% of the time, and with \ZoneCount\ zones these mistakes add up. With normal errors, the separation plan, \DesignFullSiteDays\ site-days, has the right zone as its best guess in \LocGreedyFullCorrect\,\% of runs, and seven days at every candidate site in \LocAllSevenCorrect\,\%. The plant alone does no better than chance (\LocPlantCorrect\,\%), and seven days at the \PlantArrivingSewers\ arriving sewers reach \LocInletsCorrect\,\%. The separation plan's wrong guesses are not spread evenly. Of these, \ConfSepNeighbourPct\,\% name a zone directly upstream or downstream of the hot one, against \ConfNeighbourChancePct\,\% if they were spread evenly over the other zones, because the composites of two such neighbours differ mainly at the one site between them (SI Fig.~\ref{fig:zone-tree}b).

Heavy-tailed errors and a persistent background between zones lower these shares. Heavy tails alone lower the seven-day share to \LocAllSevenTthree\,\%, and the background alone to \LocAllSevenTau\,\%. With both, and analyzed with the model of Section~\ref{sec:methods-scoring}, the separation plan's best guess is right in \FixRobGreedyCorrect\,\% of runs, but it names the zone with a probability of \AdaptStopPct\,\% in only \FixRobGreedyConfident\,\%. Seven days at every site raise these to \FixRobAllSevenCorrect\,\% and \FixRobAllSevenConfident\,\%, and fourteen days to \FixRobAllFourteenCorrect\,\% and \FixRobAllFourteenConfident\,\%.

The effort depends strongly on the noise of an upstream composite (Fig.~\ref{fig:localization}b). For upstream noise from \SweepUpLo\ to \SweepUpHi, with the plant's noise kept at its measured ratio to it, the separation plan needs from \SweepGreedyLo\ to \SweepGreedyHi\ site-days to separate every pair.

\begin{figure}[htbp]
  \centering
  \includegraphics[width=\linewidth]{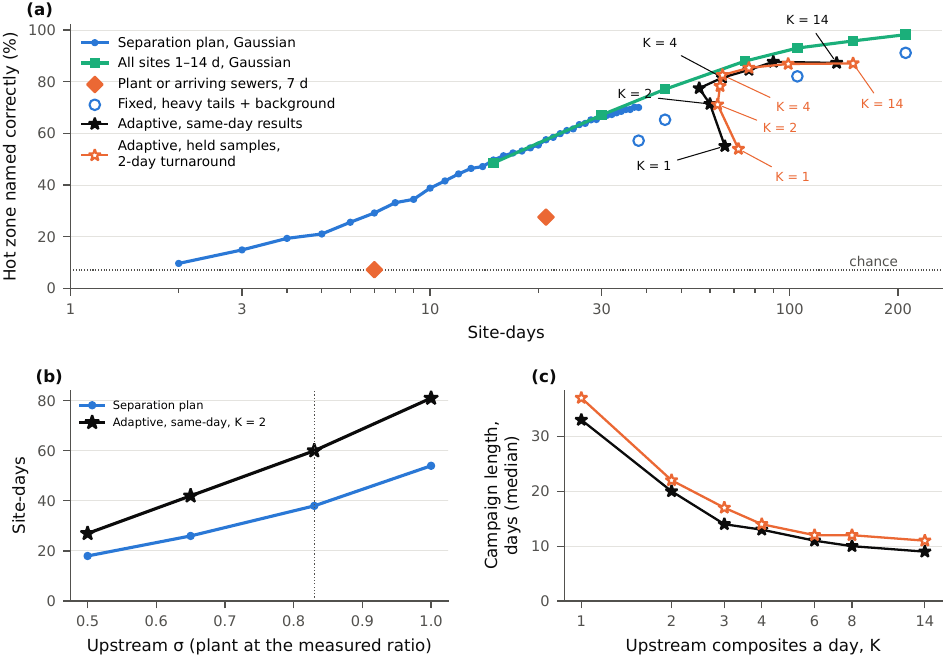}
  \caption{(a) Share of simulated runs that name the zone of a \HotSpotFactor-fold hot spot, against site-days. \textit{Gaussian}, normal errors and a normal analysis. \textit{Heavy tails + background}, heavy-tailed errors and a persistent background between zones, analyzed with the posterior of Section~\ref{sec:methods-scoring}, for the separation plan and for 3, 7, and 14 days at every candidate site (open circles). Fixed plans are scored by their best guess, and adaptive campaigns by naming the right zone with a probability of \AdaptStopPct\,\% within \AdaptMaxDays\ days, at their median site-days. The adaptive curves join campaigns with $K$ of \KSweepList\ upstream composites analyzed each day besides the plant's, with results known the same day (black) or \LagTurnaround\ days later from held composites (orange). (b) Site-days needed against the upstream noise, with the plant's noise at its measured ratio to it. The dotted line is the measured upstream noise. (c) Median campaign length against $K$, counting a campaign that ends without a name at its full length.}
  \label{fig:localization}
\end{figure}

\subsection{Adaptive sampling names the hot zone with confidence more often than fixed plans}
\label{sec:results-adaptive}
An adaptive campaign spends its samples where the hot spot can still be. In the base case, the plant and two upstream sites are sampled each day, each day's results are known before the next choice, and the simulated composites have heavy-tailed errors and a background between zones. Analyzed with the model of Section~\ref{sec:methods-scoring}, a campaign names the right zone in \AdaptKTwoCorrect\,\% of runs within \AdaptMaxDays\ days, and \AdaptKTwoGivenLoc\,\% of its names are right. The rest end without a name. The median campaign uses \AdaptKTwoSiteDays\ site-days over \AdaptKTwoDays\ days, and with no hot spot a zone is named in \AdaptRobustNullFalse\,\% of runs. The same campaigns analyzed with normal errors, no background, and a known hot-spot factor name a zone in nearly every run, but only \AdaptNaiveRealGivenLoc\,\% of their names are right, and with no hot spot they still name one in \AdaptNaiveNullFalse\,\% of runs. The analysis must therefore allow for the heavy tails and the background.

A laboratory turnaround of \LagTurnaround\ days costs samples and time more than accuracy. If each morning's results choose the sites that collect that day, the right zone is named in \LagKTwoCorrect\,\% of runs, but the median campaign needs \LagKTwoSiteDays\ site-days over \LagKTwoDays\ days. Held composites recover part of the loss. When every sampler collects each day and the laboratory chooses which composites to analyze, the right zone is named in \HeldKTwoCorrect\,\% of runs and \HeldKTwoGivenLoc\,\% of names are right, over a median of \HeldKTwoSiteDays\ site-days and \HeldKTwoDays\ days. With no hot spot, a zone is named in \HeldNullFalse\,\% of runs. SI Section~\ref{si:mismatch} gives further variants.

More upstream composites a day make a campaign faster, but beyond about four they buy little else (Fig.~\ref{fig:localization}a and c). With held composites, the share that names the right zone rises from \HeldKOneCorrect\,\% with one a day to \HeldKFourCorrect\,\% with four, while the median campaign shortens from \HeldKOneDays to \HeldKFourDays\ days and its site-days barely change. Beyond that the share stays at \KSweepCorrectLo--\KSweepCorrectHi\,\%, and the extra analyses shorten the campaign but add site-days, to \KSweepHeldMaxSiteDays with all \KSweepMax\ upstream sites each day against \KSweepHeldBestSiteDays at \KSweepHeldBestK\ a day (SI Section~\ref{si:adaptive-k}). Over the range of upstream noise of Section~\ref{sec:results-hotspot}, from \SweepUpLo\ to \SweepUpHi, the adaptive campaigns need a median of \SweepAdaptLo\ to \SweepAdaptHi\ site-days (Fig.~\ref{fig:localization}b).

Fig.~\ref{fig:example} follows one held campaign with a hot spot in zone \ExZone. With no results yet, it starts at two of the sewers arriving at the plant, which drain a few zones each. Once the composites from the hot zone's own outlet and from the arriving sewer that carries it come back high, the campaign keeps returning to them, and composites at the other sites rule out the other zones. The probability of the hot zone falls back twice as further results scatter, because the analysis allows for outliers and for zones that run high without a hot spot. It reaches \AdaptStopPct\,\% on day \ExNamedDay, after \ExSiteDays\ site-days.

\begin{figure}[htbp]
  \centering
  \includegraphics[width=\linewidth]{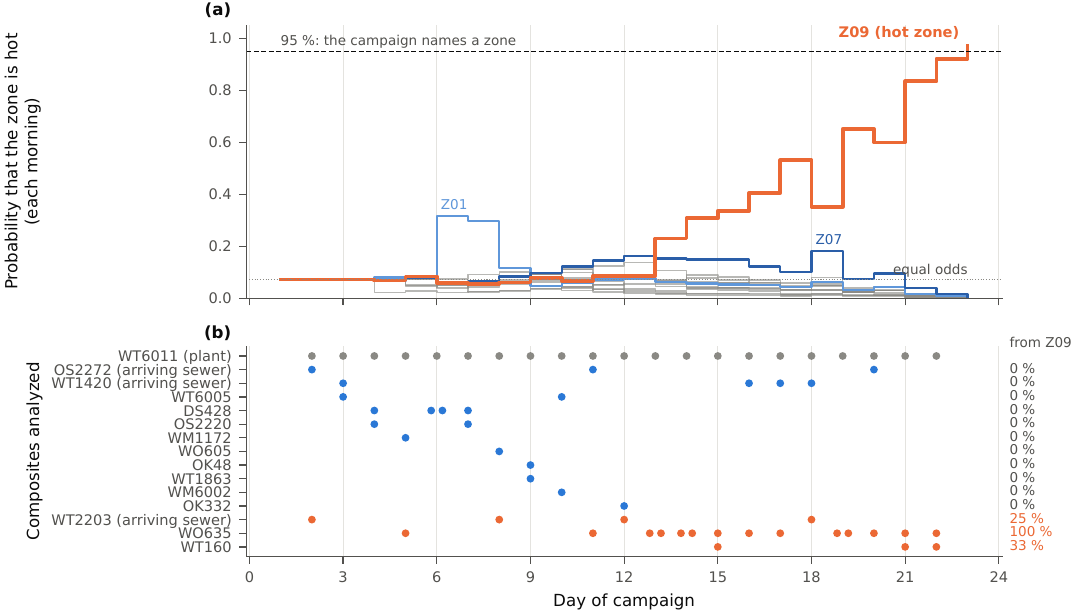}
  \caption{One simulated held campaign, with the plant and two held upstream composites analyzed each day and a \HotSpotFactor-fold hot spot in \ExZone. Of \ExSeeds\ campaigns simulated with \ExZone\ hot, \ExSeedsNamed\ named it, and the one shown has the site-days closest to the median. (a) Each zone's probability of being hot, updated each morning. \ExZone\ is orange, its two strongest rivals blue, and the other zones grey. (b) The composites analyzed each laboratory day, whose results are known \LagTurnaround\ days later. Orange sites receive biomarker from \ExZone, blue sites receive none, and the right column gives each site's share from \ExZone.}
  \label{fig:example}
\end{figure}

The analysis assumes exactly one hot spot. When there are two, the held campaign names one of them in \OneZoneTwoHotAlone\,\% of runs and stops, with no sign of the second (SI Section~\ref{si:two-zone}).

\subsection{Only a strong hot spot is found at this effort}
\label{sec:results-kappa}
The strength of the hot spot matters more than any choice of plan (Fig.~\ref{fig:limits}). The held campaign of Section~\ref{sec:results-adaptive} names the right zone in \KappaAdaptTwoCorrect\,\% of campaigns at $\kappa=2$, \KappaAdaptThreeCorrect\,\% at 3, and \KappaAdaptTenCorrect\,\% at 10, and in \KappaTargetPct\,\% at $\kappa\approx\KappaEightyPct$, interpolated on $\ln\kappa$. A weak hot spot mostly leaves the campaign without a name rather than with a wrong one. At $\kappa=2$, \KappaAdaptTwoInconclusive\,\% of campaigns end without a name and \KappaAdaptTwoWrong\,\% name a wrong zone. The fixed plans name the right zone less often at every strength, seven days at every site in \KappaAllTwoCorrect--\KappaAllTenCorrect\,\% of campaigns and the separation plan in \KappaGreedyTwoCorrect--\KappaGreedyTenCorrect\,\%. With a background of \AdaptTauCautious\ in the simulated truth, against \AdaptTau\ in the analysis, the held campaign reaches \KappaTargetPct\,\% only at $\kappa\approx\KappaBgEightyPct$. A neighbourhood two or three times worse than the rest, the typical case (SI Section~\ref{si:kappa}), is therefore named in at most \KappaAdaptThreeCorrect\,\% of campaigns. With the plant and two upstream sites sampled each day for up to \AdaptMaxDays\ days, upstream sampling finds a strong, early local outbreak, not an ordinary difference between neighbourhoods.

The laboratory's limits cost little at the concentrations the Greenway plant has had (SI Section~\ref{si:limits}). With the plant above the detection limit of \DetLOD\ gene copies per litre, the adaptive campaign names the right zone in \DetAdaptHighLo--\DetAdaptHighHi\,\% of campaigns, against \DetAdaptNoLimitCorrect\,\% if every composite were measured, and the plant's 5th percentile since the change of extraction method is \DetPlantQFive\ gene copies per litre.

\begin{figure}[t]
  \centering
  \includegraphics[width=0.6\linewidth]{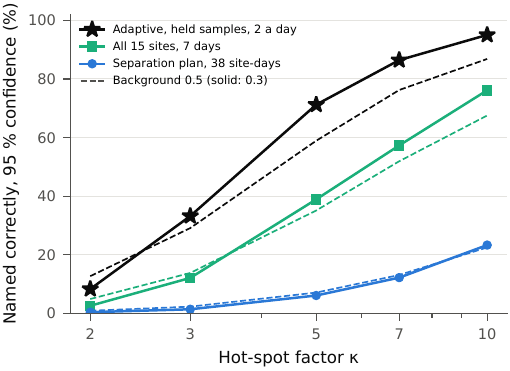}
  \caption{Share of campaigns that name the hot zone with a probability of \AdaptStopPct\,\%, against the hot-spot factor $\kappa$, with a true background between zones of \AdaptTau\ (solid) or \AdaptTauCautious\ (dashed).}
  \label{fig:limits}
\end{figure}

\subsection{A name is reliable only if the background between zones is not underestimated}
\label{sec:results-mismatch}
The background between zones is the one part of the analysis model that is assumed rather than measured (Section~\ref{sec:methods-scoring}). When the truth has a larger background than the analysis allows for, names become unreliable (Fig.~\ref{fig:mismatch}a). For a \HotSpotFactor-fold hot spot, the share of names that are right falls from \MisFiveTauThreeBiasZeroGivenLoc\,\% at the assumed background to \MisFiveTauFiveBiasZeroGivenLoc\,\% at \AdaptTauCautious\ and \MisFiveTauEightBiasZeroGivenLoc\,\% at \MisTauHigh, while a smaller background than assumed does no harm. A weaker hot spot is more exposed. At $\kappa=2$, \MisTwoTauThreeBiasZeroGivenLoc\,\% of names are right at the assumed background and \MisTwoTauFiveBiasZeroGivenLoc\,\% at \AdaptTauCautious, whereas at $\kappa=10$ at least \MisTenTauFiveBiasZeroGivenLoc\,\% stay right up to \AdaptTauCautious.

Underestimating the background turns missing names into wrong ones, and nothing in the campaign warns of this. At $\kappa=2$, \MisTwoTauThreeBiasZeroInconclusive\,\% of campaigns end without a name with the assumed background, but only \MisTwoTauEightBiasZeroInconclusive\,\% with a background of \MisTauHigh, and \MisTwoTauEightBiasZeroGivenLoc\,\% of those names are right. The analysis then reads the ordinary differences between zones as a hot spot. Errors in the modelled flows matter less (Fig.~\ref{fig:mismatch}c). Such an error makes a site's representation fractions, and so its expected log concentration, wrong by a fixed amount for the whole campaign. It is simulated as a site bias, an offset in the log concentration of each upstream site drawn with a standard deviation $b$, so that a bias of $b$ changes a typical site's concentration by a factor of about $1+b$. For a \HotSpotFactor-fold hot spot and $b$ of \MisBiasNonzero, \MisFiveTauThreeBiasOneGivenLoc, \MisFiveTauThreeBiasTwoGivenLoc, and \MisFiveTauThreeBiasThreeGivenLoc\,\% of names are right, respectively.

An analysis that assumes a larger background is not a remedy (Fig.~\ref{fig:mismatch}a and b, dashed). Assuming \AdaptTauCautious\ keeps \MisCFiveTauEightBiasZeroGivenLoc\,\% of names right at a true background of \MisTauHigh, against \MisFiveTauEightBiasZeroGivenLoc\,\%, but the cost is in the names. When the true background is \AdaptTau, the share of campaigns that name the right zone falls from \MisFiveTauThreeBiasZeroCorrect\ to \MisCFiveTauThreeBiasZeroCorrect\,\%, and the median campaign runs its full \AdaptMaxDays\ days. The cost is small only for a strong hot spot, \MisCTenTauThreeBiasZeroCorrect\ against \MisTenTauThreeBiasZeroCorrect\,\% at $\kappa=10$. SI Table~\ref{tab:si-mismatch} lists every setting.

\begin{figure}[htbp]
  \centering
  \includegraphics[width=\linewidth]{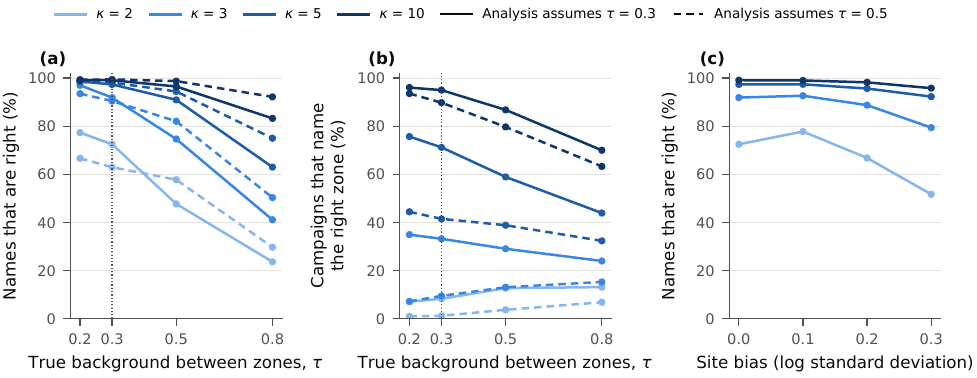}
  \caption{Held campaigns, with the plant and two upstream composites analyzed each day, when the simulated truth departs from the analysis model, for hot-spot factors $\kappa$ of \MisKappaList. (a) Share of names that are right and (b) share of campaigns that name the right zone, against the true background between zones, with no site bias. In (a) and (b), solid lines are the analysis that assumes a background of \AdaptTau, marked by the dotted line, and dashed lines the analysis that assumes \AdaptTauCautious. (c) Share of names that are right against the site bias $b$, the standard deviation of a fixed offset in each upstream site's log concentration that stands for error in the modelled flows, with the analysis that assumes \AdaptTau. \MisRep\ campaigns per zone and setting.}
  \label{fig:mismatch}
\end{figure}

\subsection{Zones without a site of their own are estimated worst, whatever their marginalization}
\label{sec:results-equity}

Precision follows a zone's position in the network, not its marginalization (Fig.~\ref{fig:equity}a). The zones differ in material resources, with \EqMatQFiveLo\ to \EqMatQFiveHi\,\% of their people in Ontario's most marginalized fifth of DAs, but each is also mixed inside. In the first full-rank plan, the \EqOwnCount\ zones whose outlet site sees only that zone have standard deviations of \EqOwnSdLo--\EqOwnSdHi, and the other \EqDiffCount, the pass-through zones resolved only by differencing nested sites, have \EqDiffSdLo--\EqDiffSdHi. The pass-through zones are somewhat more marginalized in material resources, with a mean score of \EqDiffMat\ against \EqOwnMat, but zone standard deviation shows no clear rank correlation with that score (Spearman's $\rho=\EqRhoMat$, $n=\ZoneCount$, $p=\EqPMat$) or with any of the other three ON-Marg dimensions (SI Section~\ref{si:alternatives}). Under the precision plan the concentration index of zone variance stays at \EqCIDsLo--\EqCIDsHi, so the uncertainty does not gather among the more marginalized residents. From \EqRatioDsFrom\ site-days on, its worst zone stays \EqRatioDsLo--\EqRatioDsHi\ times less precise than the best, because added days go mostly to zones that are already well estimated.

The fair plan closes most of the gap (Fig.~\ref{fig:equity}b). It brings every zone's shedding within a factor of \EqTargetLoose\ (a standard deviation of \EqFactorThreeSd\ or less on the log scale) in \EqFactorThreeMm\ site-days, against \EqFactorThreeDs\ for the precision plan, and within a factor of \EqTargetTight\ in \EqFactorTwoMm, against \EqFactorTwoDs. From \EqRatioMmFrom\ site-days on, its worst zone is \EqRatioMmLo--\EqRatioMmHi\ times less precise than the best. The days go to the trunk sites that separate the nested zones, and the best-estimated zones pay for them.

Neither a zoning by marginalization nor a wider pool of sites removes the disadvantage of the pass-through zones. A zoning cut by material resources changes little, because marginalized and other DAs drain to the same branches (SI Section~\ref{si:alternatives}). A wider pool of candidate sites inside the same zones, with pumping stations, flow-monitoring maintenance holes, and maintenance holes off the roadway, helps more (Fig.~\ref{fig:candidates}). With these sites added to those the designs may choose from, separating every pair of zones under a hot spot takes \AltPoolHotSiteDays\ site-days at \AltPoolHotSites\ sites, \PoolHotNewSites\ of them new, against \DesignFullSiteDays, and the fair plan brings every zone within a factor of \EqTargetLoose\ in \AltPoolMmFactorThree, against \EqFactorThreeMm. Zones \PoolNoEightyZones\ still have no candidate that sees at least \PoolSeePct\,\% of the zone, because their people enter along the trunk sewer itself.

\begin{figure}[t]
  \centering
  \includegraphics[width=\linewidth]{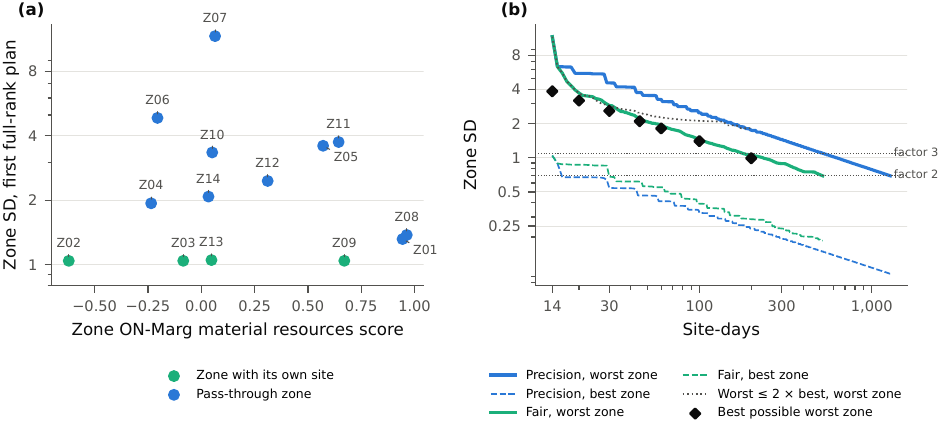}
  \caption{(a) Standard deviation of each zone's log shedding factor in the first full-rank plan (one day at each of \EqStart\ sites) against the zone's ON-Marg material resources score (higher is more marginalized). (b) Worst and best zone standard deviation against site-days for the precision and fair plans of Section~\ref{sec:methods-minimax} and a check design of SI Section~\ref{si:alternatives}. The best possible worst zone allows fractional site-days.}
  \label{fig:equity}
\end{figure}

\begin{figure}[t]
  \centering
  \includegraphics[width=0.8\linewidth]{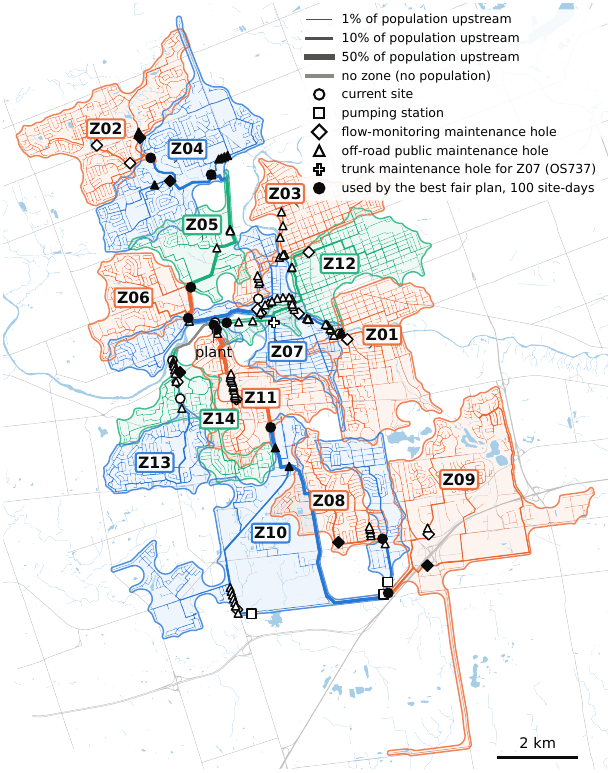}
  \caption{The wider pool of candidate sites on the main zoning (Section~\ref{sec:methods-alternatives}), each receiving the flow of at least \EqPoolMinPop\ people in the model. Filled markers are the sites used by the best fractional fair plan of \PoolFigSiteDays\ site-days, which allows fractional site-days.}
  \label{fig:candidates}
\end{figure}

\section{Discussion}
\label{sec:discussion}

\subsection{What localization costs}
\label{sec:discussion-cost}

The plant represents every zone in proportion to its population for in-sewer loss rates up to \DecayOneK\,d$^{-1}$, and only an apparent loss of the order of \DecayKHi\,d$^{-1}$ would make distant zones fade from its signal (SI Section~\ref{si:robustness}). Whether a plant over-represents its nearby neighbourhoods \citep{haak2022, wiesnerfriedman2023} therefore turns on how much of the signal is lost over the travel times that the network sets. What the plant's arriving sewers can add follows from the same mass balance. When every stream arriving at a plant is sampled, the plant composite is their flow-weighted mix and adds no contrast, so $n$ arriving streams identify at most $n-1$ contrasts between the parts of the city they drain, however many days are sampled.

A plan can separate every pair of zones and still often fail to name the hot zone (Section~\ref{sec:results-hotspot}). Pair separation is a property of the plan alone, computed before any sample is taken. For each pair of zones, it asks whether the plan's composites would be expected to differ by at least $\SepThreshold\sigma$ between a hot spot in one zone and a hot spot in the other. Naming the hot zone is a property of a campaign's actual results. The analysis must pick one zone out of all \ZoneCount, and the noise in the composites can make any other zone look hotter than the true one. A margin of $\SepThreshold\sigma$ keeps each rival behind the true zone most of the time but not always, and with many rivals the chance that one of them gets ahead adds up. Pair separation is therefore a fast criterion inside the search for a plan, but the share of simulated campaigns that name the right zone is the measure a program can act on, and it should be the one reported.

The cost generalizes as a trade between the resolution asked for and the samples it costs. With \ZoneResBudget\ site-days, the hot zone is named \ZoneResFour\,\% of the time among \ZoneResFourN\ zones and \ZoneResTwentySix\,\% among \ZoneResTwentySixN, and a cluster of a few thousand people that does not follow zone boundaries is placed in the right zone only \SubZoneHot\,\% of the time (SI Section~\ref{si:robustness}). Finer localization needs finer hypotheses, not only more samples.

\subsection{Adaptive sampling}
\label{sec:discussion-adaptive}

The largest gain among the designs tested is to choose each day's sites from the results so far, and with held composites the laboratory's turnaround costs little (Section~\ref{sec:results-adaptive}). Earlier searches halve the sewer tree after each test \citep{larson2020, nourinejad2021} or relocate samplers to maximize entropy \citep{yao2025}, and they assume a noise-free or binary test and, mostly, one source. The campaign here works with noisy composites, a city-wide level that is never observed, and a hot spot of unknown strength. It therefore chooses each site by how well it separates the zones still in contention, which need not be the site that halves them, and it takes repeat samples rather than one test.

The stated probability holds only if the analysis carries the features of the data. Without heavy tails and a background, a campaign names a zone in almost every run, including most in which no zone is hot (Section~\ref{sec:results-adaptive}). With both it is slower and often ends without a name, but its names can be acted on. A two- or three-fold excess, the typical difference between a worse-off neighbourhood and the rest, is named in at most \KappaAdaptThreeCorrect\,\% of campaigns, so upstream sampling at two sites a day is a tool for a strong, early local outbreak, the case a program would act on first, and its practical outcome is a name or ``no zone stands out'' rather than ``no hot spot''. Calendar time matters as much as samples, since an outbreak doubling every few days changes the contrast it creates within a week, so fixed samplers that collect every day, with a few held composites analyzed each day, trade the cost of the samplers for a faster answer (Section~\ref{sec:results-adaptive}).

\subsection{The background between zones should be measured}
\label{sec:discussion-background}

Whether a name can be trusted depends most on the background between zones, the one part of the analysis model that is assumed. If neighbourhoods differ by more than the analysis allows for, a campaign produces confident wrong names and looks like any other campaign while doing so, and assuming a larger background protects the names only in part (Section~\ref{sec:results-mismatch}). How much neighbourhoods differ in their shedding when no outbreak is under way is therefore worth a study of its own. Composites collected at the candidate sites over a few weeks of ordinary conditions would estimate it, since a persistent difference between sites that the representation fractions do not explain is what the background describes. Such a study would not separate the background from errors in the modelled flows, which act in the same way at a single site, but it would bound their sum, and that is what an adaptive campaign needs before its names are acted on. Flows measured at the upstream sites would shrink the second part, since an error in a site's modelled flow is a bias that repeat days cannot average out (Section~\ref{sec:results-mismatch}).

\subsection{Equal precision as a design goal}
\label{sec:discussion-equity}

Studies that bring equity into wastewater surveillance have so far described fixed sites by the socio-economic make-up of their sewersheds \citep{saingam2024, cowger2025}, or shown that the way sites are compared can delay alerts in more vulnerable neighbourhoods \citep{cowger2025}. Here equity enters the design, and the question is whether the network itself spreads precision unevenly. The network decides who is estimated well, since a zone with its own outlet site is measured directly and a pass-through zone, between two sites on a trunk sewer, is the difference of two noisy composites. In Greenway the pass-through zones are somewhat more marginalized on average, but the uncertainty does not gather among the more marginalized residents (Section~\ref{sec:results-equity}). Nothing in the network guarantees this, so the check belongs in any design. Designing for the worst-estimated zone removes most of the gap without new sites, by moving repeat days to the trunk sites, at the cost of less precision in the zones that were already best estimated. A site partway up a branch helps a zone with no outlet of its own, but zones whose people enter along a trunk sewer have no such site, and redrawing the zones by marginalization changes little because the network still sets which zones lie between sites. The analysis is also at the level of zones, and \EqWithinMainPct\,\% of the variance in material resources lies within zones (SI Section~\ref{si:alternatives}), so a precise zone estimate does not mean that its most marginalized households are well served. A fairness claim about marginalized residents as such would need the shedding of DAs grouped by index class, wherever they drain.

\subsection{Limits}
\label{sec:discussion-limits}

The study is limited to dry weather by design. The hydraulics are those of one repeating dry day. Rain and snowmelt would change the flows, the dilution, and the travel times, and so the representation fractions and the noise, so a campaign planned with these results would set aside composites from wet days, and a design for wet weather is left to later work. The noise was estimated from composites on all days, so it is if anything larger than that of dry days. Shedding is taken to be proportional to residential population with one rate. Non-residential flow dilutes but carries no biomarker, so a hospital, a campus, or commuting would add sources the model does not hold, and the industrial flow pattern is a placeholder. Errors in the zones' populations matter little (SI Section~\ref{si:robustness}). The upstream noise comes from one hospital sewershed, checked against plants of zone size, and across plants it falls far more slowly with population than independent shedders would give (SI Section~\ref{si:noise}). The candidate sites were screened in the open data for features that make sampling practical, but they were not inspected on site. The background between zones is assumed rather than measured (Section~\ref{sec:results-mismatch}). The shedding and decay parameters matter little, because the design depends on shares rather than on absolute concentrations, as long as the plant concentration stays above about \DetLOD\ gene copies per litre (SI Section~\ref{si:limits}).

\section{Conclusions}
\label{sec:conclusions}

A 24\,h composite at a treatment plant mixes the neighbourhoods in the same proportions on every dry day, close to their populations when sewer travel times are hours rather than days, so plant samples alone cannot locate a rise in shedding, however many days are taken. On the Greenway catchment, an adaptive campaign that analyzes the plant and two held upstream composites a day names a \HotSpotFactor-fold hot spot among \ZoneCount\ neighbourhoods with \AdaptStopPct\,\% confidence in \HeldKTwoCorrect\,\% of campaigns, against \FixRobGreedyConfident\,\% for a fixed plan of \DesignFullSiteDays\ site-days, but a two- or three-fold hot spot in at most \KappaAdaptThreeCorrect\,\%. Its names can be trusted only if the analysis allows for heavy-tailed errors and for persistent differences between neighbourhoods, whose size should be measured before names are acted on. The zones estimated worst are those between sites on a trunk sewer, whatever their marginalization, and designing for the worst zone brings every zone within a factor of \EqTargetLoose\ in \EqFactorThreeMm\ site-days instead of \EqFactorThreeDs. The design needs only the network topology, the population upstream of each candidate site, and the noise of the program's own composites, which a utility and a laboratory already hold. The results are for dry weather and for shedding by residents.

\section*{Code and data availability}
The analysis scripts, the network model, and a pinned software environment that reproduce every number and figure are available at \url{https://github.com/DeGrootResearchGroup/manuscript-jrn-059-swmm-london-sampling}, archived on Zenodo under \url{https://doi.org/10.5281/zenodo.25307249}. Every parameter is held in one configuration file with its source. The repository's README gives the software environment and the order in which the scripts are run. The data derived in this study are archived with the scripts, together with the measurements from the authors' wastewater monitoring program that the analyses use, the N1, N2, and PMMoV concentrations of every 24\,h composite at each site and the flows recorded with them. The 2021 census data and the climate records used are archived with them. The City's open sewer, basemap, and zoning layers, the lidar elevation model, and the ON-Marg index are not redistributed and are available from their providers under their own licences. Every number is reproduced without them, from the archived network model and neighbourhood marginalization scores. They are needed to rebuild those two and to redraw the maps.

\section*{CRediT authorship contribution statement}
\textbf{Christopher T. DeGroot:} Conceptualization, Methodology, Software, Validation, Formal analysis, Investigation, Resources, Data curation, Writing -- original draft, Writing -- review \& editing, Visualization, Supervision, Project administration, Funding acquisition.
\textbf{Anthony P. R. Sherratt:} Conceptualization, Methodology, Software, Data curation, Writing -- review \& editing.
\textbf{Ana C. Ruiz Pardo:} Formal analysis, Writing -- review \& editing.

\section*{Declaration of competing interests}
The authors declare no competing interests.

\section*{Funding sources}
This work was supported by the Natural Sciences and Engineering Research Council of Canada [RGPIN-2024-05703] and the Ontario Ministry of the Environment, Conservation and Parks.

\section*{Acknowledgements}
The authors thank the City of London for providing access to their treatment plants and for sampling assistance during the wastewater surveillance program (Gary Burrows), as well as their assistance with queries about the geographic data (Kyle Chambers, Yanzhen Ou, Kirby Oudekerk, and Ashley Rammeloo). The authors also thank the Arts lab at Western University (Eric Arts, Richard Gibson, Justin Donovan, Amanda Hamilton, Dilan Joseph, and Jessica Pardy) and Dan Siemon for their roles in collecting and analyzing wastewater samples.

\section*{Declaration of generative AI and AI-assisted technologies in the manuscript preparation process}
During the preparation of this work the authors used Anthropic's Claude Opus 5.5 to write/edit certain sections of code and prose under their instruction. After using this tool, the authors reviewed and edited the content as needed and take full responsibility for the content of the published article.

\putbib[references]
\end{bibunit}
\fi

\ifbuildsi
\ifbuildpaper\clearpage\else
  \makeatletter\global\@bibunitauxcnt=1\relax\makeatother
\fi
\begin{bibunit}[plainnat]
\setcounter{page}{1}
\renewcommand{\thepage}{S\arabic{page}}
\runningheader{Supplementary Information}
\title{Supplementary Information: \PaperTitle}
\maketitle
\setcounter{section}{0} \setcounter{equation}{0}
\setcounter{table}{0} \setcounter{figure}{0}
\renewcommand{\thesection}{S\arabic{section}}
\renewcommand{\theequation}{S\arabic{equation}}
\renewcommand{\thetable}{S\arabic{table}}
\renewcommand{\thefigure}{S\arabic{figure}}
\renewcommand{\theHsection}{S\arabic{section}}
\renewcommand{\theHequation}{S\arabic{equation}}
\renewcommand{\theHtable}{S\arabic{table}}
\renewcommand{\theHfigure}{S\arabic{figure}}

\section{Nomenclature}
\label{si:nomenclature}

\begingroup
\small
\noindent\begin{tabular}{@{}ll@{}}
\multicolumn{2}{@{}l}{\textit{Abbreviations}}\\
DA & dissemination area (2021 Census) \\
DB & dissemination block (2021 Census) \\
ON-Marg & Ontario Marginalization Index \\
PMMoV & pepper mild mottle virus \\
qPCR & quantitative polymerase chain reaction \\
SI & Supplementary Information \\
sLOD & sample limit of detection \\
sLOQ & sample limit of quantification \\
SWMM & Storm Water Management Model \\
\addlinespace[2pt]
\multicolumn{2}{@{}l}{\textit{Symbols}}\\
$Q_{\mathrm{I}}$, $Q_{\mathrm{N}}$ & groundwater infiltration and non-residential flow, calibrated to the plant \\
$P_n$ & population allocated to node $n$ \\
$g(t)$ & diurnal pattern of household water use, mean one \\
$\lambda$ & shedding rate per person, common to the catchment (not needed for the design) \\
$f_z$ & shedding factor of zone $z$, which multiplies $\lambda$ (one under uniform shedding) \\
$R_n(t)$ & mass rate of biomarker released at node $n$ \\
$k$ & first-order biomarker decay rate, $k_{20}\,\theta^{T_{\mathrm{w}}-20}$ at sewer temperature $T_{\mathrm{w}}$ \\
$t_{\mathrm{tr}}$ & travel time from a source node to a site \\
$C_s(t)$ & biomarker concentration arriving at site $s$ \\
$\bar C_c$ & concentration of composite $c$ \\
$W_{s,z}$ & representation fraction of zone $z$ in a composite at site $s$ \\
$N_{\mathrm{zones}}$ & number of zones \\
$y_c$ & log of the measured concentration of composite $c$ \\
$\varepsilon_c$, $\sigma_s$ & normal error of $y_c$ and its standard deviation at site $s$ \\
$m$ & overall shedding level (absorbs prevalence and per-capita shedding) \\
$\boldsymbol{\beta}$ & zone contrasts, $\ln\lambda\,\mathbf{1} + \ln\mathbf{f} = m\mathbf{1} + \mathbf{H}\boldsymbol{\beta}$ \\
$\mathbf{H}$ & orthonormal basis of the contrasts \\
$\mathbf{F}$ & Fisher information matrix of a sampling plan \\
$\mathbf{S}$ & Schur complement of $\mathbf{F}$ on the contrasts \\
$D_s$ & design criterion, $\ln\det\mathbf{S}$ \\
$n_s$ & number of days (composites) sampled at site $s$ \\
$\kappa$ & hot-spot factor (shedding of the hot zone relative to the others) \\
$Y_{s,i}$ & rise of the log composite at site $s$ for a hot spot in zone $i$ \\
$\Delta_s$ & difference $Y_{s,i} - Y_{s,j}$ between two hot-spot hypotheses at site $s$ \\
$\omega_s$ & weight of site $s$, $n_s/\sigma_s^2$ \\
$\delta_{ij}$ & separation of the hot-spot hypotheses for zones $i$ and $j$ \\
$h$, $\mathcal{G}_h$, $\kappa_h$ & a hypothesis, its set of hot zones, and its hot-spot factor \\
$f_{h,z}$ & shedding factor of zone $z$ under hypothesis $h$ \\
$Y_{s,h}$ & log pattern that hypothesis $h$ predicts at site $s$ \\
$\hat W_{h,s,z}$ & representation fraction of zone $z$ at site $s$ under $h$ \\
$\mu$ & city-wide level of the log composites, measured from the zones that $h$ leaves at one \\
$u_z$, $\tau$ & persistent background of zone $z$ and its standard deviation across the zones \\
$e_c$, $\nu_s$ & Student-$t$ error of $y_c$ and its degrees of freedom at site $s$ \\
$p_h$, $\pi_h$ & posterior and prior probability of hypothesis $h$ \\
$P_z$ & probability that zone $z$ is hot \\
$K$ & number of upstream sites (or composites) a day in an adaptive campaign \\
$U(s)$ & score of candidate site $s$ in the choice of each day's sites \\
$b$ & standard deviation of a fixed offset in each upstream site's log concentration (site bias) \\
\end{tabular}
\endgroup

\section{Additional details on studies referenced in the Introduction}

This section provides additional details on the studies referenced in the Introduction and explains the ratings given in Table~\ref{tab:intro-lit}. 

\subsection{Prior studies in more detail}
\label{si:priorwork}

\paragraph{Spatial bias of plant data.} In Reno--Sparks, a metropolitan area of about 360{,}000 people, \citet{haak2022} compared the plant influent with 1\,h morning composites from twelve upstream maintenance holes, each draining 500 to 1000 people. The plant tracked the central sites nearest to it and missed surges at the most distant sites in Sparks, which the authors read as a spatial bias of plant data. Fitting travel-time-weighted block-group populations to crAssphage loads at four plants, \citet{wiesnerfriedman2023} estimated a 90\,\% loss of the signal from a block group after about 10\,h of travel, 5 to 30 times faster than crAssphage decays in spiked freshwater mesocosms.

\paragraph{Upstream programs and site selection.} Boston's regional treatment plant serves 43 cities and towns, so its data cannot separate the city's neighbourhoods, and the city added 11 upstream sites for that reason \citep{cowger2025}. Each site costs a sampler, its installation, a crew visit per sample, and the laboratory analysis. In Louisville, \citet{yeager2021} wrote a step-by-step protocol for choosing sites from maps of the sewers and census data. It sampled mainly residential sewers serving at least 5{,}000 people, split any sewer serving more than 100{,}000 people at a junction upstream, added sites in neighbourhoods with little clinical testing, and avoided sewers carrying mostly commercial, industrial, or hospital wastewater, which gave 17 sites including the five treatment plants. These rules said which sewers to sample but not how many sites were needed, a number the authors did not fix in advance. Of the 15 modelling studies in a review of spatio-temporal models of wastewater data \citep{torabi2023}, only one concerned where to sample. It scored how severely COVID-19 would spread in a region from 11 demographic, health, policy, and climate factors, with severities set by expert judgement, and proposed placing samplers in the sub-regions that scored highest, but it placed none in a sewer network \citep{rallapalli2021}. When Hong Kong scaled back its program after the pandemic, it reduced 120 upstream sites to 18 while keeping its territory-wide index \citep{lo2025}, and a retrospective analysis of Hong Kong and Shenzhen found that the best-chosen half of the plants reproduced the city-wide trend almost exactly \citep{zheng2026}.

\paragraph{Noise of upstream data.} At a large plant, 24\,h composites varied far less than 1\,h composites, and over three days the crAssphage concentration did not change, although pepper mild mottle virus (PMMoV) and adenovirus differed on one day \citep{ahmed2021}. In Lincoln, only 35 of 84 composites from maintenance holes and plants were positive \citep{barrios2021}. Treatment plants still differ by up to about threefold after laboratory and demographic effects are removed \citep{riou2025}. How the sites are compared also matters. In Boston, alert levels set separately for each site, rather than on one scale shared by all sites, reached the top level 28 and 31 days later than the shared scale in Roxbury and Dorchester, two of five neighbourhoods where the per-site levels lagged and where social vulnerability was higher than in the rest of the city \citep{cowger2025}. The noise of a composite is seldom checked for correlation between sites, and \citet{george2022} suggest following one signal through a sewershed for this reason.

\paragraph{Population behind transport models.} The populations on which a transport operator rests are uncertain as well. Small-area population counts allocated to sub-sewersheds differed from the operator's own figures by more than a tenth in over half of the sub-sewersheds \citep{talleb2025}, and estimates for whole plants differ by method \citep{price2024}.

\paragraph{Placement and inverse methods.} In sewers, the information measures used to place sites are the joint entropy of simulated water-quality readings \citep{banik2015}, the entropy of detect or no-detect outcomes \citep{yao2024}, the mutual information between level or flow sensors and the hydraulic state \citep{crowley2025}, and the accuracy of an inverse model \citep{salem2024}. In water distribution networks, D-optimal sites have been chosen to estimate the wall decay of chlorine, among the site sets that can solve for it at all \citep{xie2015}, and value of information and entropy have been used to place contamination sensors \citep{khorshidi2018}. Inverse methods locate one or a few point sources from concentration series, by Bayesian inference coupled to the Storm Water Management Model (SWMM) \citep{yang2024} or by adjoint states propagated backwards through the network \citep{wagner2015}. \citet{kim2022} define the area that each site monitors by subtracting the catchments of the nested sites upstream, though only to detect a source.

\paragraph{Adaptive searches.} \citet{larson2020} and \citet{nourinejad2021} open one maintenance hole at a time and keep the half of the sewer tree that the test points to, to find a first case of SARS-CoV-2. \citet{calle2021} give a similar search for a hot spot, and \citet{kim2022} sample all the bisection sites at once after a detection at the outlet, because a stepwise search takes too long. In Atlanta, field sites were moved as the share of positive samples changed \citep{wang2023}. \citet{yao2025} eliminate sub-catchments by Bayes' rule and move the samplers over several rounds, to find one main source of antibiotic-resistance genes. The searches for a hot spot among many infected people treat each test as exact \citep{larson2020, calle2021}. With a laboratory test of 24--48\,h, the search of \citet{calle2021} would take three to six days.

\paragraph{Equity.} Louisville over-sampled neighbourhoods underserved by clinical testing \citep{yeager2021}. Seattle described its sites by the income and education of the block groups they drain \citep{saingam2024}, and Boston compared the income, education, and social vulnerability of the neighbourhoods where its sites lie \citep{cowger2025}. When sites are chosen to find a source whose prior odds are proportional to population, sub-catchments with small populations took more rounds to find and were missed more often \citep{yao2025}.

\subsection{Ratings of the studies in Table~\ref{tab:intro-lit}}
\label{si:litratings}
Each study in Table~\ref{tab:intro-lit} is described below, with the features it has in full ($\bullet$) or in part ($\circ$). For a feature in part, the entry says which part is missing. Features not named are absent.

\paragraph{\citet{calle2021}} place samplers on the sewer network of Girona, Spain, by graph algorithms without hydraulics, so that as many maintenance holes as possible are covered by exactly one sampler, and then search the network for a first case or a hot spot. \textit{Adaptive} ($\bullet$). Each test chooses the next maintenance hole from the part of the network that the previous result leaves in contention. \textit{Distributed} ($\circ$). The hot-spot search assumes that many people are already infected, but each test returns only yes or no and the search ends on one cluster, so shedding in every area is not modelled. \textit{Even} ($\circ$). The placement penalizes differences in the size of the areas the samplers cover, counted in maintenance holes, which equalizes area rather than precision.

\paragraph{\citet{kim2022}} choose monitoring maintenance holes in the Seoho sewershed of Suwon, Korea, that minimize the largest effective monitoring area, the area a site sees once the catchments of the sites upstream of it are subtracted. They then show how added sites zoom in on a hot spot after a detection at the outlet. \textit{Adaptive} ($\circ$). Sites are added in stages after a detection, but the sites of a stage are sampled together, a stepwise search is rejected as impractical, and no test results are simulated. \textit{Even} ($\circ$). The effective monitoring areas are made equal, which equalizes area rather than precision.

\paragraph{\citet{larson2020}} search a tree-shaped sewer network of 844 nodes in Marlborough, Massachusetts, one maintenance hole at a time, to find a first case or a hot-spot neighbourhood. Each maintenance hole splits the remaining prior probability in half, and the test is taken as exact and immediate. \textit{Adaptive} ($\bullet$). Each maintenance hole is chosen from the part of the network left by the previous result. \textit{Distributed} ($\circ$). In the hot-spot search several nodes are infected at once, drawn from a prior over the whole network, and the test compares measured loads rather than returning yes or no, but the search ends on one neighbourhood, as in \citet{calle2021}.

\paragraph{\citet{nourinejad2021}} add fixed sensors that raise an alarm before the search of \citet{larson2020} begins, and place them by integer programming to minimize the expected number of manual tests. The networks are random trees generated from the statistics of Belmont, Massachusetts, and the test is again taken as exact. \textit{Adaptive} ($\bullet$). After an alarm, a binary search finds the source. \textit{Distributed} ($\circ$). The case of many infected people is described as a simple extension, but the analysis seeks a single new case. \textit{Even} ($\circ$). The best placements give the sensors entry sets with about the same number of maintenance holes, which equalizes area rather than precision.

\paragraph{\citet{gkatzioura2023}} release a biomarker for 24\,h at one node at a time on the main sewers of Kozani, Greece, route it with SWMM and first-order decay, and choose 1 to 10 sampling points by a genetic algorithm. The objectives are the time to detection, the likelihood of detection above a limit of detection, and the population covered. \textit{Transport} ($\bullet$). The releases are routed through the network by SWMM.

\paragraph{\citet{banik2017}} choose 1 to 14 online sensors for the SWMM model of Massa Lubrense, Italy, by greedy algorithms. Each scenario is a 5\,h injection of a conservative pollutant at one node, and the sensors are scored by the time to detection, the reliability of detection, and the joint entropy of their readings. \textit{Transport} ($\bullet$). Each injection is routed through the network by SWMM.

\paragraph{\citet{banik2015}} inject a conservative pollutant at each of the 1,916 nodes of the same network, one at a time, and choose 7 to 14 stations by a genetic algorithm that maximizes the joint entropy of the stations' quantized concentration series and minimizes the information they share. \textit{Transport} ($\bullet$). Each injection is routed through the network by SWMM.

\paragraph{\citet{yao2024}} decide from a mass balance of dilution, decay, and a limit of detection whether each candidate node in Hildesheim, Germany, would detect an outbreak in each sub-catchment. Nodes are then chosen greedily to maximize the entropy of these detect or no-detect outcomes, with prior probabilities in proportion to population. \textit{Transport} ($\circ$). Decay uses the travel time along the longest flow path at a constant velocity of 0.5\,m/s, and dilution uses the dry-weather flow, so the flow through the network is not modelled.

\paragraph{\citet{yao2025}} place samplers in Celle and Hildesheim, Germany, to minimize the expected uncertainty about which sub-catchment is the main source of antibiotic-resistance genes, given whether each sample is above the limit of quantification. Sub-catchments are then eliminated by Bayes' rule and the samplers placed again, over up to four rounds. \textit{Noise} ($\circ$). Normal noise is added to the modelled concentrations, but the signal is then reduced to a test against the limit of quantification, and samplers and analyses are taken as exact. \textit{Transport} ($\circ$). Decay acts over the distance to the sampler at a fixed velocity, with dilution by the flows, so the travel time does not follow the flow through the network. \textit{Adaptive} ($\bullet$). Each round removes the eliminated sub-catchments and places the samplers again.

\paragraph{\citet{salem2024}} place water-quality sensors on a combined sewer in the United States with 80 junctions, by a genetic algorithm. Each set of sensors is scored by how well an inverse model, a neural-network stand-in for PySWMM searched by a genetic algorithm, recovers the locations and concentrations of 150 simulated injections. \textit{Transport} ($\bullet$). The injections are routed by PySWMM with first-order decay. \textit{Distributed} ($\circ$). Each event injects at two junctions at once, which gives two point sources rather than shedding in every area.

\paragraph{\citet{crowley2025}} place flow and depth sensors on two sewer networks, in southern England and at Bellinge, Denmark, to maximize the mutual information between the hydraulic state of every node and the sensor readings, by a greedy search. \textit{Noise} ($\bullet$). The readings carry independent normal errors with a stated standard deviation. \textit{Transport} ($\circ$). The covariance between the nodes comes from simulated hydraulic time series, so the network's flow enters through these data, but the criterion uses a covariance that does not change in time and nothing is carried through the network.

\paragraph{\citet{yang2024}} couple SWMM with Markov chain Monte Carlo to infer the node, mass, and start time of illicit discharges in a 20-node sewer in Ningbo, China, from concentration records at one or two sites. \textit{Noise} ($\bullet$). The concentration errors are normal with a common standard deviation. \textit{Transport} ($\bullet$). The discharges are routed by SWMM with decay. \textit{Distributed} ($\circ$). Some cases have two point sources, but none has shedding in every area. \textit{Identifiability} ($\circ$). With one site, many combinations of node, mass, and time give the same readings and the inference cannot separate them, while two sites can. This is shown by simulation on one network rather than by a general test. \textit{Adaptive} ($\circ$). The second site is placed by hand where the first inference left the source uncertain, and the inference is run again, but no rule chooses it.

\paragraph{\citet{wagner2015}} find the probability of each node, start time, and mass of a single contaminant release from adjoint runs of EPANET on a 92-node distribution network with three tanks and flows that change in time. The sensors are binary, fuzzy, or exact, and a reading that the contaminant is absent also counts as evidence. \textit{Noise} ($\bullet$). The readings of exact sensors are normal about the prediction, with a standard deviation of 10\,\% of the reading, and fuzzy sensors use normal probabilities. \textit{Transport} ($\bullet$). Advection in the pipes and mixing at junctions and tanks are solved backwards on the reversed flows.

\paragraph{\citet{xie2015}} choose chlorine sampling sites to calibrate four wall-decay coefficients on a 29-node distribution network. Integer programming finds the smallest sets of sites from which all four coefficients can be solved, and D-optimality ranks these sets. \textit{Noise} ($\circ$). The measurement variance is said to carry through to the variance of the coefficients, but it is given no value and does not weight the criterion. \textit{Transport} ($\bullet$). Steady EPANET hydraulics set the travel times along the pipes, with first-order wall decay. \textit{Identifiability} ($\bullet$). Each candidate set must solve every coefficient, which tests by algebra whether the samples can separate the unknowns.

\paragraph{\citet{khorshidi2018}} place contamination sensors on the 122-junction distribution network of Lamerd, Iran, by a genetic algorithm, to maximize the value of information and minimize the information shared between sensors, from the detection times of simulated arsenic injections. The transinformation is the information that two sensors share. \textit{Transport} ($\bullet$). The injections are routed by EPANET over 48\,h with bulk decay. \textit{Distributed} ($\circ$). Some scenarios inject from two or three points at once, which gives several point sources rather than shedding in every area.

\paragraph{\citet{torres2026}} predict COVID-19 cases in 470 small areas of Ekurhuleni, South Africa, from SARS-CoV-2 measured at eight treatment plants, with a Bayesian model in space and time. \textit{Noise} ($\bullet$). The plant value assigned to an area carries an error that grows with the area's distance from the plant, and the cases have a normal likelihood. \textit{Distributed} ($\bullet$). Every area receives a share of its plant's value. The shares are fixed by population rather than estimated, so the data cannot separate the areas within one catchment.

\paragraph{\citet{impalli2025}} model two linked populations, each with one sampling site and no sewer, and choose whether and how often to sample each to minimize the expected cost, analytically and by Monte Carlo simulation. Only the value of coordinating the two populations is measured as a value of information. \textit{Noise} ($\circ$). Each sampling event is ten random trials whose chance of success is the infected fraction, with a false-positive probability, so the test is noisy but returns only yes or no and carries no model of concentration error. \textit{Days} ($\bullet$). The sampling frequency is a decision variable, and sampling intervals from 0.25 to 14 days are compared.

\section{Data sources and issues}
\label{si:data}

\subsection{Data sources}
\label{si:datasources}
The eight data sets of Section~\ref{sec:methods-catchment} are as follows.

\begin{enumerate}
  \item \textit{Sewer network.} The City of London's open geographic data, which include sanitary pipes, maintenance holes, pumping stations, outfalls, and other nodes, each with their sizes, inverts, materials, construction status, and private drain connection counts \citep{londonopendata}.
  \item \textit{Population.} The 2021 census populations and boundaries of the dissemination blocks (DBs) of the City of London \citep{statcan2022gaf,statcan2021dbbound}, and of the dissemination areas (DAs) of Middlesex County, which carry the marginalization scores below \citep{statcan2022census,statcan2021dabound}, accessed through the CensusMapper application programming interface \citep{censusmapper}.
  \item \textit{Land use.} The City's zoning areas \citep{londonopendata}, used to identify residential areas when the population is placed on the network.
  \item \textit{Ground elevation.} The High Resolution Digital Elevation Model of Natural Resources Canada, its 1\,m bare-earth mosaic from airborne lidar, in the vertical datum CGVD2013 \citep{nrcan2026hrdem}. The rectangle around the catchment's nodes, with a \DemMargin\,m margin, is read from the cloud-optimized GeoTIFF that Natural Resources Canada distributes. The file is not included in the repository, and a script reads it again. It is used to check, fill, and replace the rim elevations of the nodes (Section~\ref{si:network}).
  \item \textit{Plant flow.} The daily mean flow at Greenway on the sampling days of the monitoring program, and the City's monthly plant summaries from \HydPlantFirstMonth\ to \HydPlantLastMonth, with the daily total flow and the instantaneous maximum and minimum flow rates from the plant's supervisory control and data acquisition system \citep{london2026answers} (\HydPlantSummaryDays\ days). A summary of the flow data, rather than the full plant summary sheets, is included in the repository for this study.
  \item \textit{Rainfall.} Daily precipitation and snow on the ground at the London airport climate station of Environment and Climate Change Canada, used to select dry days \citep{eccc2026climate}. The station is LONDON CS (climate ID 6144478), which is the only airport station that reports precipitation for these years. Its daily records for 2019--2024 are included, unmodified, in the repository for this study.
  \item \textit{Monitoring data.} The 24\,h composites collected by the authors' group from December 2020 to August 2024, in the Ontario Data Template format, which is based on the Public Health Environmental Surveillance Open Data Model (version 1.2.1) \citep{phesodm}. Each composite was split into two replicate subsamples, and the RNA extracted from each was quantified by quantitative polymerase chain reaction (qPCR), after reverse transcription, in triplicate wells for the SARS-CoV-2 N1 and N2 gene targets and for PMMoV, a marker of the human fecal content of the sample; influenza A and B and respiratory syncytial virus were added from late 2023 and are not used here. The noise model uses the Greenway plant influent and a sewershed sampler at Victoria Hospital, which lies within the catchment, with \NoiseOtherPlants\ other plants in the program in Southwestern Ontario to check how the noise scales with the size of the catchment (Section~\ref{sec:methods-noise}).
  \item \textit{Marginalization.} The 2021 Ontario Marginalization Index (ON-Marg) scores of the DAs \citep{onmarg2023}, used to judge whether plans estimate marginalized zones as well as the others (Section~\ref{sec:methods-equity}). Public Health Ontario distributes the index as an Excel workbook, with the DA scores in the sheet \texttt{DA\_2021} \citep{pho2026onmarg}. The workbook is not redistributed; the zone scores derived from it are included in the repository for this study.
\end{enumerate}

\subsection{Data issues}
\label{si:dataissues}
Table~\ref{tab:si-dataissues} lists every problem found in the City of London's open sewer data \citep{londonopendata} while building the model, and how the model resolves it. \textit{Resolved} issues are settled by the data themselves, by the method, or by the City's answers to questions on the data \citep{london2026answers}. \textit{Provisional} resolutions are assumptions made where the data are ambiguous or incomplete, and may change if better information becomes available. \textit{Open} issues cannot be resolved from the data; the model omits the element or keeps it as recorded. Counts are for the city-wide layers or for the Greenway catchment, as each row states. The table is generated from \script{data/london_data_issues.csv}.

A few change the topology. Two pipes on Ridout Street that the data still list as proposed are in service \citep{london2026answers}, and without them \RidoutCutNodes\ maintenance holes, including the area of Victoria Hospital, would not reach the plant. The Dingman Creek pumping station pumps along Dingman Drive by its 2020 force main, whose ends the data record on another station's main. Its abandoned force main and its gravity bypass are removed \citep{london2026answers}, as are three pipes that start and end at the same node and a small station that serves one house. Of the \DataIssues\ issues, \DataIssuesResolved\ are resolved by the data or the method, \DataIssuesProvisional\ rest on assumptions that the open data cannot confirm, and \DataIssuesOpen\ remain open and are handled by omission or by keeping the data as recorded.

\begingroup\small\setlength{\tabcolsep}{3pt}
\begin{longtable}{@{}>{\raggedright\arraybackslash}p{0.05\linewidth}>{\raggedright\arraybackslash}p{0.09\linewidth}>{\raggedright\arraybackslash}p{0.40\linewidth}>{\raggedright\arraybackslash}p{0.31\linewidth}>{\raggedright\arraybackslash}p{0.10\linewidth}@{}}
\caption{Register of issues in the London open data and their resolution in the model.}\label{tab:si-dataissues}\\
\toprule
ID & Area & Issue & Resolution & Status \\
\midrule
\endfirsthead
\toprule
ID & Area & Issue & Resolution & Status \\
\midrule
\endhead
\bottomrule
\endfoot
D01 & Nodes & The same structure has two node IDs at one point, which disconnects the network there. 118 pairs of node IDs lie within 0.5 m. In 12 of them one node has no recorded invert. At six of these a dead-end network joins the catchment once the pair is merged: SL7044 at 8Z7020 (118 nodes upstream), DN481 at DN925 (28), WT2366 at WT81 (14), DN7504b at DN806 (11), WT2020b at WT3020 (2), and OS7500 at OS351 (1). OS1437 and OS7035, on the 1,200 mm trunk into the plant, were another such pair (D24). & Node IDs within 0.5 m are merged unless their recorded inverts differ by more than 1 m or a pipe already joins them, keeping the maintenance-hole ID (107 pairs merged). A missing invert does not prevent a merge, so 11 of the 12 pairs with one are merged, including all six above; the twelfth, WT1507 and WT433, is already joined by a pipe. Every pair is listed in node\_merges.csv, and those touching the catchment that are not merged in the build log (hydraulics/greenway/). & provisional \\
D03 & Pipes & Pipes with no recorded length (43 city-wide). & Length computed from the pipe's geometry, in the London projected coordinate system (EPSG:2958). & resolved \\
D04 & Inverts & Nodes with no invert recorded in any layer (83 city-wide), including the 1,200 mm trunk OS7035 to OS2272 into the plant. & Interpolated by length between the nearest recorded nodes up- and downstream (45 nodes), or, at the head of a run, set at a slope of 0.005 from the node downstream (147 nodes). Each fill is flagged in the model input and listed in the build log. The City gives the inverts of maintenance holes OS2270, OS2271, and OS2272 on that trunk (233.945, 233.582, and 233.116 m), which are used instead \citep{london2026answers}. The last pipe, 283433 from OS2272 to the plant, continues the trunk's slope (0.0012) to 232.683 m and drops 8.3 m into the low-level wet well, as the south inlet pipe 131179 does. & provisional \\
D05 & Inverts & Pipe and drop-structure inverts outside the plausible 150–350 m range (45 city-wide), e.g. pipe 142170 at 25,089.0 m (probably 250.89 m), which, uncorrected, blocks the Wonderland trunk. & Treated as missing and filled as in D04. Each is flagged in the model input and listed in the build log. The City confirms that pipe 142170's downstream invert is 250.89 m, which is used, and that the drop-structure values of pipes 99538, 132529, and 138550 are not elevations: their recorded pipe inverts are right \citep{london2026answers}. & provisional \\
D06 & Pipes & Built sanitary pipes in the catchment with no size (10). & Size copied from the pipe downstream (7), or taken as circular where a height and width are recorded but no diameter (3). The City gives 200 mm for pipe 319968 (WM1727 to WM847, otherwise copied as 250 mm) and suggests 200 mm for the private pipe 360080 (OK913 to OK7013, otherwise copied as 1,050 mm), which are used \citep{london2026answers}. & provisional \\
D07 & Pipes & Pipe shape code S, or blank. & The City confirms that S means square \citep{london2026answers}, which is modelled as a closed rectangle with equal sides; no pipe in the catchment has it. A blank code (6 pipes) is taken as circular. & provisional \\
D08 & Pipes & Two 900 mm pipes on Ridout St N (OBJECTID 328065 and 328066) are still listed as Proposed after construction. Without them about 590 maintenance holes, including the Victoria Hospital area, do not reach the plant. & Taken as built. The City confirms that both pipes are in service \citep{london2026answers}. & resolved \\
D09 & Pipes & Pipe 117908 (300 mm, OS1079 to OS1135) climbs 1.7 m and carries about 1,400 upstream maintenance holes. & Kept as recorded. The City confirms its size and inverts: the pipe is an inverted siphon \citep{london2026answers}. With the D08 correction it does not flood. & resolved \\
D10 & Pipes & Abandoned 750 mm pipe whose IDs are the word Abandoned enters the plant node. & Excluded with all non-built pipes. The City confirms that the pipe is out of service \citep{london2026answers}. & resolved \\
D11 & Pipes & Overflow pipes create splits and dead ends that carry no dry-weather flow (215 removed). & Excluded from the dry-weather network. & resolved \\
D12 & Loops & Dingman Creek P.S. (WO6001): its 600 mm force main 112216 (2005) to WO893 and a 1.2 m gravity outlet (2011) form a loop, through the 900 mm sewers WO893 to WO622 and back to the station. & Force main 112216 removed: the City confirms that it is abandoned, replaced by the 750 mm force main 299074 (D13), and that the 1.2 m outlet is a gravity bypass \citep{london2026answers}. The station pumps by 299074, and the bypass is removed with it (D13). & resolved \\
D13 & Loops & Pipe 299074 (750 mm force main, 2020, no inverts) is recorded as WT7026 to WT7025, the Wonderland Rd main, but it is drawn from 113 m from the Dingman Creek P.S. along Dingman Dr, over the route of the abandoned 1968 Dingman force main, and continues as pipe 299075 (750 mm, 2020) to WT2366, on the 1,200 mm Wharncliffe Rd trunk 11 m below where the Wonderland Rd main discharges. A description of the station, rebuilt in 2010, says it discharges either to Greenway by a 750 mm force main on Dingman Dr or by the 1,500 mm gravity sewer on Dingman Dr to the Wonderland Rd P.S., and sends high flows to the Dingman Creek Storage Facility. & The City confirms that pipe 299074 is the current Dingman Creek P.S. force main \citep{london2026answers}. Its ends are taken as the station and WO7026, the start of pipe 299075, so that the station pumps along Dingman Dr to WT2366 on the Wharncliffe Rd trunk. Its line is drawn back to the station along the first 142.6 m of the 1968 main, whose route it follows, and that stretch is added to its length. The station's 1.2 m gravity outlet to WO864 (pipe 141130, 2011) is a bypass and is removed, so the station's flow no longer passes the Wonderland Rd P.S. & resolved \\
D14 & Loops & Pond Mills P.S.: the 350 mm force main ends at the top of the gravity sewer that drains back to the station. & Kept; the closing links carry no flow and are removed before transport. The City confirms that the force main discharges at PM171, that the 675 mm sewer east from PM171 is the main flow path, and that the 200 mm sewer to the south leaves PM171 1 m higher \citep{london2026answers}. & resolved \\
D15 & Loops & Three pipes start and end at the same node: 144575 (CV364, 0.1 m), 144194 (WT2265, 0.3 m), and 279038 (DN897, 0.2 m). Pipe 279038 is a stub inside maintenance hole DN897 on Fullarton St (2016). The outlet 279040 is recorded as leaving DN897 but is drawn from a point 0.16 m from the maintenance hole, and the stub bridges the two; its inverts (245.696 to 245.318 m) are those of the neighbouring pipes 279039 and 279041. Flow arrives by 279041 and leaves by 279040 without it. It reaches the catchment only since DN481 and DN925 are merged (D01). & Removed. & resolved \\
D16 & Stations & A force main (135454) leaves node SH93 and climbs 20 m, but no pumping station is recorded there. & An ideal pump is added at SH93. The City confirms that SH93 is the Sunninghill P.S., rated at 50 L/s with two duty pumps and one standby \citep{london2026answers}. & resolved \\
D17 & Stations & Station inverts above the pipes arriving at them; Medway P.S. took its force main's invert, 3.66 m too high. & Station inverts set to the lowest arriving pipe (Medway, Victoria St, W12A). & provisional \\
D18 & Stations & No pump capacities, wet-well sizes, or operating levels in the open data. & Ideal pumps that pass their inflow without storage; force mains as full conduits with the City's Hazen–Williams coefficient by diameter \citep{london2025dsrm4}. The City gives each station's control mode and firm capacity \citep{london2026answers}. The ideal pumps are kept, since the modelled dry-weather peaks are within the firm capacities. Wet-well sizes and operating levels remain unknown. & provisional \\
D19 & Stations & Force main from Berkshire Village P.S. ends at WT1560, 30 m from the plant, with no pipe onward. & Superseded by D28: the force main is joined to the plant. The City confirms that the Berkshire Village P.S. discharges to the plant's main headworks \citep{london2026answers}. & resolved \\
D20 & Inflows & Arva, A.E. Duffield, Wellington Heights, Coves Mobile Home Park, and 69 Waterloo St have pumping stations but no upstream pipes in the open data. & External inflows omitted. The City has no flow data for these stations; Arva, A.E. Duffield, Wellington Heights, and Coves Mobile Home Park are private stations outside the City's control, and 69 Waterloo St is a small station serving one house that the City advises is not worth modelling \citep{london2026answers}. The 69 Waterloo St station and its force main (142943) are therefore left out of the model. The City's 2025 report on Arva servicing gives a 30 L/s servicing agreement for the Arva P.S. & open \\
D21 & Rims & Maintenance holes with no lid elevation, one at or below the invert, or one far from the ground. & The recorded rims are compared with a 1 m bare-earth lidar model of the ground. Missing rims, and recorded rims more than 1 m below or 3 m above the ground plus the median offset, are set to the ground plus that offset, each flagged in data\_gaps.csv. Junctions still without a rim take the median recorded depth. & provisional \\
D22 & Population & Private drain connection counts missing or implausible (more than 100 on a pipe; three pipes carry about 26,000). & Imputed from the FSA's connections per metre of pipe. & provisional \\
D24 & Pipes & The 1,200 mm Horton St trunk (OS1048 to OS1501, OS7014, OS1051, OS1052, and OS1437), which carries the downtown flow from the King St and Becher St trunk, is broken in the data at both ends. Pipe 131564 (OS1050 to OS7014) is recorded from OS1050 but drawn from maintenance hole OS1501, 104 m from OS1050, where pipe 136667 from OS1048 ends at the same invert (235.337 m). Pipe 128103 (OS1052 to OS1437) ends at the point where the 1,200 mm OS2272 trunk into the plant starts from OS7035, with no pipe recorded between OS1437 and OS7035. Read as recorded, the downtown flow takes 450 and 300 mm pipes from OS1394 to OS1079 and floods there (D09), and OS2272 carries almost no flow. & Both ends are taken to be at the structures they are drawn at: pipe 131564 starts at OS1501 and pipe 128103 ends at OS7035, so the downtown flow reaches the plant through OS2272. Asked of the City. With OS2272 carrying flow, the three inlets identify two contrasts rather than one (see the robustness checks of the paper). & provisional \\
D25 & Nodes & Zone outlets used as candidate sampling sites must be structures that can be sampled. The other-nodes layer also holds tees, caps, chambers on force mains, and points where a pipe's slope, material, or installation date changes \citep{london2026answers}; an earlier zone outlet, WT7027, is an air release chamber on the Wonderland Rd force main. City sampling maintenance holes must have no drop structure \citep{london2024dsrm3}, and 256 maintenance holes in the catchment have no drop record. & Cuts are chosen only at pumping stations and at maintenance holes without a drop structure. Where there is no drop record, a maintenance hole has a drop if a sewer arrives 0.6 m or more above its outlet, the City's threshold for a drop \citep{london2024dsrm3}, and it is left out if those inverts are missing. The drop record decides where there is one: at WT1420 and WT2191, a 200 mm sewer arrives 5.9 m and 0.66 m above the outlet with no drop recorded. & provisional \\
D26 & Nodes & Node IDs reused for different structures far apart (42 city-wide, 23 in the catchment). Pipes of a 2017 subdivision (Heardcreek Trail, Red Pine Cross, and Tokala Trail) carry 16 IDs of a 2015 subdivision (FH204 to FH215, FH218, FH219, FH248, and FH7003) (Buroak Dr, Eagletrace Dr, Melsetter Way, and Coates Lane) 450 to 1,465 m away, although the maintenance-hole layer lists those structures under their own IDs (FH231 to FH245 and FH440). Read by ID, the two subdivisions are joined, which makes 8 false loops. & Pipe ends with one ID more than 50 m apart are split into one node per structure (e.g. FH207a and FH207b). A node with no maintenance-hole point takes its invert and type from its pipes, and an end that lies on another structure is then merged into it as in D01. Each split is listed in hydraulics/greenway/reused\_ids.csv and the build log. Pipe 144019, recorded FH212 to FH213, is drawn and graded the other way, so its node IDs are swapped; without the swap, FH213b has no outlet and the branch above it does not reach the plant. & provisional \\
D27 & Stations & A 13 m, 200 mm force main (126757) leaves node OS6007, a maintenance hole whose rim is recorded at its invert, and climbs 2.6 m to the 450 mm sewer at OS950, but no pumping station is recorded there. Without a pump, the sewage from the four nodes upstream floods at OS6007. & An ideal pump is added at OS6007, taken as a lift station. & provisional \\
D28 & Plant inlets & The Berkshire Village P.S. force main (112045, 600 mm, 1,164 m, from WT7021) ends at WT1560, 25 m from the low-level station WT6011 at the plant, and the data do not join them, so its network (1,082 nodes, about 21,600 people) is not in the WT6011 catchment. No station is recorded at WT7021. The plant's total daily flow, in the City's monthly operating summaries and in the monitoring data, includes the flow of every inlet. & WT1560 is joined to WT6011 by a 25 m link added to the data (pipe 900001), so that WT6011 carries the combined influent that the plant flow and the composites measure. An ideal pump at WT7021 sends the flow along the force main. The City confirms that the Berkshire Village P.S. discharges to the main headworks, and that the one inlet metered separately in the operating summaries is the south inlet, the 1,350 mm sewer through WT2203, not this force main \citep{london2026answers}. & resolved \\
D29 & Stations & Medway P.S. (WM6002) has two force mains: 600 mm along Windermere Rd (138271, 2000) toward the network ending at AD7010, and 400 mm (139920, 1972) toward Greenway. The City's 2025 report on Arva servicing says the station can direct flows to either the Greenway or the Adelaide plant, but not which it does in dry weather. About 38,400 people drain to the station. & All of the station's flow is sent to Greenway by the 400 mm main; the 600 mm main is left out. The City confirms that the station sends its flow mainly to Greenway, up to about 350 to 400 L/s, and diverts the rest to Adelaide \citep{london2026answers}; the modelled dry-weather flow at the station stays below that. & resolved \\
D30 & Pipes & Pipe 207149 (WT2359 to 5C7016) is recorded as rectangular with no height or width. & Taken as 300 mm round, the size of 5C7016's other outlet (207151). & provisional \\
D31 & Catchment & 38 pipes leave the catchment from nodes inside it. 15 start at summit maintenance holes, where two runs fall away from one structure on the ridge between catchments. 20 are gravity pipes from nodes with area upstream: most end at a single node where the data stop, likely relief or overflow connections, and a few lead toward the networks ending at OX8000, AD7010, and VH8000 (likely the Oxford, Adelaide, and Vauxhall plants). A 21st, from DN7009 to the downtown network ending at DN457, is inside the catchment once that network is joined (D32). 3 are force mains: Medway's (D29) and two short ones from the Dingman Creek stations to sanitary outfalls (WO6001 to WO5001, 300 mm, and WO6012 to WO5002, 700 mm). & Left out: the catchment keeps only pipes with both ends in it, the people on them are not counted, and in dry weather the flow is taken to go down the node's other outlet. Each is listed by swmmbuilder's boundary report. The two Dingman Creek force mains to outfalls are taken as emergency overflows, with no dry-weather flow; asked of the City. The DN457 network is joined to the catchment (D32). & open \\
D32 & Pipes & The 790 mm downtown trunk on Ridout St (pipe 129376, 1897) is recorded from DN454 to DN457 but drawn to maintenance hole DN921, at almost the same invert (237.76 m, against 237.78 m). DN921 starts the 1,050 mm trunk built in 2023 that runs down Ridout St and King St into the Greenway catchment, and no pipe is recorded as arriving at it. DN457 is in none of the node layers, and the only other pipe recorded to it, the 250 mm pipe 115350 from DN456 (1991), is drawn to a point 12 m from DN921. A 990 mm pipe from DN921 to DN758 (348485, 1916) is marked Removed. Without a connection, the downtown network (619 nodes, about 14,100 people) drains nowhere. The 1,050 mm trunk matches the 200 m, 1,050 mm trenchless sewer on Ridout St N from King St to Fullarton St in the City's tender for Downtown Loop Phase 2 (2021). & DN457, placed at the drawn end of pipe 115350, is joined to DN921 by a 12 m, 790 mm link added to the data (pipe 900002) at a slope of 0.001 from DN457's invert, so both pipes recorded to DN457 drain to DN921. Asked of the City. & provisional \\
D33 & Pipes & Pipe 133300 (900 mm, 25 m) joins OS1048, the head of the 1,200 mm Horton St trunk (D24), to OS1424, where Z02's outlet pipe 136335 arrives. Both maintenance holes have the same invert (235.906 m), so the pipe is almost flat (a fall of 0.025 m toward OS1424), and the data do not show which way it flows. & Kept as recorded. In the model the water level at OS1424 stands above OS1048, so the pipe flows from OS1424 to OS1048, against its drawn direction (about 15 L/s on average), and about a third of Z02's sewage reaches the plant through the Horton St trunk and OS2272 rather than through WT1420. The transport model follows the modelled flows; the population count on the network graph follows the drawn direction. To be asked of the City with D24. & open \\
D34 & Plant inlets & On dry days, the share of the plant's flow metered at the south (Westminster) inlet (the 1,350 mm sewer through WT2203) rose from about 28 \% in 2022 to 40 to 46 \% from the spring of 2023. The City suggests that a large industrial water user that started up in 2023 is the likely cause \citep{london2026answers}. & Not modelled: no flow records for a single user are available, so industrial zones keep the uniform loading per hectare. The model is calibrated to the plant's total flow, so its split between the two inlets, and with it the representation of zones at WT2203, may differ from the plant's. & open \\

\end{longtable}
\endgroup

\section{Hydraulic network model}
\label{si:networkmodel}
This section gives the details of the hydraulic network model of Section~\ref{sec:methods-network}.

\subsection{Construction with \texttt{swmmbuilder}}
\label{si:network}
\texttt{swmmbuilder} reads a city's sewer layers through a schema that maps the city's field names to its own, so the same code serves other cities. The London schema reads the pipe layer with the maintenance-hole, pumping-station, outfall, and other-node layers, in the City's projected coordinate system (EPSG:2958). The build for this study is \script{hydraulics/build_greenway.py}, with all settings in \script{config/params.yaml}.

\paragraph{Selection.} Pipes are kept if their flow type is sanitary and their construction status is built. Abandoned, proposed, and removed pipes are dropped, as are overflow pipes, which carry no dry-weather flow and would add spurious splits and dead ends. Corrections to individual pipes are applied before selection, so that a pipe the City still lists as proposed can be taken as built (\NetInServicePipes\ pipes) and a pipe can be removed (\NetDroppedPipes\ pipes).

\paragraph{Nodes.} Each node takes its type, invert, and rim elevation from its layer. Node IDs are normalized by stripping leading zeros, which changed between City exports. Two IDs whose points lie within \NetSnapTol\,m are merged, keeping the maintenance-hole ID, unless their inverts differ by more than \NetMaxInvertDiff\,m (pipes crossing rather than joining) or a pipe already joins them. Every merge is reported. Rim elevations outside \NetElevRange\,m, the range of ground levels in London, are treated as missing. The recorded rims are then compared with the ground of a 1\,m bare-earth elevation model from airborne lidar \citep{nrcan2026hrdem}. Over the \RimCompared\ catchment nodes with a rim above their invert, the recorded rim lies a median \RimOffset\,m above the ground, a constant that includes any difference of vertical datum and the height of the lids, and the middle half of the differences span only \RimIQR\,m. A rim that is missing, or recorded at or below its invert, is set to the ground plus that median, which fills \RimFilled\ nodes. A recorded rim more than \RimFlag\,m from the ground plus the median is flagged as implausible, \RimFlagged\ in all. A flagged rim recorded more than \RimReplaceBelow\,m below the ground is replaced by the ground plus the median, as is one more than \RimReplaceAbove\,m above it. The larger threshold above the ground keeps lids raised in fields, ravines, and easements. This replaces \RimReplaced\ rims, \RimReplacedBelow\ below the ground and \RimReplacedAbove\ above it. The \NetNoRim\ junctions still without a usable rim are given the median recorded depth of \NetMedianDepth\,m as their maximum depth.

\paragraph{Catchment.} The network is a directed multigraph in the direction of flow, with one edge per pipe, so parallel pipes are kept. The catchment is every node with a path to the plant. Its topology report lists the flow splits, the cycles, the force mains, and the dead ends, each dead end classified as capped, an outfall, a pumping station, or unexplained. This extraction is needed in London, where the catchments of the five treatment plants share the same data files.

\paragraph{Reused IDs and loops.} Some node IDs in the open data are used for two structures far apart, up to \NetReusedMaxSep\,m (issue D26). The pipes of a 2017 subdivision on Heardcreek Trail, Red Pine Cross, and Tokala Trail, for instance, carry the IDs of a 2015 subdivision more than a kilometre away. Read by ID, the two are joined, which creates false loops. The pipe ends that carry each ID are therefore grouped into structures, ends more than \SplitTolerance\,m apart belonging to different structures, and each structure becomes its own node, named by appending a letter to the ID (FH207a, FH207b). A structure with no point of its own in the node layers takes its invert and type from its pipes. Splitting runs before the merge of coincident IDs, so a pipe end that carries a mistyped ID but lies on another structure is then merged into that structure. Across the city \NetReusedIDs\ IDs are split into \NetReusedNodes\ nodes, \NetReusedIDsCatchment\ of the IDs in the catchment, and each split is listed with the build.

The \NetCycles\ loops that remain are in the data. On Grand Avenue, a 200\,mm local sewer leaves the 600\,mm trunk at OS772, 3.8\,m above the trunk's invert, runs through OS1013 to OS1301, and rejoins the trunk upstream at OS770. At the Pond Mills pumping station (issue D14), the 350\,mm force main discharges at PM171. Its flow goes on by the 675\,mm sewer, the main flow path \citep{london2026answers}, but a 200\,mm sewer also leaves PM171, 1\,m above its invert, and drains back to the station along Deveron Crescent, directly and by way of Edmunds Crescent, Worthington Avenue, and Glenroy Road; the two routes make two loops. In each loop, the link that closes it leaves a deeper pipe above the level of its flow and carries no flow in the model, so it is removed before transport and no flow-carrying link is cut.

\paragraph{Gaps.} The gap report found \NetGaps\ missing values in the catchment, and \NetGapsFilled\ were filled by opt-in rules; the rest are pipe-end inverts taken from the invert of the node. Pipe and drop-structure inverts outside \NetElevRange\,m are treated as missing. A missing node invert is interpolated by length between the nearest recorded nodes upstream and downstream, or, at the head of a run, set at a slope of \NetHeadwaterSlope\ from the node downstream. The 1,200\,mm trunk into the plant from the Horton Street sewer has no recorded inverts. The City supplied those of its three maintenance holes \citep{london2026answers}, and its last pipe continues the trunk's slope and drops into the plant's wet well, as the south (Westminster) inlet does. A missing pipe size is copied from the pipe downstream. The unknown shape code is taken as circular. A force main without a downstream invert discharges 200\,mm above the flow line of the receiving maintenance hole, the City design rule. Each filled value is written to a table with the rule and the source values.

\paragraph{Population.} The \DBCount\ DBs of London have a median of \DBMedianPop\ people, and the allocation places \CityPopulation\ people on the city's sanitary network. Force mains, which take no house connections, receive none of a DB's people. Missing or implausible connection counts are imputed from the median connections per metre of the DB's other pipes, and a DB whose pipes record no connections gives each of them one. A DB with no gravity pipe within \BlockPipeDistance\,m contributes no one, as a rural DB on septic systems would, unless its largest zoned land use is residential \citep{londonopendata}. Such a DB is served by private sewers and goes to its nearest gravity pipe if that pipe is within \BlockNearestMax\,m.

\paragraph{Pumping stations.} Each of the \NetPumps\ stations with a force main is an ideal pump at the station node that discharges into the first pipe of its force main. The force main is kept as a chain of full-flowing conduits with their mapped lengths, so that the transport operator sees its travel time. Their roughness is the City's Hazen--Williams coefficient for the diameter: 100 for 100--150\,mm, 110 for 200--250\,mm, 120 for 300--600\,mm, and 130 above 600\,mm. A station's invert is lowered to the lowest arriving pipe where the layer gives a higher value. Each pump discharges into a node at the station's position, with the invert of the upstream end of the force main. That node and the interior nodes of the force main may surcharge by up to \NetFmSurcharge\,m, so that the main can run under pressure. The open data give no pump capacities, wet-well sizes, or operating levels, so the ideal pump is an assumption. The City's design requirements support it in dry weather. Stations are sized to pass the peak hourly flow with the largest pump out of service, and wet wells are sized for a filling time of at least 30 minutes at the design average flow \citep{london2025dsrm4}, which is short against the daily cycle that a 24\,h composite integrates. The assumption may change if station data become available.

\paragraph{Loading.} Residential flow enters as a dry-weather flow ([DWF] in the SWMM input) at each loaded node, its mean times the hourly pattern of Section~\ref{si:diurnal}. Non-residential flow and infiltration enter as an external inflow ([INFLOWS]). Non-residential flow enters at the upstream nodes of the gravity pipes whose midpoints lie in each commercial, institutional, or industrial zone, shared by pipe length. A zone counts only its area within the footprint of the network, defined below. A zone with no pipe midpoint in it gives all its flow to its nearest gravity pipe. The flow enters as a time series of the hourly pattern of its land use scaled by the node's mean flow. A node that takes flow from more than one land use gets one series, the mean of their patterns weighted by their flows. The City's design allowances, 23{,}000\,L/ha/d for commercial and institutional land and 20{,}000\,L/ha/d for industrial land \citep{london2024dsrm3}, set the relative flow of each land use. A zone with no pipe midpoint in it is most likely a site on private sewers that the City's data do not show. Commercial flow follows the mean of measured shop, catering, and office water-use profiles \citep{lodi2026}, and institutional flow a measured nursing-home profile \citep{blokker2011}, which stands in for the round-the-clock care of the large institutional sites. No measured profile was found for industry, so industrial flow takes the office profile of \citet{blokker2011} as a placeholder. Infiltration enters as the steady baseline of the same inflow, and its total is calibrated to the plant (Section~\ref{sec:methods-calibration}). The City allowance is compared with it over the footprint of the network, the area within $d$ of a pipe with gaps narrower than about $d$ filled in, where $d=\NetFootprintD$\,m is twice the median pipe length, capped at \NetFootprintCapPct\,\% of the extent of the network. Infiltration is shared among the gravity pipes by length and placed at their upstream nodes.

\paragraph{How SWMM applies the loads.} SWMM adds a node's dry-weather flow and its external inflow, but varies them in different ways. A dry-weather flow is its mean times up to four multipliers, one each from a monthly, a daily, an hourly, and a weekend pattern. The patterns follow the clock of the run and repeat for as long as it lasts, and an hourly multiplier holds for the whole hour. A node can therefore carry only one hourly pattern as dry-weather flow, so the non-residential flow, with patterns of its own, enters as an external inflow. An external inflow is a time series times a scale factor, plus a baseline that may follow a pattern of its own. A baseline pattern would also hold for whole hours, but a node has only one baseline, which carries the infiltration. The time series is given in hours from the start of the run and does not repeat. SWMM interpolates it linearly between its points and takes it as zero after its last point. Each non-residential series therefore has two points in every hour, at its start and one minute before its end, so that the multiplier holds for the hour and changes over its last minute. The series is written out for every day of the run, with a closing point at its end. These behaviours are checked in a short SWMM run (\script{tests/test_swmm_loading.py}). The routing continuity table of the SWMM report lists the dry-weather and external inflows separately, so each total can be checked against its input.

\paragraph{Inverts and offsets.} A node's invert is the lowest invert of the pipes connected to it, including the drop-structure inverts of the pipes entering it, so that every pipe sits at or above its nodes. Each conduit is attached to its nodes with offsets, its own invert minus the node's, so that it keeps its recorded inverts. A junction's maximum depth is its rim elevation minus its invert, or the median depth where the rim is not usable.

\paragraph{SWMM settings.} Dynamic-wave routing for three days of repeating loading, with results reported every \ReportStep\,s. The third day is analyzed, after a check that its flows repeat those of the second (Section~\ref{si:hydraulics-results}). The gravity pipes use a Manning coefficient of \ManningN, the City's design value for concrete and polyvinyl chloride pipe \citep{london2024dsrm3}. The routing step is variable, set by a Courant factor of \SwmmVariableStep, between \SwmmMinStep\ and \SwmmRoutingStep\,s, and conduits are lengthened to a \SwmmLengthening\,s step. The inertial terms are kept in full (no inertial damping), flow is limited to normal flow when either the slope or the Froude number criterion is met, and force mains use the Hazen--Williams equation. Full conduits are treated with SWMM's Preissmann slot method \citep{rossman2022}, because the default surcharge algorithm did not converge at the nodes where the ideal pumps discharge into their force mains. The minimum surface area of a node is SWMM's default. Each step allows up to \SwmmMaxTrials\ trials with a head tolerance of \SwmmHeadTol\,m, steady periods are not skipped, the system and lateral flow tolerances are \SwmmSysFlowTol\ and \SwmmLatFlowTol\,\%, and the run uses \SwmmThreads\ threads. Flows are in litres per second. The network starts empty, there is no rainfall, runoff, or evaporation, and results are reported from the start of the second day. Only hourly patterns are used, so the calendar dates of the run do not matter. SWMM's dynamic-wave solver accepts only one inlet link at an outfall, so the plant inlet is a junction that drains through a \NetDummyLength\,m dummy conduit at a slope of \NetDummySlopePct\,\% to a free outfall.

\paragraph{Eligible cut nodes.}\label{si:cutnodes} A zone can only be cut at a node that could be sampled, a pumping station or a maintenance hole without a drop structure, which the City rules out at maintenance holes used for its sampling \citep{london2024dsrm3}. Where the data have no drop record, a maintenance hole is taken to have one when a sewer arrives 0.6\,m or more above its outlet, the difference at which the City requires a drop \citep{london2024dsrm3}, and it is left out when those inverts are missing. The other nodes in the data are tees, caps, chambers on force mains, and points where a pipe's slope, material, or installation date changes \citep{london2026answers}.

\paragraph{Zoning.}\label{si:zoning} Each node drains along its leaving pipe with the largest maximum flow in the SWMM run, so the network of each sewer arriving at the plant is a tree with its root at the arriving end. The tree is reduced to its roots and to the eligible nodes with more than a small share of the population upstream, a limit that does not change the optimum. For bounds $L$ and $U$ on the zone population, the dynamic program keeps at each node a table of the pairs (number of cuts above the node, population still flowing on below it) that some choice of cuts in its subtree can give with every closed zone between $L$ and $U$. Working down from the upstream ends, the tables of the branches that join at a node are combined, and the node is then either cut, which closes a zone of its own population and what flows into it, or left uncut. The roots are always cut, and the bounds are feasible if the roots together can give exactly \ZoneCount\ cuts. Populations are rounded to a fine grid for the tables. The least feasible $U$ never decreases as $L$ grows \citep{lucertini1993}, so the search steps through the values of $L$ at which it changes and keeps the step with the least $U-L$. This finds the most uniform partition exactly, up to the rounding of the populations to the grid. Several sets of cuts may give that range. A second pass of the same program keeps, for each pair in a table, the least sum of $(s_z-1/\ZoneCount)^2$ over the zones already closed, where $s_z$ is a zone's share of the population, and traces the cuts back from the roots.

\subsection{Diurnal sanitary pattern}
\label{si:diurnal}
The hourly multipliers are the mean hourly water use per household in Fig.~1d of \citet{abubakar2021}, divided by their mean (Table~\ref{tab:si-diurnal}). The pattern peaks at \DiurnalPeakHour\ at \DiurnalMax\ times the mean and falls to \DiurnalMin\ times the mean overnight. The data are hourly smart-meter readings from 11,528 households of one water company in England, January to May 2020, and the values are printed on the bars of the figure. The period includes the first two months of the COVID-19 lockdown, which moved the morning peak later and raised daytime use. The data are of water use, not wastewater, but outdoor use is small in these months. Only the shape is used. The daily volume, \LitresPerCapita\,L per person, is the average residential use of drinking water in Ontario in 2024 \citep{statcan2026water}. A household pattern is the right input at a node, because the network itself attenuates it on the way to the plant \citep{butlergraham1995}.

\begin{table}[h]
\centering
\caption{Hourly sanitary flow multipliers (unit mean), from \citet{abubakar2021}, Fig.~1d. Each value applies from the hour shown to the next.}
\label{tab:si-diurnal}
\begin{tabular}{cccccc}
\toprule
Hour & Multiplier & Hour & Multiplier & Hour & Multiplier \\
\midrule
\DiurnalTableRows
\bottomrule
\end{tabular}
\end{table}

\subsection{Dry-weather flow at the plant}
\label{si:dryweather}
A day is taken as dry when precipitation is below \DryRuleMm\,mm on each of the \DryRuleDays\ days ending with it and there is no snow on the ground, which excludes snowmelt. The reference dry-weather flow is the median over the \HydPlantRefDays\ dry sampling days in all seasons, \HydPlantFlow${}\times10^{3}$\,m$^3$/d (interquartile range \HydPlantFlowLo--\HydPlantFlowHi). The plant's diurnal range is taken from the ratios of the daily maximum and minimum rates to the daily mean on the \HydPlantPeakDays\ dry days of the plant summaries.

Two flow records are used. The monitoring data give the daily mean flow at Greenway on each sampling day, from \DryFlowFirstMonth\ to \DryFlowLastMonth. The City's monthly plant summaries give the daily total flow and the instantaneous maximum and minimum rates for each of the \HydPlantSummaryDays\ days from \HydPlantFirstMonth\ to \HydPlantLastMonth. Rainfall and snow on the ground come from the LONDON CS station (climate ID 6144478) at the airport. The other airport stations report no precipitation for these years. Days with no precipitation value are treated as unknown, never as dry.

The definition of dry-weather flow quoted by \citet{butler2025}, seven days without rain after seven days with no more than 0.25\,mm on any day, leaves only \DryStrictDays\ of the sampling days, so it is too strict for this record. A rule of \DryAltRuleDays\ days below \DryAltRuleMm\,mm gives a median within \DryAltRuleDiffPct\,\% of the \DryRuleDays-day rule. On \HydPlantSpikeDays\ dry days the plant summaries record a daily maximum of more than \HydPlantSpikeRatio\ the daily mean, up to \HydPlantSpikeMax\ times, which is probably a meter or pumping artefact, so the peaking ratios are summarized by medians and quartiles.

The station gives no snow-on-ground value on many days, and such a day counts as having no snow. Of the \SnowRefDays\ dry sampling days, \SnowNoRecordDays\ have no snow record, \SnowNoRecordWinterDays\ of them from November to April. These winter days could include snowmelt. Leaving them out lowers the reference flow from \SnowBaseFlow\ to \SnowAltFlow${}\times10^{3}$\,m$^3$/d on \SnowAltDays\ days, which would lower the calibrated infiltration by about \SnowAltDeltaG\,L/s and the non-residential flow by about \SnowAltDeltaN\,L/s. The shift comes mainly from the season rather than from snowmelt. Leaving the days out removes most of the winter and spring days, when the flow is highest, and leaves a median weighted toward summer. Within a month, the dry days with no snow record carry no more flow than those whose record shows no snow. In February, March, and April their median flows are \SnowFebNoRecord, \SnowMarNoRecord, and \SnowAprNoRecord${}\times10^{3}$\,m$^3$/d, against \SnowFebRecorded, \SnowMarRecorded, and \SnowAprRecorded. On the plant's winter dry days, the minimum rate over the mean is higher with no snow record, \SnowMinNoRecord\ against \SnowMinRecorded, which steady snowmelt arriving overnight would also give. The difference does not hold from month to month, however. It comes mostly from February, \SnowMinFebNoRecord\ on \SnowMinFebNoRecordDays\ days with no snow record against \SnowMinFebRecorded\ on \SnowMinFebRecordedDays\ recorded days, and it reverses in April (\SnowMinAprNoRecord\ against \SnowMinAprRecorded) and December (\SnowMinDecNoRecord\ against \SnowMinDecRecorded), whereas snowmelt would raise the days with no record in every winter month. The calibration target is the median over the plant's dry days in all seasons, and leaving out the winter days with no snow record \SnowMinChangeText. The rule is therefore kept, and the infiltration it implies may include a little snowmelt. The comparison is in \script{scenarios/dry_weather_snow_check.py}.

Table~\ref{tab:si-dryweather} gives the dry days by month. The flow is highest from February to April and lowest in late summer and autumn, and the plant's minimum rate over its mean is lowest from September to December. Both patterns are consistent with seasonal groundwater infiltration, which the model holds steady at its calibrated all-season value.

\begin{table}[h]
\centering
\caption{Dry days by month. Monitoring data: number of dry sampling days and the median of their daily mean flows. Plant summaries: number of dry days, the median of their daily mean flows, and the medians of two daily ratios. For each day, the ratios are the day's maximum and minimum rates divided by its mean rate, and the table gives the median of each ratio over the month's dry days. Flows are in 10$^3$\,m$^3$/d.}
\label{tab:si-dryweather}
\begin{tabular}{lrrrrrr}
\toprule
 & \multicolumn{2}{c}{Monitoring data} & \multicolumn{4}{c}{Plant summaries} \\
\cmidrule(lr){2-3}\cmidrule(lr){4-7}
 & & & & & \multicolumn{2}{c}{Median daily ratio} \\
\cmidrule(lr){6-7}
Month & Days & Median flow & Days & Median flow & Max/mean & Min/mean \\
\midrule
\DrySeasonRows
\bottomrule
\end{tabular}
\end{table}

\subsection{Calibration of infiltration and non-residential flow}
\label{si:calibration}
Groundwater infiltration and the total non-residential flow are not measured in the catchment, so both are calibrated to the plant. Infiltration is steady and is shared among the gravity pipes by length. The plant's dry days give two targets, the reference dry-weather flow and the median of the plant's lowest daily rate as a fraction of its daily mean. The plant's minimum is an instantaneous value, and the model's outlet flow is reported every \ReportStep\,s, so the two are comparable. The calibration follows the minimum night-flow method, which takes the night minimum in dry weather as mostly groundwater \citep{epa2014ii}. The wastewater still arriving at that hour is taken from the model, because the method otherwise overstates the infiltration \citep{debenedittis2005,boguslawski2022}. Infiltration reaches the outlet unchanged, so the outlet mean is $Q_{\mathrm{I}} + Q_{\mathrm{R}} + Q_{\mathrm{N}}$ and its minimum is $Q_{\mathrm{I}} + a(Q_{\mathrm{R}}+Q_{\mathrm{N}})$. Here $Q_{\mathrm{I}}$ is the infiltration, $Q_{\mathrm{R}}$ the residential flow, $Q_{\mathrm{N}}$ the non-residential flow, and $a$ the fraction of the mean wastewater flow still arriving at the outlet minimum after routing. With $Q_{\mathrm{R}}$ fixed by the population, the two targets fix $Q_{\mathrm{I}}$ and $Q_{\mathrm{N}}$ for a given $a$. The fraction $a$ depends on the flows themselves, so the model is rebuilt and rerun with the new $Q_{\mathrm{I}}$ and $Q_{\mathrm{N}}$, up to \CalMaxIter\ times, until both change by less than \CalTolLs\,L/s.

Each iteration solves the two targets for $Q_{\mathrm{I}}$ and $Q_{\mathrm{N}}$ given the fraction $a$ from the latest run, rebuilds the model, reruns it, and repeats. Before solving, the targets are scaled by the ratio of the model's inflow to its outlet mean, $(Q_{\mathrm{I}}+Q_{\mathrm{R}}+Q_{\mathrm{N}})/\bar Q$, so that the flow lost to flooding and to the routing continuity error is put back.

The calibrated totals are $Q_{\mathrm{I}}=\NetInfiltrationLs$ and $Q_{\mathrm{N}}=\NonresLs$\,L/s. The run analyzed in the paper uses them, and its $a$ is \CalResidual. Its flow at the plant is compared with both targets in Section~\ref{si:hydraulics-results}.

\subsection{Model flow at the plant}
\label{si:hydraulics-results}
This section gives the results behind Section~\ref{sec:results-representation} on the flow the calibrated model carries.

The calibration divides the plant's dry-weather flow into \NetInfiltrationLs\,L/s of groundwater infiltration, \NetSanitaryLs\,L/s of residential flow, and \NonresLs\,L/s of non-residential flow. Infiltration is therefore \InfiltrationSharePct\,\% of the dry-weather flow. At the hour of lowest flow at the plant, wastewater is still arriving at \CalResidual\ times its mean rate (the fraction $a$ of Section~\ref{si:calibration}), and infiltration makes up the rest. An infiltration share of this size lies within reported ranges. Infiltration and inflow are 20--55\,\% of the flow over the year in trunk sewers near Atlanta \citep{pangle2022}, extraneous water is 38--53\,\% of plant inflow in a Polish separate system \citep{boguslawski2022}, and groundwater infiltration reaches about 70\,\% where groundwater is high \citep{ye2023}. The City of London's design allowance for infiltration, \InfiltrationRate\,L/s/ha \citep{london2024dsrm3}, would give \NetDesignInfiltrationLs\,L/s over the network footprint. That is more than the plant's lowest dry-day flow in most months, so the design allowance cannot describe the actual dry-weather infiltration and serves only as an upper bound.

The model's mean flow on the third day is \HydDayThreeFlow${}\times10^{3}$\,m$^3$/d, \HydModelOverPlantPct\,\% of the plant's dry-weather flow. Its peak is higher than the plant's, and its minimum matches the plant's by construction. The maximum rate is \HydMaxOverMean\ and the minimum \HydMinOverMean\ times the mean, against medians of \HydPlantMaxOverMean\ (interquartile range \HydPlantMaxOverMeanLo--\HydPlantMaxOverMeanHi) and \HydPlantMinOverMean\ (\HydPlantMinOverMeanLo--\HydPlantMinOverMeanHi) on the plant's dry days. The plant's dry-weather flow is seasonal, from \DrySummerLo--\DrySummerHi${}\times10^{3}$\,m$^3$/d in July to October to \DrySpringLo--\DrySpringHi\ in February to April (Section~\ref{si:dryweather}). The calibrated infiltration is steady and matches the all-season median, so the model sits above the summer flow and below the spring flow. The daily flow repeats from the second day to the third, whose daily means differ by \HydDayAgreeMeanPct\,\%. The rate at a given time of day repeats less closely. \HydDayAgreeText, and hourly means differ by up to \HydDayAgreeHourlyPct\,\%. A 24\,h composite averages over the day, so it depends mainly on the daily totals. Flooding is \HydFloodingText\,\% of the inflow and the routing continuity error is \HydContinuityPct\,\%. The network delays and spreads the household pattern (Fig.~\ref{fig:hydraulics}). The morning peak at the nodes, about \DiurnalMax\ times the mean, arrives at the plant about an hour later and at about half that height, and the overnight minimum is filled by the steady infiltration and by flow still in transit.

\begin{figure}[htbp]
  \centering
  \includegraphics[width=0.62\linewidth]{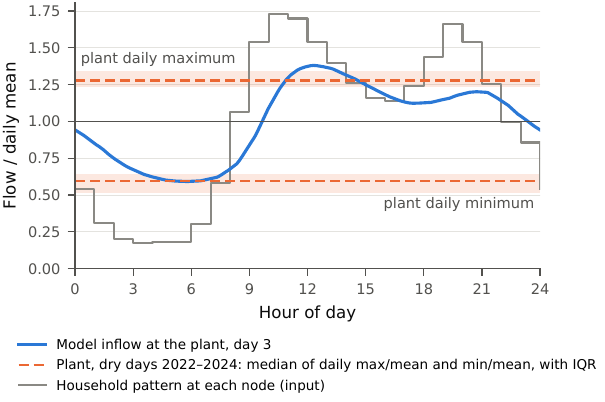}
  \caption{Modelled inflow to the Greenway plant on the third day, divided by its daily mean, against the household pattern applied at each node. For each of the \HydPlantPeakDays\ dry days of the plant summaries, \HydPlantFirstMonth\ to \HydPlantLastMonth, the day's maximum and minimum rates are divided by its mean rate. The dashed lines are the medians of these two daily ratios, the upper for the maximum and the lower for the minimum, and the shading is their interquartile range.}
  \label{fig:hydraulics}
\end{figure}

\section{Computation of the transport operator}
\label{si:operator}
The concentration at a site is
\begin{equation}
  C_s(t) = \frac{1}{Q_s(t)} \sum_{n}\int G_{s,n}(t, t'; k)\, R_n(t')\,\mathrm{d}t',
  \label{eq:operator}
\end{equation}
where $R_n(t')$ is the mass rate released at node $n$ at time $t'$ (Eq.~\eqref{eq:source}), $Q_s(t)$ is the flow arriving at site $s$, and $G_{s,n}$ is the fraction of a parcel released at $(n,t')$ that arrives at $s$ at $t$, multiplied by $e^{-k t_{\mathrm{tr}}}$ for its travel time $t_{\mathrm{tr}}$. $G$ is computed once from the hydraulics, by tracking parcels released from every node and dividing them among the outlets of a node in proportion to their flows.

Within each link, the transport of Section~\ref{sec:methods-transport-model} is described by advection without dispersion,
\begin{equation}
  \frac{\partial (AC)}{\partial t} + \frac{\partial (QC)}{\partial x} = -kAC,
  \label{eq:advection}
\end{equation}
where $C$ is the concentration, $A$ the flow area, $Q$ the flow rate, and $x$ the distance along the link. With no inflow along a link, a parcel of water therefore keeps its biomarker concentration as it travels, apart from a decay factor $e^{-k t_{\mathrm{tr}}}$ over its travel time $t_{\mathrm{tr}}$. At a node, the flows arriving from upstream links mix completely, so the concentration leaving the node is their flow-weighted mean. This is the standard description of transport in water-quality models of drinking-water networks, written here with a flow area that varies in time, as it does in a partly full sewer, and neglecting dispersion matters only where flow is slow in long pipes \citep{rossman1996}. With continuity, $\partial A/\partial t + \partial Q/\partial x = 0$, Eq.~\eqref{eq:advection} becomes
\begin{equation}
  \frac{\partial C}{\partial t} + v\,\frac{\partial C}{\partial x} = -kC,
  \label{eq:advection-velocity}
\end{equation}
with $v = Q/A$ the flow velocity, so the flow area enters only through the velocity, which the sewer model reports for each link at each time.

For an instantaneous sample, each row of $G$ is the adjoint state of \citet{wagner2015}, the sensitivity of the sampled concentration to a unit release at each node and time. It could be computed backwards, one run per sample. Here it is built forwards, once for all candidate sites, by tracking parcels released from every node.

A parcel moves through each link at the link's velocity at the current time. Its position in link $l$ is the time integral of the velocity, $X_l(t)=\int v_l\,\mathrm{d}t$, and it leaves the link when $X_l$ has grown by the link length. Velocities below \MinVelocity\,m/s are raised to that value so that every parcel eventually leaves a stagnant link. In a force main the velocity is the flow divided by the full-pipe area. At a node with several outlets, a parcel is divided among them in proportion to their flows at the time it arrives, and the parts travel on independently, which keeps the operator linear. The mass arriving at a site is split between the two nearest output times in proportion to its distance from each, which conserves mass and avoids the aliasing of nearest-time counting. In the computation, Eq.~\eqref{eq:operator} is evaluated on the \ReportStep\,s reporting grid of the hydraulics. Each node releases a parcel at every grid time over the two days that end with the analyzed day, carrying the mass $R_n(t')\,\Delta t$, so the integral becomes a sum that is exact for the hourly loading pattern except within the step where the pattern changes. The operator reproduces the analytic solution for a single pipe, at constant and varying velocity, and conserves mass to a relative error of $10^{-12}$ when there is no decay.

The operator requires a network without cycles in which every link carries flow in one direction, so each link is oriented by the sign of its mean flow and links that carry no flow are removed. This opens the \NetCycles\ loops of the network, each of which closes through a link that carries no flow (Section~\ref{si:network}). A cycle that the orientation itself creates, where a link's mean flow runs against its recorded direction, is cut at its link with the least mean flow. Nodes that then no longer reach the plant are removed with their small inflow.

Parcels are released over the second and third days and collected over the third, so the composite includes every arrival with a travel time up to one day. Longer travel times are rare. The longest is \TransMaxTravelH\,h, on a few small branches, and only \TransLateMassPct\,\% of the shed mass takes more than a day to reach the plant. The composite on the third day misses \TransMissedMassPct\,\% of the shed mass, which changes no zone's share of the plant composite by more than \TransLateZoneMaxPP\ percentage points.

Fig.~\ref{fig:representation} shows the share of each zone in a composite at the plant and in each of the four streams that reach it, the arriving sewers WT1420 and OS2272, the south (Westminster) inlet, WT2203, and the force main of the Berkshire Village pumping station, WT6005. At every candidate site, the representation fractions were also compared with each zone's share of the people upstream of the site, counted on the network graph with flow splits shared by their maximum flows. The one exception to close agreement is \IncMaxZone\ at \IncMaxSite, where the transport model gives the zone a fraction of \IncMaxWPct\,\% and the graph gives none, because in the hydraulic model part of the zone's sewage reaches that site through a flat pipe that flows against its drawn direction. Pipe 133300 joins the end of \IncMaxZone's outlet pipe at OS1424 to OS1048, the head of the Horton Street trunk that ends at \IncMaxSite, at the same invert. In the model the water level at OS1424 stands above OS1048, so the pipe carries part of the zone's sewage into that trunk, while the graph follows the pipe's drawn direction (issue D33 in Table~\ref{tab:si-dataissues}). A design built on these graph shares, which have no travel time, timing within the day, or decay, gives nearly the same results as one built on the transport model. Separating every pair takes \IncGreedyPop\ site-days instead of \IncGreedyTransport, and seven days at every site name the hot zone in \IncAllSevenPop\,\% of runs, against \IncAllSevenTransport\,\% with the transport model.

\begin{figure}[htbp]
  \centering
  \includegraphics[width=0.62\linewidth]{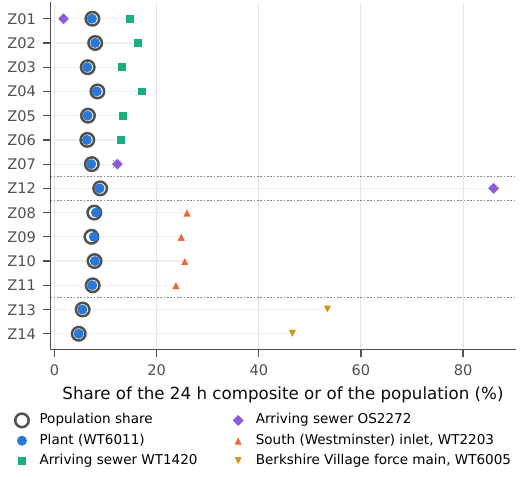}
  \caption{Share of each zone in a time-proportional 24\,h composite at the plant and in the four streams that reach it, against the zone's share of the catchment population. The zones are grouped by the stream that carries most of their sewage. A sample from a stream represents only the zones that drain to it, each in proportion to its population.}
  \label{fig:representation}
\end{figure}

\section{Information about the contrasts}
\label{si:schur}
The hydraulics repeat from day to day, so every composite at a site has the same row of sensitivities to $(\boldsymbol{\beta}, m, \ln k)$,
\begin{equation}
  \mathbf{j}_s = \left[\, \mathbf{w}_{s}\mathbf{H},\; 1,\; \partial\ln\bar C_c/\partial\ln k \,\right],
  \label{eq:row}
\end{equation}
the responses of the log composite to the contrasts, the level, and the decay rate, where $\mathbf{w}_s = (W_{s,1}, W_{s,2}, \dots)$ holds the representation fractions of site $s$ (Eq.~\eqref{eq:representation}). The plan's information adds these rows, each weighted by the days at the site and the inverse of its noise variance,
\begin{equation}
  \mathbf{F} = \sum_s \frac{n_s}{\sigma_s^2}\, \mathbf{j}_s^\top \mathbf{j}_s + \mathbf{F}_{\mathrm{prior}},
  \label{eq:fisher}
\end{equation}
where $\mathbf{F}_{\mathrm{prior}}$ is zero except for $1/(\ln\KPriorFactor)^2$ on the diagonal at $\ln k$, the information of the prior on the decay rate. The information left for the contrasts once the level and the decay rate are estimated is the Schur complement of $\mathbf{F}$,
\begin{equation}
  \mathbf{S} = \mathbf{F}_{\beta\beta} - \mathbf{F}_{\beta n}\mathbf{F}_{nn}^{-1}\mathbf{F}_{n\beta},
  \label{eq:schur}
\end{equation}
where $\mathbf{F}$ is split into blocks for the contrasts ($\beta$) and the nuisance parameters $\mathbf{n} = (m, \ln k)$, and the subscripts pick out the blocks. Its inverse, $\mathbf{S}^{-1}$, is the smallest covariance of the contrasts that any unbiased analysis of the plan can reach (the Cram\'er--Rao bound).

Each entry of the row $\mathbf{j}_s$ of Eq.~\eqref{eq:row} follows from the chain rule through the log shedding factors of the zones. Eq.~\eqref{eq:representation} gives $\partial\ln\bar C_c/\partial\ln f_z = W_{s,z}$, and Eq.~\eqref{eq:contrasts} gives $\ln\lambda + \ln f_z = m + \sum_j H_{z,j}\beta_j$, so, with $\lambda$ fixed, $\partial\ln f_z/\partial\beta_j = H_{z,j}$ and $\partial\ln f_z/\partial m = 1$. The response to contrast $j$ is therefore $\sum_z W_{s,z}H_{z,j}$, and over all the contrasts these form the row $\mathbf{w}_s\mathbf{H}$. The response to the level is $\sum_z W_{s,z} = 1$, because the shares sum to one. The response to the decay rate, $\partial\ln\bar C_c/\partial\ln k$, is computed by forward-mode automatic differentiation through the transport operator.

The parameters of the design are ordered as $(\boldsymbol\beta, \mathbf{n})$, the $N_{\mathrm{zones}}-1$ contrasts first and the nuisance parameters $\mathbf{n} = (m, \ln k)$ last. The Fisher information of Eq.~\eqref{eq:fisher} is split into blocks to match,
\begin{equation}
  \mathbf{F} = \begin{pmatrix} \mathbf{F}_{\beta\beta} & \mathbf{F}_{\beta n} \\ \mathbf{F}_{n\beta} & \mathbf{F}_{nn} \end{pmatrix},
  \label{eq:si-blocks}
\end{equation}
where $\mathbf{F}_{\beta\beta}$ is the information about the contrasts if the level and the decay rate were known, $\mathbf{F}_{nn}$ is the information about the nuisance parameters, and $\mathbf{F}_{\beta n} = \mathbf{F}_{n\beta}^\top$ measures how far a change in the contrasts can be mimicked by a change in the nuisance parameters. $\mathbf{F}_{nn}$ is always invertible, because every composite informs the level and $\mathbf{F}_{\mathrm{prior}}$ informs the decay rate.

The Cram\'er--Rao bound for all the parameters together is $\mathbf{F}^{-1}$, and the bound for the contrasts is its top-left block, not $\mathbf{F}_{\beta\beta}^{-1}$. Write the inverse in the same blocks as
\begin{equation}
  \mathbf{F}^{-1} = \begin{pmatrix} \mathbf{X} & \mathbf{Y} \\ \mathbf{Y}^\top & \mathbf{Z} \end{pmatrix}.
\end{equation}
The bottom block row of $\mathbf{F}\mathbf{F}^{-1} = \mathbf{I}$ gives $\mathbf{F}_{n\beta}\mathbf{X} + \mathbf{F}_{nn}\mathbf{Y}^\top = \mathbf{0}$, so $\mathbf{Y}^\top = -\mathbf{F}_{nn}^{-1}\mathbf{F}_{n\beta}\mathbf{X}$. The top block row gives $\mathbf{F}_{\beta\beta}\mathbf{X} + \mathbf{F}_{\beta n}\mathbf{Y}^\top = \mathbf{I}$. Substituting the first into the second gives
\begin{equation}
  \left(\mathbf{F}_{\beta\beta} - \mathbf{F}_{\beta n}\mathbf{F}_{nn}^{-1}\mathbf{F}_{n\beta}\right)\mathbf{X} = \mathbf{I},
\end{equation}
so the covariance bound for the contrasts is $\mathbf{X} = \mathbf{S}^{-1}$, with $\mathbf{S}$ the Schur complement of Eq.~\eqref{eq:schur}.

The subtracted term is the information that the composites spend telling the contrasts apart from the level and the decay rate. With one contrast and one nuisance parameter, $\mathbf{F}$ has entries $a$ and $c$ on the diagonal and $b$ off it, and $S = a - b^2/c$. The nuisance parameter costs nothing when $b = 0$, and $S$ falls to zero, so the contrast is not identified, when $b^2 = ac$ and the two parameters change the composites in the same way. The code computes $\mathbf{S}$ in \texttt{score} of \script{scenarios/greenway_design.py}.

\subsection{Greedy search}
\label{si:greedy}
A plan is the vector $\mathbf{n}$ of the days at each of the $N_{\mathrm{sites}}$ candidate sites. Both searches start from one day at the plant, $\mathbf{n}^{(0)} = \mathbf{e}_p$, and add one site-day per step,
\begin{equation}
  \mathbf{n}^{(t+1)} = \mathbf{n}^{(t)} + \mathbf{e}_{s_t},
  \qquad
  s_t = \operatorname*{arg\,lexmax}_s\; \mathbf{g}\!\left(\mathbf{n}^{(t)} + \mathbf{e}_s\right),
  \label{eq:si-greedy}
\end{equation}
where $\mathbf{e}_s$ adds one day at site $s$, and the lexicographic maximum takes the largest first component of $\mathbf{g}$, breaks ties on the second, and then on the third. The search for the precision plan uses
\begin{equation}
  \mathbf{g}_P(\mathbf{n}) = \Big( r(\mathbf{n}),\; D_s(\mathbf{n}),\; \ln\det\big(\mathbf{F}(\mathbf{n}) + \varepsilon\mathbf{I}\big) \Big),
\end{equation}
where $r$ is the number of identified contrasts, the rank of $\mathbf{S}$, and $\varepsilon = \GreedyRidge$ is a small ridge that keeps the last component finite while $\mathbf{F}$ is singular. The last component decides the steps before every contrast is identified, when $D_s$ is $-\infty$ for every candidate. The search runs for $\GreedyBudgetPerSite N_{\mathrm{sites}} - 1$ steps. The search for the separation plan uses
\begin{equation}
  \mathbf{g}_H(\mathbf{n}) = \Big( \#\{(i,j) : i \ne j,\ \delta_{ij}(\mathbf{n}) \ge \SepThreshold\},\;\; \sum_{i \ne j} \min\!\big(\delta_{ij}(\mathbf{n})/\SepThreshold,\, 1\big),\;\; \min_{i \ne j} \delta_{ij}(\mathbf{n}) \Big),
\end{equation}
with $\delta_{ij}$ from Eq.~\eqref{eq:separation}. It stops when every pair of zones is separated, or after \GreedyHotCap\ steps. Both searches are in \script{scenarios/greenway_design.py}.

Fig.~\ref{fig:map-uncertainty} maps the standard deviation of each zone for three of the plans of Section~\ref{sec:results-precision}.

\begin{figure}[htbp]
  \centering
  \includegraphics[width=\linewidth]{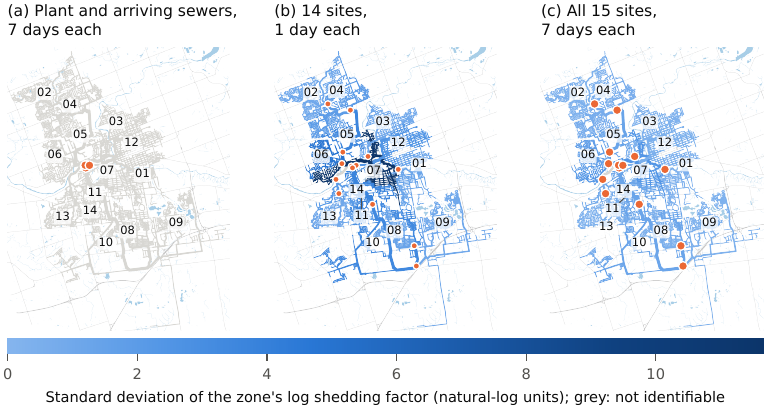}
  \caption{Standard deviation of each zone's log shedding factor, relative to the mean of the zones, for three plans. Grey zones are not identifiable. Dots are the sampled sites, sized by the number of days. (a) The plant and its arriving sewers identify no zone. (b) One day at each of the \DesignFullRankSites\ sites of the precision plan identifies every zone. (c) Seven days at all \TransCandidateSites\ candidate sites.}
  \label{fig:map-uncertainty}
\end{figure}

Fig.~\ref{fig:map-separability} maps, for three plans, the number of other zones from which a hot spot in each zone is separable. From the plant alone a hot spot cannot be told apart from any other zone. With the \PlantArrivingSewers\ arriving sewers, a hot spot in one of the \InletOneZoneCount\ zones of WT2203 is separable from the \InletOneSepCount\ zones outside them, and from none of its own. A hot spot in \InletThreeZone, which makes up \InletThreeZoneShare\ of the flow of OS2272, is separable from every other zone. The \InletTwoZoneCount\ zones of WT1420 and the \ForceMainZoneCount\ zones of the WT6005 force main, which this plan does not sample, are separable only from the \InletOneZoneCount\ zones of WT2203 and from \InletThreeZone, and not from one another. The separation plan separates every zone from every other.

\begin{figure}[htbp]
  \centering
  \includegraphics[width=\linewidth]{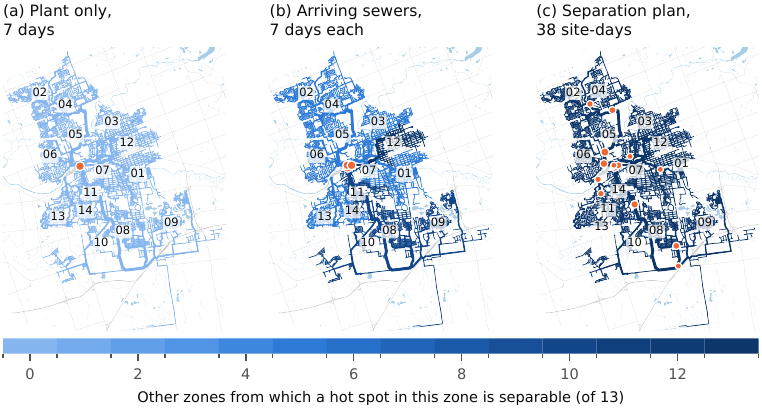}
  \caption{Number of other zones from which a \HotSpotFactor-fold hot spot in each zone is separable by at least $\SepThreshold\sigma$, for three plans. Dots are the sampled sites, sized by the number of days. (a) The plant. (b) The arriving sewers. (c) The separation plan.}
  \label{fig:map-separability}
\end{figure}

Fig.~\ref{fig:zone-tree}a shows how the zones drain into one another on the drainage tree of Section~\ref{sec:methods-zones}, and the flow that a split, or a pipe that flows against its drawn direction, sends into the outlet of a zone off the main path. A zone whose outlet carries such flow is a pass-through zone even if no zone drains into it on the main path. Fig.~\ref{fig:zone-tree}b shows which zone the best guess of the separation plan names when each zone is hot. Of its wrong guesses, \ConfSepNeighbourPct\,\% name a zone directly upstream or downstream of the hot one, against \ConfNeighbourChancePct\,\% if they were spread evenly over the other zones. Seven days at every candidate site make fewer wrong guesses, and \ConfAllSevenNeighbourPct\,\% of them name such a neighbour.

\begin{figure}[htbp]
  \centering
  \includegraphics[width=\linewidth]{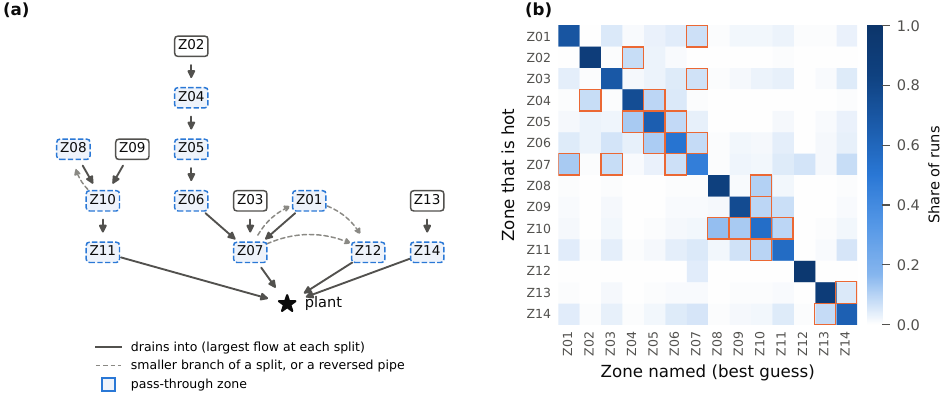}
  \caption{(a) The zones on the drainage tree, with the plant at the bottom. Solid arrows follow the pipe with the largest flow at each split. Dashed arrows are flow that the smaller branch of a split, or a pipe that flows against its drawn direction, sends into another zone's outlet, at least \SplitShareMinPct\,\% of the composite there. Dashed boxes are the pass-through zones. (b) Share of runs in which the separation plan's best guess names each zone, by the zone that is hot, with normal errors, no background, and $\kappa$ known (\LocNRep\ runs per zone). Each row sums to one. Outlined cells are zones directly upstream or downstream of the hot one in (a).}
  \label{fig:zone-tree}
\end{figure}

\section{Strength of a neighbourhood hot spot}
\label{si:kappa}
The hot-spot factor $\kappa$ is the shedding per person of the hot zone relative to the others. Direct evidence on how far one neighbourhood of 10{,}000--25{,}000 people exceeds the rest of a city is thin. In Toronto, over the first year of the pandemic, the third of DAs with the most essential workers had 3.3 times the cumulative case rate of the third with the fewest and 1.7 times that of the middle third \citep{rao2021}. In Louisville, the weekly case rates of the most affected sewer catchments, of 7{,}820 to 139{,}251 people, were up to about twice the county's over eight weeks \citep[read from their Fig.~3]{yeager2021}. In wastewater, the mean PMMoV-normalized N1 of six months of grab samples from two socially vulnerable communities of about 20{,}000 and 10{,}000 people in one city was 3.3 and 9.2 times that of a less vulnerable community of about 20{,}000 (from their Table~2) \citep{baldwin2023}. These are persistent differences between neighbourhoods, not outbreaks. Much larger changes are reported only at small sites. At maintenance holes serving 500 to 1{,}000 people, concentrations rose by three orders of magnitude within two weeks, in surges that the plant did not reflect \citep{haak2022}. A factor of 2--3 is therefore typical of a neighbourhood that is worse than the rest. No study measures the excess of an early local outbreak at the scale of a zone, so the design uses $\kappa=\HotSpotFactor$ to stand for a strong outbreak, and the results for $\kappa$ from 2 to 10 are given in Section~\ref{sec:results-kappa}.

\section{Posterior of the adaptive campaigns}
\label{si:posterior}
This section gives the equations behind the probabilities $p_h$ of Eq.~\eqref{eq:sitechoice} and the separation $\delta_{hh'}(s)$. The code is \script{scenarios/greenway_adaptive.py}.

\textbf{Hypotheses.} Hypothesis $h$ names a set $\mathcal{G}_h$ of hot zones and a hot-spot factor $\kappa_h$ from \AdaptKappaList. Its shedding factors are $f_{h,z}=\kappa_h$ for $z\in\mathcal{G}_h$ and $f_{h,z}=1$ for every other zone. In the one-zone analysis the sets are the \ZoneCount\ single zones, giving \AdaptHypotheses\ hypotheses, each with prior probability $\pi_h = 1/\AdaptHypotheses$. In the two-zone analysis they are the single zones and every pair of zones, giving \AdaptHypothesesTwo\ hypotheses. The single zones together have prior probability $1-\pi_2$ and the pairs $\pi_2$, with $\pi_2=\AdaptPTwoPct\,\%$, spread evenly within each, so $\pi_h=(1-\pi_2)/\AdaptHypotheses$ for a single zone and $\pi_h=\pi_2/(\AdaptHypothesesTwo-\AdaptHypotheses)$ for a pair.

\textbf{Observation model.} Under $h$, the log concentration of composite $c$ at site $s$ is
\begin{equation}
  y_c = \mu + Y_{s,h} + \sum_z \hat W_{h,s,z}\, u_z + e_c,
  \qquad
  Y_{s,h} = \ln \sum_z W_{s,z} f_{h,z},
  \qquad
  \hat W_{h,s,z} = \frac{W_{s,z} f_{h,z}}{\sum_{z'} W_{s,z'} f_{h,z'}},
  \label{eq:si-post-obs}
\end{equation}
where $W_{s,z}$ are the representation fractions under uniform shedding, $\mu$ is the city-wide level, and $u_z$ is the background of zone $z$, its persistent departure in log shedding factor from the level. $\hat W_{h,s,z}$ are the representation fractions with the shedding of hypothesis $h$, from Eq.~\eqref{eq:representation}, so the background enters to first order. The error $e_c$ is Student-$t$ with $\nu_s$ degrees of freedom and scale
\begin{equation}
  \gamma_s = \sigma_s\, \frac{\Phi^{-1}(0.75)}{t_{\nu_s}^{-1}(0.75)},
\end{equation}
which gives it the same median absolute deviation as a normal error with standard deviation $\sigma_s$. Here $\Phi^{-1}$ and $t_{\nu}^{-1}$ are the quantile functions of the standard normal and Student-$t$ distributions. The level has a flat prior, and the backgrounds are independent and normal, $u_z \sim \mathcal{N}(0, \tau^2)$ with $\tau=\AdaptTau$.

\textbf{Evidence.} The evidence of $h$ is the probability of the measured composites under $h$, averaged over every value of the level and the backgrounds,
\begin{equation}
  p(\mathbf{y}\mid h) = \int p(\mathbf{y}\mid h, \mu, \mathbf{u})\, p(\mu)\, p(\mathbf{u})\, \mathrm{d}\mu\, \mathrm{d}\mathbf{u}.
  \label{eq:si-post-int}
\end{equation}
Averaging, rather than taking the best-fitting values, penalizes a hypothesis that fits only if one or more zones happen to run high, because such values of $\mathbf{u}$ have little prior probability. The steps below turn Eq.~\eqref{eq:si-post-int} into a sum of two terms that can be computed for every hypothesis.

\textit{The integrand.} Let $\boldsymbol\theta = (\mu, \mathbf{u})$, with $N_\theta = 1 + N_{\mathrm{zones}}$ entries, let $\mathbf{x}_{h,c}$ be the row $(1, \hat W_{h,s,1}, \dots)$ of composite $c$, and let
\begin{equation}
  r_c = y_c - Y_{s,h} - \mathbf{x}_{h,c}^{\mathsf T}\boldsymbol\theta
\end{equation}
be its residual. For given $h$ and $\boldsymbol\theta$, Eq.~\eqref{eq:si-post-obs} makes $r_c$ a Student-$t$ error, with density
\begin{equation}
  p(r_c) = \frac{\Gamma\!\left(\frac{\nu_s+1}{2}\right)}{\Gamma\!\left(\frac{\nu_s}{2}\right)\sqrt{\nu_s\pi}\,\gamma_s}\left(1 + \frac{r_c^2}{\nu_s \gamma_s^2}\right)^{-(\nu_s+1)/2},
\end{equation}
and the errors of different composites are independent, so $p(\mathbf{y}\mid h,\boldsymbol\theta) = \prod_c p(r_c)$. The prior of the level is a constant, and that of the backgrounds is $\prod_z \exp\!\left(-u_z^2/2\tau^2\right)/\sqrt{2\pi}\tau$. Taking the negative logarithm of the integrand of Eq.~\eqref{eq:si-post-int} gives
\begin{equation}
  -\ln\!\left[p(\mathbf{y}\mid h,\boldsymbol\theta)\, p(\mu)\, p(\mathbf{u})\right] = L_h(\boldsymbol\theta) + \text{const},
  \qquad
  L_h(\boldsymbol\theta) = \sum_c \frac{\nu_s+1}{2} \ln\!\left(1 + \frac{r_c^2}{\nu_s \gamma_s^2}\right) + \frac{1}{2\tau^2}\sum_z u_z^2,
  \label{eq:si-post-L}
\end{equation}
where the constant collects the normalizing factors of the densities. It depends on which sites were sampled and on $\tau$, but not on $h$, so it cancels from $p_h$. The first term of $L_h$ is the misfit of the composites, and the second is the penalty on the backgrounds. The evidence is therefore $\int e^{-L_h(\boldsymbol\theta)}\,\mathrm{d}\boldsymbol\theta$, apart from the shared constant.

\textit{The Laplace approximation.} This integral has no closed form. Near its minimum $\hat{\boldsymbol\theta}_h$, $L_h$ is replaced by its second-order expansion,
\begin{equation}
  L_h(\boldsymbol\theta) \approx L_h(\hat{\boldsymbol\theta}_h) + \tfrac12 (\boldsymbol\theta - \hat{\boldsymbol\theta}_h)^{\mathsf T} \mathbf{A}_h (\boldsymbol\theta - \hat{\boldsymbol\theta}_h),
\end{equation}
which has no first-order term because the gradient of $L_h$ is zero at its minimum. With this expansion the integrand is a Gaussian function of $\boldsymbol\theta$, whose integral is known,
\begin{equation}
  \int e^{-L_h(\boldsymbol\theta)}\,\mathrm{d}\boldsymbol\theta \approx e^{-L_h(\hat{\boldsymbol\theta}_h)}\,(2\pi)^{N_\theta/2}\,(\det\mathbf{A}_h)^{-1/2}.
\end{equation}
The factor $(2\pi)^{N_\theta/2}$ is the same for every hypothesis. Taking the logarithm gives
\begin{equation}
  \ln p(\mathbf{y}\mid h) \approx -L_h(\hat{\boldsymbol\theta}_h) - \tfrac12 \ln\det \mathbf{A}_h + \text{const},
  \qquad
  \mathbf{A}_h = \sum_c \frac{\nu_s+1}{(\nu_s+3)\gamma_s^2}\, \mathbf{x}_{h,c}\mathbf{x}_{h,c}^{\mathsf T} + \mathbf{P}.
  \label{eq:si-post-evidence}
\end{equation}
The first term measures the misfit and the backgrounds needed to reach it. The second measures how sharply the composites pin down the level and the backgrounds. A large residual adds to $L_h$ only as its logarithm, so one wild composite cannot decide between hypotheses on its own.

\textit{The curvature.} In the expansion, $\mathbf{A}_h$ is the matrix of second derivatives of $L_h$ at $\hat{\boldsymbol\theta}_h$. Composite $c$ contributes $(\nu_s+1)(\nu_s\gamma_s^2 - r_c^2)/(\nu_s\gamma_s^2 + r_c^2)^2\, \mathbf{x}_{h,c}\mathbf{x}_{h,c}^{\mathsf T}$, which is negative for a residual larger than $\sqrt{\nu_s}\,\gamma_s$. The analysis replaces it by its expected value over the Student-$t$ error, $(\nu_s+1)/((\nu_s+3)\gamma_s^2)$, the Fisher information of one composite. This does not depend on the residuals, so $\mathbf{A}_h$ stays positive definite when a composite is far from the prediction. The penalty adds the prior precision $\mathbf{P} = \mathrm{diag}(\epsilon, \tau^{-2}, \dots, \tau^{-2})$. The level's prior is flat, which corresponds to zero precision, and the code uses $\epsilon = \AdaptLevelPrecision$ in its place, a value far smaller than the information any composite gives about the level, so it has no visible effect on the probabilities.

\textit{The minimum.} $\hat{\boldsymbol\theta}_h$ is found by iteratively reweighted least squares. Setting the gradient of $L_h$ to zero gives the weighted least-squares equations $\sum_c w_c\, \mathbf{x}_{h,c}\, r_c = \mathbf{P}\boldsymbol\theta$, with $w_c = (\nu_s+1)/(\nu_s\gamma_s^2 + r_c^2)$. The weights depend on the residuals, so the equations are solved with the weights of the previous step, starting from $w_c = \gamma_s^{-2}$, for \AdaptIRLSSteps\ steps. A composite far from the prediction gets a small weight and counts less.

\textbf{Posterior.} By Bayes' rule,
\begin{equation}
  p_h = \frac{\pi_h\, p(\mathbf{y}\mid h)}{\sum_{h'} \pi_{h'}\, p(\mathbf{y}\mid h')},
  \qquad
  P_z = \sum_{h:\, z \in \mathcal{G}_h} p_h,
\end{equation}
where $\mathbf{y}$ holds every composite whose result is known that morning. $P_z$ is the probability that zone $z$ is hot, summed over every set that contains it, and zone $z$ is named when $P_z$ reaches \AdaptStopPct\,\%. In the two-zone analysis, the probability that $z$ is the only hot zone is $P_{\{z\}} = \sum_{h:\, \mathcal{G}_h = \{z\}} p_h$, and the stopping rule of Section~\ref{si:two-zone} uses both.

\textbf{The simplest case.} With normal errors ($\nu_s\to\infty$, so $\gamma_s=\sigma_s$), no background, and $\kappa$ known, $\boldsymbol\theta$ is the level alone and $\mathbf{x}_{h,c}=1$ for every hypothesis. Then $\mathbf{A}_h=\sum_c \sigma_s^{-2}$ is the same for every hypothesis and cancels from $p_h$, and $L_h$ at its minimum is half the weighted sum of squared residuals once the weighted mean is removed. The best guess is therefore the maximum-likelihood hypothesis, which is how the fixed plans are classified in the simplest case (\script{scenarios/greenway_localization.py}).

\textbf{Separation.} The separation in Eq.~\eqref{eq:sitechoice} is a Gaussian approximation, computed without the data. Let $\Delta_{s,hh'} = Y_{s,h} - Y_{s,h'}$ be the difference that hypotheses $h$ and $h'$ predict at site $s$. With $n_s$ composites at site $s$, the noise averages over days but the background does not, so the composites of site $s$ together carry the weight
\begin{equation}
  \omega_s(n_s) = \frac{n_s}{\sigma_s^2 + n_s\, \tau^2 \sum_z W_{s,z}^2}.
\end{equation}
The level is unknown and common to every site, so only the pattern of $\Delta$ across the sites separates the two hypotheses,
\begin{equation}
  \delta_{hh'}^2 = \sum_s \omega_s \Delta_{s,hh'}^2 - \frac{\left(\sum_s \omega_s \Delta_{s,hh'}\right)^2}{\sum_s \omega_s},
\end{equation}
summed over the composites analyzed or in progress. $\delta_{hh'}(s)$ is this separation with one more composite at site $s$.

\subsection{Worked example}
\label{si:posterior-example}
This example follows the held campaign of Fig.~\ref{fig:example}, with a hot spot in \WkHotZone. It is rerun with the same random seed, and the log posterior of every hypothesis is split into the terms of Eq.~\eqref{eq:si-post-evidence} (\script{scenarios/greenway_worked_example.py}). The first results are known on morning \WkMorningOne. They are the plant composite and two upstream composites (Table~\ref{tab:si-worked-composites}). Only the differences between composites matter, because the level is unknown, so the values are given relative to the plant composite.

\begin{table}[h]
\centering
\caption{Composites known on morning \WkMorningOne\ of the worked example. The value is the log concentration relative to the plant composite. The shares are the site's representation fractions above 1\,\%.}
\label{tab:si-worked-composites}
\begin{tabular}{llp{0.5\linewidth}}
\toprule
Site & Value & Zone shares \\
\midrule
\WkCompositeRows
\bottomrule
\end{tabular}
\end{table}

Table~\ref{tab:si-worked-terms} gives, for each zone, the hot-spot factor of its most probable hypothesis, the misfit $L_h(\hat{\boldsymbol\theta}_h)$ of that hypothesis, and the zone's probability $P_z$, on three mornings. These are morning \WkMorningOne, with \WkCompositesOne\ composites, morning \WkMorningTwo, with \WkCompositesTwo, and morning \WkMorningNamed, with \WkCompositesNamed, when \WkHotZone\ is named.

On morning \WkMorningOne, the composite from \WkLowSite, whose flow is mostly from \WkLowZone\ (a share of \WkLowShare), is $\WkLowSiteRel$ below the plant composite on the log scale. A hot spot in \WkLowZone\ would have raised it. The hypotheses that name \WkLowZone\ therefore fit worst, with a misfit of \WkLowMisfit\ for the best of them against about \WkOtherMisfit\ for most others. A misfit larger by $\Delta L$ multiplies a hypothesis's odds by $e^{-\Delta L}$, and the other factors for \WkLowZone\ fit worse still, so $P_z$ for \WkLowZone\ falls from \LocChance\,\% to \WkLowP\,\%. The other zones share the remaining probability almost equally, because three composites cannot tell them apart. The half log determinant differs between the best hypotheses of the zones by at most \WkLogdetSpreadOne\ on morning \WkMorningOne\ and \WkLogdetSpreadNamed\ on morning \WkMorningNamed, so the misfit decides. By morning \WkMorningNamed, the best hypothesis for \WkHotZone, with $\kappa=\WkHotKappa$, has a misfit of \WkHotMisfit, against at least \WkNextMisfit\ for every other zone, and $P_z$ for \WkHotZone\ is \WkHotP\,\%.

\begin{table}[h]
\centering
\caption{Terms of the posterior in the worked example. For each zone and morning, $\hat\kappa$ is the hot-spot factor of the zone's most probable hypothesis, $L$ the misfit of that hypothesis, and $P_z$ the zone's probability (\%), summed over its four factors.}
\label{tab:si-worked-terms}
\begin{tabular}{l rrr rrr rrr}
\toprule
 & \multicolumn{3}{c}{Morning \WkMorningOne} & \multicolumn{3}{c}{Morning \WkMorningTwo} & \multicolumn{3}{c}{Morning \WkMorningNamed} \\
\cmidrule(lr){2-4}\cmidrule(lr){5-7}\cmidrule(lr){8-10}
Zone & $\hat\kappa$ & $L$ & $P_z$ & $\hat\kappa$ & $L$ & $P_z$ & $\hat\kappa$ & $L$ & $P_z$ \\
\midrule
\WkTermRows
\bottomrule
\end{tabular}
\end{table}

\section{Measurement-noise estimation}
\label{si:noise}
The noise of Eq.~\eqref{eq:obs} comes from the composites of the plant and of the hospital sewershed, the only small sewershed with data. Both were sampled two to three days a week as time-proportional 24\,h composites, on wet and dry days alike. The plant composites were taken from the combined influent of both inlets. Each composite was split into two biological replicates, concentrated and extracted separately, and each extract was measured by qPCR in triplicate for the SARS-CoV-2 N1 and N2 targets and PMMoV. The hospital sampler is at a private maintenance hole that receives flow from the hospital site through private connections that are not in the City data, probably from part of the site only.

For a positive qPCR value on day $d$, replicate $b$, and well $q$, the log concentration is
\begin{equation}
  y_{dbq} = \mu(t_d) + e_d + e_{db} + e_{dbq},
  \label{eq:components}
\end{equation}
where $\mu$ is a slow trend, $e_d$ is the day's deviation from it, $e_{db}$ is the replicate error from concentration and extraction, and $e_{dbq}$ is the qPCR error, with variances $\sigma_d^2$, $\sigma_b^2$, and $\sigma_q^2$. The trend at each date is the median of the daily means of the \NoiseTrendDates\ sampling dates around it, leaving the date itself out. For the design, every term except the trend is noise, so the standard deviation of a reported value, the mean of two replicates, is
\begin{equation}
  \sigma = \left(\sigma_d^2 + \tfrac{1}{2}\left(\sigma_b^2 + \tfrac{1}{3}\sigma_q^2\right)\right)^{1/2}.
\end{equation}
The variances are estimated by the method of moments, robustly, from medians and median absolute deviations, and classically, from mean squares, over the whole record and after the laboratory changed its RNA extraction method on \BatchSwitchDate. A Student-$t$ distribution fitted to the daily residuals after the change gives \NoiseTailNuPlant\ degrees of freedom at the plant and \NoiseTailNuHosp\ at the hospital sewershed (Section~\ref{si:noise-tails}). With the classical rather than the robust estimates, the separation plan, under Gaussian errors, needs \SweepClassicalGreedy\ site-days, and the median adaptive campaign \SweepClassicalAdapt.

A centred median that includes the date returns the date's own value on \NoiseInclSelfPct\,\% of dates and makes the robust estimate of $\sigma_d$ \NoiseInclShrinkPct\,\% too small; with the date left out, the residual also carries the noise of the median of its neighbours, a known fraction of $\sigma_d^2$ (\NoiseCLoo\ for Gaussian errors, found by simulation) that is divided out. Only dates with all \NoiseTrendDates\ neighbours are used. $\sigma_q^2$ comes from the variance within each triplicate, $\sigma_b^2$ from the variance of the difference between the two replicate means of a day less the qPCR part, and $\sigma_d^2$ from the variance of the daily residuals about the trend less the measurement part. The data are heavy-tailed, so the robust and classical estimates differ. Samples with any non-detect replicate are excluded. Differences of the daily means between dates no more than \NoiseLagDays\ days apart, less the measurement part, give a check on $\sigma_d$ that needs no trend and removes slow drift (Section~\ref{si:noise-lag}). The components are estimated over the whole record and, separately, for the period after the laboratory changed its RNA extraction method on \BatchSwitchDate\ (Section~\ref{si:crosssite}), with the trend and every moment recomputed within that period.

\textbf{Noise at the plant and the hospital sewershed.} After the laboratory changed its RNA extraction method on \BatchSwitchDate, the robust standard deviation of a reported N1 value is \NoisePlantSigmaTwoPost\ at the plant, from \NoisePlantDaysPost\ sampling dates, and \NoiseHospSigmaTwoPost\ at the hospital sewershed, against \NoisePlantSigmaTwo\ and \NoiseHospSigmaTwo\ over the whole record (Fig.~\ref{fig:noise}a). At both sites the day-to-day part is the largest component, so the hospital's extra noise is mainly real variation in a small sewershed, and an upstream composite is noisier than a plant composite. Across the monitored plants the log noise falls with the population served with a slope of only \NoiseScaleSlope, far from the $-0.5$ that independent shedders alone would give, so a part that does not depend on size dominates. Dividing by the same sample's PMMoV raises the standard deviation to \NoisePlantSigmaTwoPMMoVPost\ at the plant and \NoiseHospSigmaTwoPMMoVPost\ at the hospital (Fig.~\ref{fig:noise}b), so at these two sites PMMoV adds variation of its own rather than removing that of N1. The design is for dry weather, when the flow and so the dilution of the sewage change little from day to day, and a normalization for fecal strength has little to correct. In wet weather, when rain and infiltration dilute the sewage, PMMoV may be of more value.

\begin{figure}[h]
  \centering
  \includegraphics[width=\linewidth]{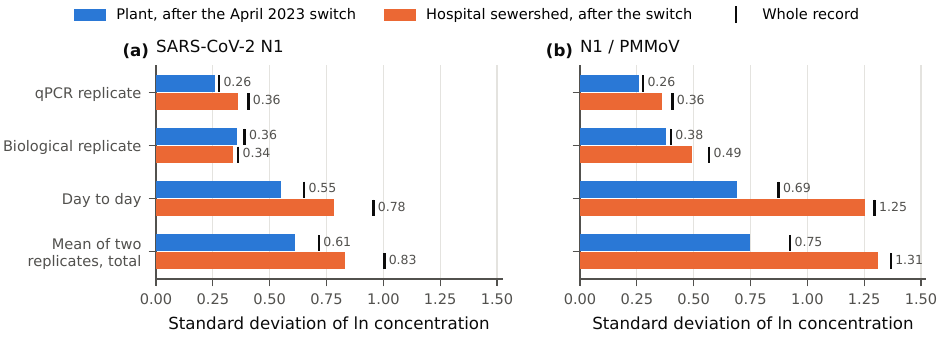}
  \caption{Robust estimates of the components of composite noise at the Greenway plant and the Victoria Hospital sewershed. Bars are for the period after the change of extraction method, and ticks for the whole record. Day-to-day variation is about a running median of the \NoiseTrendDates\ neighbouring sampling dates. (a) N1 concentration. (b) N1 divided by PMMoV.}
  \label{fig:noise}
\end{figure}

\textbf{Components.} After the change of extraction method, the plant's day-to-day part falls to $\sigma_d=\NoisePlantDayPost$, from \NoisePlantDay\ over the whole record of \NoisePlantDays\ dates, and its replicate and qPCR parts are $\sigma_b=\NoisePlantBiorepPost$ and $\sigma_q=\NoisePlantQpcrPost$. The hospital's day-to-day part is \NoiseHospDayPost\ after the change. The noise-scaling slope uses the \NoiseScaleSites\ monitored plants with flow records after the change. The classical estimates are larger, \NoisePlantSigmaTwoClassicalPost\ at the plant and \NoiseHospSigmaTwoClassicalPost\ at the hospital after the change, because the errors are heavy-tailed. With PMMoV, the increase at the plant is in the day-to-day part, and at the hospital in the replicates as well. The comparison is of the scatter about a slow trend at one site, so it does not test normalization as a correction for dilution events or for differences in flow between sites.

\subsection{Check on the day-to-day component}
\label{si:noise-lag}
The day-to-day component $\sigma_d$ depends on the trend it is measured about. A check that needs no trend uses the differences of the daily means between sampling dates no more than \NoiseLagDays\ days apart. Half the variance of these differences, less the measurement part, estimates $\sigma_d^2$ if the trend changes little over \NoiseLagDays\ days. After the change of extraction method, the robust check gives \NoisePlantDayLagPost\ at the plant, against \NoisePlantDayPost\ from the trend, and \NoiseHospDayLagPost\ at the hospital sewershed, against \NoiseHospDayPost. The plant agrees. At the hospital sewershed the check is lower, so its $\sigma_d$, and the upstream noise taken from it, may be somewhat high.

\subsection{Tails of the daily errors}
\label{si:noise-tails}
The analysis of the adaptive campaigns treats the error of a composite as Student-$t$ rather than normal (Section~\ref{sec:methods-scoring}). A Student-$t$ distribution has the same bell shape near its centre as a normal distribution, but large errors are more common. Its degrees of freedom $\nu$ set how much more common. A small $\nu$ gives heavy tails, and a large $\nu$ approaches the normal distribution. This section describes how $\nu$ was estimated at the plant and at the hospital sewershed.

The data are the daily N1 values, each the mean of the day's replicates, after the change of extraction method on \BatchSwitchDate. The residual of each day is its log value less the trend of Section~\ref{sec:methods-noise}, the median of the \NoiseTrendDates\ sampling dates around it with the day itself left out. The plant gives \NoiseTailDaysPlant\ residuals and the hospital sewershed \NoiseTailDaysHosp.

A Student-$t$ distribution fitted to these residuals by maximum likelihood gives a biased $\nu$, for two reasons. The series are short, and each residual also carries the error of its trend, which mixes the errors of several days and makes the residuals look closer to normal than the errors themselves. The fitted value is therefore corrected by simulation. Series of the same length are drawn from Student-$t$ distributions with $\nu$ from \NoiseTailCalLo\ to \NoiseTailCalHi, \NoiseTailCalReps\ series for each $\nu$, and passed through the same trend removal and fit. The estimate is the $\nu$ whose simulated series give, on average, the fit found for the data. The scale is corrected the same way. The raw fits give $\nu$ of \NoiseTailNuPlantRaw\ at the plant and \NoiseTailNuHospRaw\ at the hospital sewershed, and the corrected values are \NoiseTailNuPlant\ and \NoiseTailNuHosp. The uncertainty comes from a parametric bootstrap. \NoiseTailBoot\ series are drawn from the corrected distribution, refitted, and corrected in the same way. The 5th and 95th percentiles of their $\nu$ give a 90\,\% range of \NoiseTailNuPlantLo--\NoiseTailNuPlantHi\ at the plant and \NoiseTailNuHospLo--\NoiseTailNuHospHi\ at the hospital sewershed. As a check, the same procedure applied to differences between sampling dates no more than \NoiseLagDays\ days apart, which remove slow drift without a trend, gives \NoiseTailNuPlantDiff\ at the plant (\NoiseTailDaysPlantDiff\ differences) and \NoiseTailNuHospDiff\ at the hospital sewershed (\NoiseTailDaysHospDiff\ differences).

Fig.~\ref{fig:noise-tails} compares the residuals with what each fitted model predicts for them. Each model is simulated as a long series and passed through the same trend removal, so the comparison is like for like. The normal distribution has the same typical spread as the Student-$t$, measured by the median absolute deviation. Near the centre, the two models agree with each other and with the data. They differ in the tails. At the plant, \NoiseTailBeyondPlant\,\% of the residuals are larger than \NoiseTailCut\ times the typical spread. The Student-$t$ predicts \NoiseTailBeyondPlantT\,\% and the normal distribution \NoiseTailBeyondPlantNormal\,\%. At the hospital sewershed, the shares are \NoiseTailBeyondHosp, \NoiseTailBeyondHospT, and \NoiseTailBeyondHospNormal\,\%. The data there lie between the two models. With \NoiseTailDaysHosp\ residuals, a few days decide the tail, which is why its range is wide.

The adaptive campaigns use $\nu=\AdaptNuPlant$ at the plant and its arriving sewers, the plant's estimate rounded, and $\nu=\AdaptNuUp$ at upstream sites. No upstream site in the network has been sampled. The hospital sewershed is the only small sewershed with data, so its estimate stands in for every upstream site. A smaller $\nu$ makes the analysis slower to accept a single high composite as evidence of a hot spot. The simulated truth and the analysis use the same values.

\begin{figure}[htbp]
  \centering
  \includegraphics[width=\linewidth]{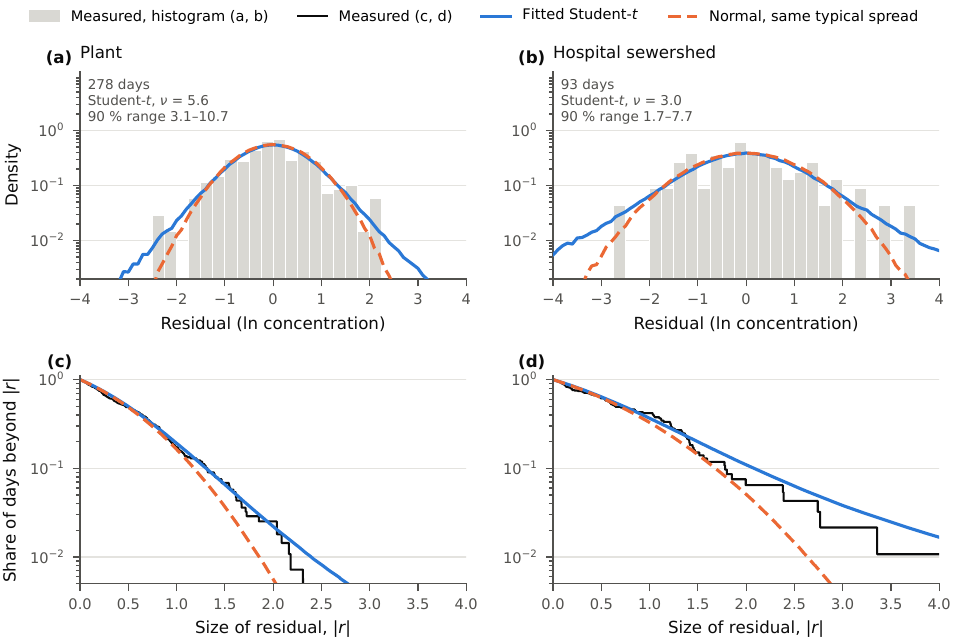}
  \caption{Daily N1 residuals after the change of extraction method at (a, c) the plant and (b, d) the hospital sewershed, against the residuals predicted by the fitted Student-$t$ distribution and by a normal distribution with the same typical spread, each passed through the same trend removal. (a, b) Histogram of the residuals, on a log scale so that the tails are visible. (c, d) Share of days with a residual larger in size than $|r|$.}
  \label{fig:noise-tails}
\end{figure}

\section{Robustness of the hot-spot design}
\label{si:robustness}
Table~\ref{tab:si-robustness} gives the site-days the separation plan needs to separate every pair of zones by $\SepThreshold\sigma$ under each alternative assumption below. The analyses and their methods are in \script{scenarios/robustness/}.

Two variants of the simulation of fixed plans in Section~\ref{sec:methods-simulation} keep the analysis with normal errors, no background, and $\kappa$ known, but change the simulated truth. In the first, the errors are Student-$t$ with \LocTNu\ degrees of freedom, scaled to the same median absolute deviation. In the second, every zone's log shedding factor departs from the level by a background, normal with standard deviation \LocTau, that the analysis does not model.

The persistent site bias is one offset on the log scale per site, normal with standard deviation $b$ and the same on every day, at every site including the plant and its arriving sewers. It is integrated out, so the mean of $n$ composites at site $s$ has variance $\sigma_s^2/n + b^2$, and repeat days cannot reduce it below $b^2$. The separation plan is built as in Section~\ref{sec:methods-design} with these variances and stops at \RobBiasCap\ site-days if not every pair is yet separated. It needs \RobBiasOne, \RobBiasTwo, and \RobBiasThree\ site-days at $b$ of \RobBiasLevelList, against \RobBiasZero\ without bias. The bias also sets a floor on precision that no number of days removes. At $b=0.2$, the least certain zone stays at \RobFloorAllTwo\ log units, and at \RobFloorUpTwo\ if only the upstream sites are biased.

The population error compares two allocations of the 2021 census to the zones, the paper's by DB and the same rule applied to DAs. For each zone, $\delta_z$ is the log of the ratio of its two population shares, centred over the zones. Three sizes of error are taken from it: the standard deviation of $\delta_z$, \RobPopTauSd, as if the DA allocation carried the whole error; that divided by $\sqrt2$, \RobPopTauHalf, as if both were equally uncertain; and the robust standard deviation, \RobPopTauRobust, which two zones with large changes do not dominate. In each simulated campaign every zone's population is multiplied by $e^{e_z}$, with $e_z$ normal with that standard deviation, drawn once and kept for every day. The analysis ignores the error. There are \RobPopNMC\ campaigns per zone. Seven days at every site are right in \RobPopAccLo--\RobPopAccHi\,\% of campaigns with the error, against \RobPopNoneOne\,\% without it, and the Monte Carlo standard error of the difference is \RobPopSEPts\ percentage points. At all three sizes the change is within two standard errors, so no effect of the population error is detected.

A panel simulation lets the truth change from day to day. The city-wide level drifts as a random walk with daily steps of standard deviation \PanelLevelStep\ on the log scale, and each zone's background drifts slowly, autoregressive with coefficient \PanelPhi\ and standard deviation \PanelZoneSd. Reaching \RobPanelAccPct\,\% correct takes \RobPanelEightDays\ days with \RobPanelKHigh\ sites sampled a day and \RobPanelFourDays\ days with \RobPanelKLow. Including the plant or an arriving sewer in every day's panel as a reference does not shorten this, since panels built without one take \RobPanelEightDaysNoRef\ and \RobPanelFourDaysNoRef\ days.

In-sewer loss changes the representation fractions little. The plant represents every zone within \DecayOneMaxDiff\ percentage points of its population share for loss rates up to \DecayOneK\,d$^{-1}$. At an apparent loss of \DecayKHi\,d$^{-1}$, far zones fall to \DecayHighMinRatio\ and near zones rise to \DecayHighMaxRatio\ times their share. The plant and its arriving sewers identify the same contrasts across this range, but the separation plan needs fewer site-days as decay rises, from \DecayGreedyAtKLo\ at \DecayKLo\,d$^{-1}$ to \DecayGreedyAtKHi\ at \DecayKHi\,d$^{-1}$.

The zones were cut at the candidate sites, so one site per zone identifies every zone by construction. To test the resolution apart from the sites, zones and sites were decoupled, with \ZoneLargeCandidates\ candidate maintenance holes and a fixed budget of \ZoneResBudget\ site-days. The hot zone is then named \ZoneResFour, \ZoneResEight, \ZoneResThirteen, \ZoneResTwenty, and \ZoneResTwentySix\,\% of the time for \ZoneResFourN, \ZoneResEightN, \ZoneResThirteenN, \ZoneResTwentyN, and \ZoneResTwentySixN\ zones, and the \TransCandidateSites\ current sites name it \ZoneResThirteenCurrent\,\% of the time for the \ZoneResThirteenN\ current zones. A hot spot that covers only part of a zone, a cluster of DAs with two to five thousand people, is placed in the right zone only \SubZoneHot\,\% of the time even at \SubZoneSiteDays\ site-days, and \SubZoneLoad\,\% if it carries the same excess load as a whole zone.

\begin{table}[h]
\centering
\caption{Site-days for the separation plan to separate every pair of zones by at least $\SepThreshold\sigma$ under alternative assumptions.}
\label{tab:si-robustness}
\begin{tabular}{lr}
\toprule
Assumption & Site-days \\
\midrule
\RobTableRows
\bottomrule
\end{tabular}
\end{table}

\section{Simulation tests of the adaptive campaigns}
\label{si:mismatch}
Variants check each part of the analysis model: a Gaussian analysis with $\kappa$ known and no background; each part of the model alone; an added hypothesis of no localized hot spot; other truths, among them a city-wide level that moves each day, normal with standard deviation \AdaptLevelSd\ and independent between days, which the analysis does not model; and fixed plans analyzed with the same posterior. The dependence on the strength of the hot spot comes from the held version with $K=2$ and the two fixed plans of Fig.~\ref{fig:localization}a, the separation plan and seven days at every site, simulated with $\kappa$ of \LagKappaList\ and a background of \AdaptTau\ or \AdaptTauCautious, with the analysis model unchanged. Reliability under a truth that departs from the analysis model is tested with the held version with $K=2$. The simulated truth has a background between zones of \MisTauList, a hot-spot factor of \MisKappaList, and a bias at each upstream site of \MisBiasList. The bias is one offset on the log scale per site and campaign, normal with that standard deviation, and stands for error in the modelled flows that set the representation fractions. The plant and its arriving sewers carry none, because the plant measures their flows. The analysis model is unchanged, with a background of \AdaptTau. The same grid is repeated with an analysis that assumes a background of \AdaptTauCautious. Each setting has \MisRep\ campaigns per zone, and both analyses see the same truths. In the same-day version with a turnaround, the 24\,h composite of day $d$ is picked up and analyzed on day $d+1$, its result is known on the morning of day $d+\LagSteerDay$, and it steers the choice of the sites that collect that day. The site choice counts the composites still awaited.

With the plant and two upstream sites a day and results known the same day, a city-wide level that moves each day changes the share of campaigns that name the right zone little (\AdaptLevelCorrect\,\%). The analysis has one level for the whole campaign, so the daily shifts act as extra noise on every composite, which is small next to the upstream noise of \SigmaUpstream. A background of \AdaptTauCautious\ in the simulated truth lowers the share to \AdaptTauHalfCorrect\,\%. Adding an explicit hypothesis of no localized hot spot, at even prior odds, lowers false names with no hot spot to \AdaptNullHypNullFalse\,\% but raises the median campaign to \AdaptNullHypSiteDays\ site-days, and no campaign confirms the absence of a hot spot within \AdaptMaxDays\ days. With results known the same day, one upstream site a day names the right zone in \AdaptKOneCorrect\,\% of runs over a median of \AdaptKOneDays\ days, and four sites in \AdaptKFourCorrect\,\% over \AdaptKFourDays\ days. With held composites, one or four upstream analyses a day name the right zone in \HeldKOneCorrect\,\% and \HeldKFourCorrect\,\% of runs. The zone named least often is named in \AdaptKTwoMinZone\,\% of campaigns with results known the same day. The $t$ errors alone leave \AdaptTOnlyGivenLoc\,\% of names right, and the background alone \AdaptBgOnlyGivenLoc\,\%. With results known \LagTurnaround\ days later and no held composites, \LagKTwoGivenLoc\,\% of names are right. With held composites, a city-wide level that moves each day leaves \HeldLevelCorrect\,\% of campaigns naming the right zone. In the two-zone analysis with one hot zone, \MultiOneFirstGivenNamed\,\% of first names are right, after a median of \MultiOneFirstDays\ days. With two hot zones, the first zone named is hot in \MultiTwoFirstGivenNamed\,\% of campaigns, and with none, no zone is named (\MultiNullFalse\,\%).

Table~\ref{tab:si-mismatch} lists every setting of the test of Section~\ref{sec:results-mismatch}, for the analysis model of Section~\ref{sec:methods-scoring}, which assumes a background of \AdaptTau, and for the cautious analysis, which assumes \AdaptTauCautious. Each setting has \MisRep\ held campaigns per zone with the plant and two upstream composites analyzed each day. Site-days are the median over campaigns, counting a campaign that ends without a name at its full length. With the truth matched to the analysis, the result agrees with that of Section~\ref{sec:results-adaptive} within the Monte Carlo error, which is at most \MisCorrectSEMax\ percentage points for the share of campaigns and \MisGivenLocSEMax\ for the share of names.

\begingroup
\small
\begin{longtable}{rrrrrrrrr}
\caption{Held campaigns when the simulated truth departs from the analysis model. $\kappa$, $\tau$, and $b$ are the hot-spot factor, the background between zones, and the standard deviation of the bias at each upstream site in the simulated truth. ``Named'' is the share of campaigns that name the right zone, and ``right'' the share of names that are right.}
\label{tab:si-mismatch}\\
\toprule
 & & & \multicolumn{3}{c}{Analysis assumes $\tau=\AdaptTau$} & \multicolumn{3}{c}{Analysis assumes $\tau=\AdaptTauCautious$} \\
\cmidrule(lr){4-6}\cmidrule(lr){7-9}
$\kappa$ & $\tau$ & $b$ & Named (\%) & Right (\%) & Site-days & Named (\%) & Right (\%) & Site-days \\
\midrule
\endfirsthead
\toprule
$\kappa$ & $\tau$ & $b$ & Named (\%) & Right (\%) & Site-days & Named (\%) & Right (\%) & Site-days \\
\midrule
\endhead
\bottomrule
\endfoot
\MisTableRows
\end{longtable}
\endgroup

\subsection{More upstream composites a day}
\label{si:adaptive-k}
The adaptive campaigns of Fig.~\ref{fig:localization}a and c are run with \KSweepList\ upstream composites a day, the last being every upstream site, with the one-zone analysis and the realistic truth. The runs for each number use the same seeds as the main results, which they reproduce. With results known \LagTurnaround\ days later and the next sites chosen without them, the campaigns follow the held ones but use more site-days at every number short of every site, \KSweepLagFourSiteDays at four a day against \HeldKFourSiteDays with held composites. With every upstream site each day, they name the right zone in \KSweepLagMaxCorrect\,\% of runs over \KSweepLagMaxDays\ days and \KSweepLagMaxSiteDays\ site-days.

\subsection{Campaigns analyzed for up to two hot zones}
\label{si:two-zone}
The two-zone analysis allows every pair of zones as well as each zone on its own, with one hot-spot factor for the pair, and before any data gives one hot zone and two hot zones a probability of \AdaptPTwoPct\,\% each (Section~\ref{si:posterior}). A named zone $z$ is confirmed as the only hot zone when $P_{\{z\}}$ also reaches \AdaptStopPct\,\%, and a pair is named when both of its zones are named. A campaign goes on until a second zone is named or the first is confirmed as the only hot zone, and stops after \AdaptMaxDays\ days otherwise. This allows for a second hot spot, at a cost. With one hot zone, the first zone it names is the right one in \MultiOneFirstCorrect\,\% of held campaigns, against \HeldKTwoCorrect\,\% for the one-zone analysis, after a median of \MultiOneFirstSiteDays\ site-days. It confirms that zone as the only hot one in only \MultiOneConfirmed\,\% of campaigns within \AdaptMaxDays\ days, because the \PassThroughCount\ pass-through zones are seen only as the difference between two sites that each mix several zones. With two hot zones, a first zone is named in \MultiTwoFirstNamed\,\% of campaigns and the exact pair in \MultiTwoPair\,\%. A campaign can therefore name a hot zone but can seldom say that it is the only one.

The tests above are repeated with the analysis that allows up to two hot zones (Section~\ref{sec:results-adaptive}), with the same seeds and with campaigns that have two hot zones added. Zones are named and confirmed by the rule above. Two measures are reported. The first is whether the first zone named is a hot zone. The second is whether the set named at the end is exactly the true set, which with one hot zone means confirming that it is the only one.

The first zone named is usually a hot zone once the hot spot is strong (Fig.~\ref{fig:si-two-kappa}). At $\kappa=5$, the held campaign's first zone named is hot in \TwoKappaFirstFiveOne\,\% of campaigns with one hot zone and \TwoKappaFirstFiveTwo\,\% with two. Naming the exact set is harder. At $\kappa=10$, it is named in \TwoKappaSetTenOne\,\% of campaigns with one hot zone and \TwoKappaSetTenTwo\,\% with two, because a campaign seldom rules out a second, weaker hot zone within \AdaptMaxDays\ days. The stress tests show the same pattern (Fig.~\ref{fig:si-two-stress}). With no hot spot, \TwoStressNullFalse\,\% of campaigns name a set, and the exact pair is named in most campaigns only when both zones are strongly hot (\TwoStressPairTen\,\% at $\kappa=10$). In the example campaign (Fig.~\ref{fig:si-two-example}), \ExMultiZone\ is first named on day \ExMultiNamedDay, after \ExMultiSiteDays\ site-days, but the campaign runs to \AdaptMaxDays\ days without confirming that no second zone is hot. Of \ExMultiSeeds\ campaigns with \ExMultiZone\ hot, \ExMultiSeedsNamed\ first name it. When the truth departs from the analysis model (Fig.~\ref{fig:si-two-mismatch}), the first zone named stays mostly right while the true background is no larger than the analysis assumes. At a background of \TwoMisTauMax, \TwoMisFirstHiLo--\TwoMisFirstHiHi\,\% of first names are right, depending on $\kappa$.

\begin{figure}[htbp]
  \centering
  \includegraphics[width=\linewidth]{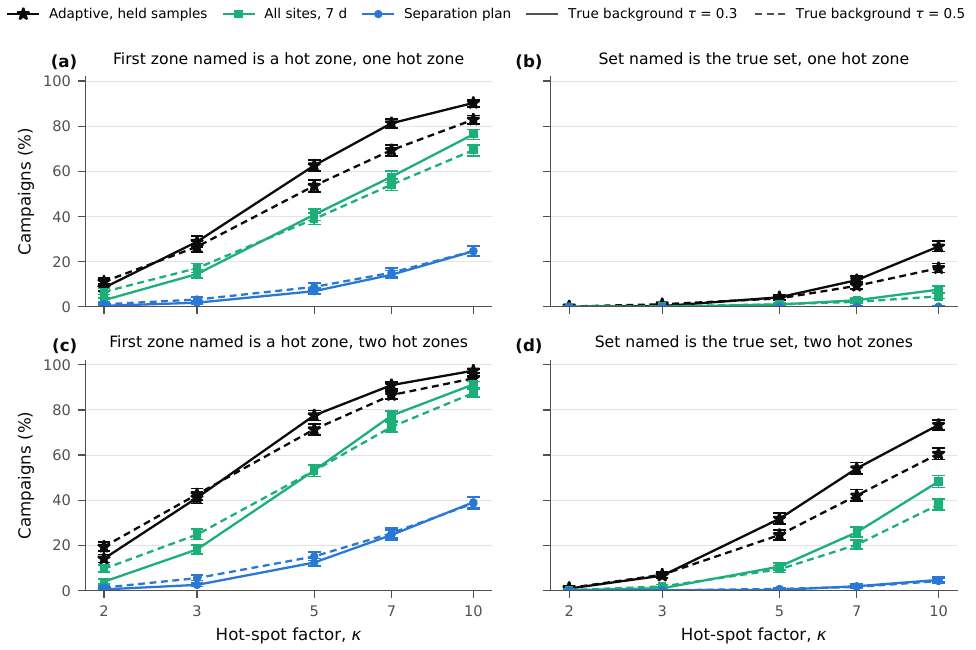}
  \caption{Campaigns analyzed for up to two hot zones, against the hot-spot factor $\kappa$ of the simulated truth. (a, b) One hot zone. (c, d) Two hot zones. (a, c) The first zone named is a hot zone. (b, d) The set named is exactly the true set. Plans are the held campaign with the plant and two upstream composites analyzed each day, seven days at every site, and the separation plan. Solid lines have a true background between zones of \AdaptTau, as the analysis assumes, and dashed lines \AdaptTauCautious. Each point is the share of \AdaptNCampaigns\ simulated campaigns, \AdaptNRep\ for each of the \ZoneCount\ zones as a true hot zone, and the bars are its 95\,\% Wilson score interval, a range that contains the share of an unlimited number of campaigns in 95\,\% of repeats of the simulation.}
  \label{fig:si-two-kappa}
\end{figure}

\begin{figure}[htbp]
  \centering
  \includegraphics[width=\linewidth]{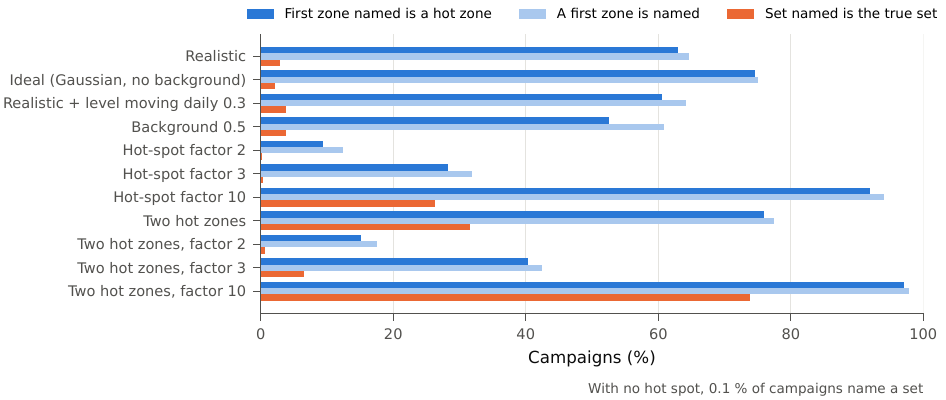}
  \caption{Stress tests of the campaign analyzed for up to two hot zones, with the plant and two upstream sites sampled each day and results known the same day. Each case gives the share of campaigns that name a first zone, whose first zone named is a hot zone, and that name exactly the true set. Cases without a stated factor have a \HotSpotFactor-fold hot spot.}
  \label{fig:si-two-stress}
\end{figure}

\begin{figure}[htbp]
  \centering
  \includegraphics[width=\linewidth]{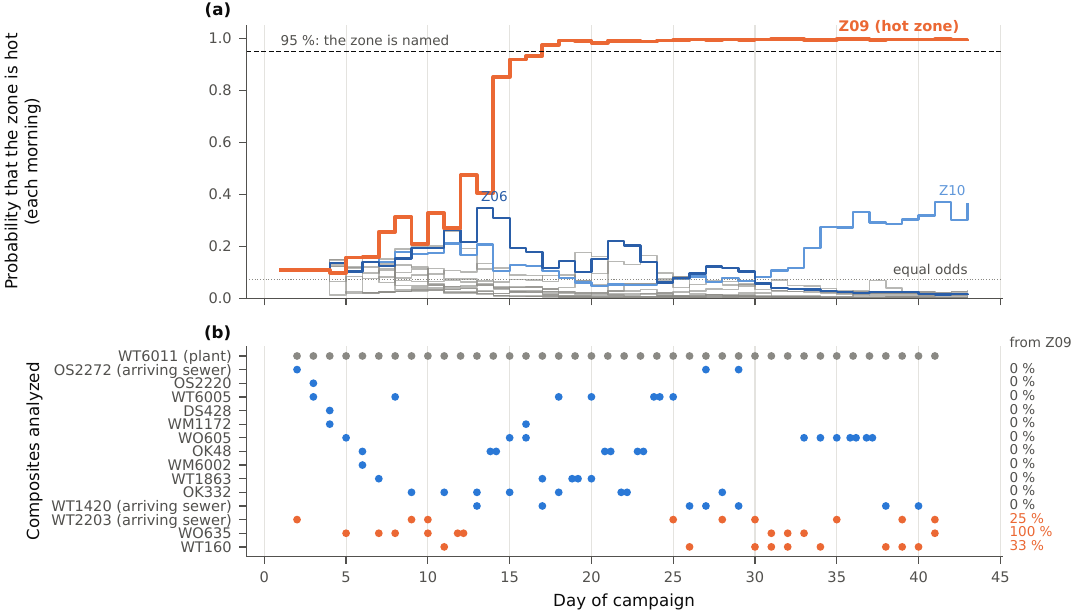}
  \caption{One simulated held campaign analyzed for up to two hot zones, with the plant and two held upstream composites analyzed each day and a \HotSpotFactor-fold hot spot in \ExMultiZone. (a) Each zone's probability of being hot, summed over every set that contains it, updated each morning. \ExMultiZone\ is orange, its two strongest rivals blue, and the other zones grey. (b) The composites analyzed each laboratory day, whose results are known \LagTurnaround\ days later. Orange sites receive biomarker from \ExMultiZone, blue sites receive none, and the right column gives each site's share from \ExMultiZone.}
  \label{fig:si-two-example}
\end{figure}

\begin{figure}[htbp]
  \centering
  \includegraphics[width=\linewidth]{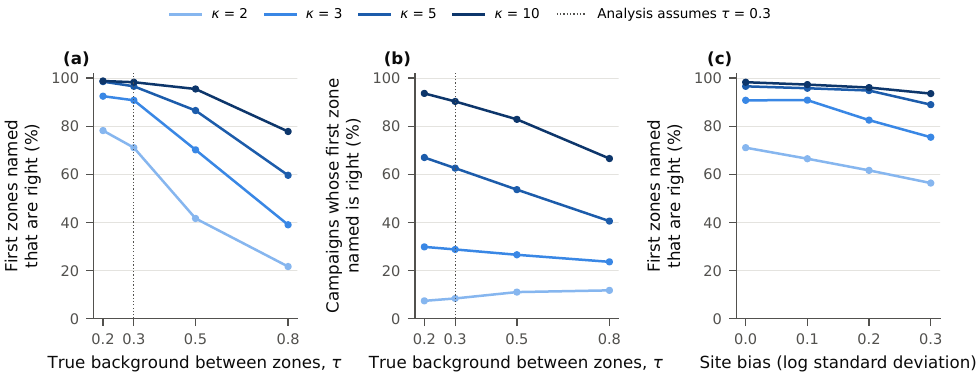}
  \caption{Held campaigns analyzed for up to two hot zones when the simulated truth, with one hot zone, departs from the analysis model. (a) Share of first zones named that are right and (b) share of campaigns whose first zone named is right, against the true background between zones $\tau$, with no site bias. (c) Share of first zones named that are right against the site bias, at the background the analysis assumes. The analysis assumes a background of \AdaptTau.}
  \label{fig:si-two-mismatch}
\end{figure}

\section{Censored composites and the laboratory's limits}
\label{si:limits}
Near the laboratory's limits the absolute concentration matters. It is anchored on $C_p$, the N1 concentration of a plant composite when every zone sheds alike, and the transport model gives every other site relative to it. A composite below the sample limit of quantification (sLOQ) of \DetLOQ\ gene copies per litre is known only to lie between the sample limit of detection (sLOD) of \DetLOD\ and the sLOQ, or below the sLOD, and enters the posterior through the probability of that interval. The fixed plans and the held campaign are simulated at plant concentrations from \DetCpMin\ to \DetCpMax\ gene copies per litre, \DetNRep\ times per true zone.

\textbf{Concentration at each site.} The transport model gives the concentration at every site relative to $C_p$,
\begin{equation}
  C_s(\mathbf{f}) = C_p\,\frac{\sum_z f_z\, C_{s,z}}{\sum_z C_{p,z}},
  \label{eq:absolute}
\end{equation}
where $C_{s,z}$ is the contribution of zone $z$ at site $s$ from Eq.~\eqref{eq:composite} and $p$ is the plant. With uniform shedding the ratio $\rho_s = C_s/C_p$ differs from one only through the flow per person, which infiltration varies, and through decay. It lies between \DetRhoLo\ and \DetRhoHi\ across the candidate sites and is known from the model for each site.

\textbf{Shedding rate and prevalence.} A shedding rate and a prevalence are needed only to translate $C_p$ into a prevalence, which is given only as an illustration, for two shedding rates. With a prevalence $\pi$ and a shedding rate $s$ in gene copies per infected person per day, $C_p = \pi\, s\, \bar c_p / (86{,}400 \times 1000)$ gene copies per litre, where $\bar c_p$ is the plant concentration, per cubic metre, that the transport model gives, with decay, when every resident sheds one unit per second. The lower rate, $\DetShedLow$ gene copies per infected person per day, is the mean fecal concentration of the hierarchical model of \citet{hoffmann2023} times the 128\,g of feces per person per day that they assume; the stool concentrations of \citet{arts2023} give $1.6$--$3.9\times10^{8}$ for 30\,g of dry stool. The higher, $\DetShedHigh$, is of the order of the rates back-calculated from wastewater loads and case counts by \citet{prasek2022}, about \DetShedRatio\ times the clinical values. The factor of \DetShedRatio\ between them is the uncertainty in any prevalence attached to a concentration, which is why the results are stated against $C_p$.

\textbf{Limits.} The limits are those the laboratory states for its N1 method after the change of extraction method, in the Ontario Data Template record of the method. The method concentrates 40\,mL of wastewater by centrifugation and extracts the pellet \citep{siemon2023pfp}, and each qPCR reaction analyzes the equivalent of 1\,mL of the original sample, so the sLOD of \DetLOD\ and the sLOQ of \DetLOQ\ gene copies per litre are \DetLODmL\ and \DetLOQmL\ gene copies per reaction. The sLOQ was established by testing. The sLOD is the theoretical limit of one copy per reaction, not a measured one. Because composites are reported as values only at or above the sLOQ, the tested limit decides which composites are quantified, and the assumed one only separates non-detects from composites detected but not quantified. The rule is applied to the composite's value, the mean of its replicates.

\textbf{Analysis.} The analysis is the one-zone posterior of Section~\ref{si:posterior}, with the censored composites entering through the Student-$t$ distribution function: the probability of the interval from the sLOD to the sLOQ for a composite detected but not quantified, and of the interval below the sLOD for a non-detect. The offsets $\ln\rho_s$ are known. The level, which now also sets how many composites are censored, has a normal prior on the log scale centred on the sLOQ with a standard deviation of \DetLevelPriorSd, wide enough to be uninformative but proper when no composite is quantified. The evidence of each hypothesis is the Laplace approximation at the posterior mode. The censored likelihood is not concave, so the mode is found by Newton steps with exact derivatives, started from the best level on a grid and taken on the absolute eigenvalues of the Hessian, which keeps every step downhill. A hypothesis whose Hessian at the end is not positive definite is given no weight. With no censoring this posterior differs from that of the adaptive campaigns only through the observed rather than the expected curvature of the Student-$t$ errors and through the level prior, which change a zone probability by up to 0.1 in test cases, so the case without limits is rerun with the same code and every comparison is made within it. The adaptive campaign chooses its composites as before, without regard to censoring.

\textbf{Effect on the campaigns.} A censored composite says less about the zones it drains than a measured one. The cost depends on how low concentrations run, which Fig.~\ref{fig:si-limits} shows against the plant concentration. Under uniform shedding the upstream sites carry \DetRhoLo--\DetRhoHi\ times the plant concentration, so they reach the limits at about the same point. With the plant above the sLOD, the adaptive campaign names the right zone in \DetAdaptHighLo--\DetAdaptHighHi\,\% of campaigns, against \DetAdaptNoLimitCorrect\,\% if every composite were measured. At the sLOD it does so in \DetAdaptThousandCorrect\,\%, and at \DetCpMin\ gene copies per litre, where \DetAllThreeHundredND\,\% of the composites of the fixed plans are non-detects, in \DetAdaptThreeHundredCorrect\,\%. Treating every composite below the sLOQ alike, without the sLOD, lowers the share at the sLOD to \DetLoqAdaptThousandCorrect\,\% (dashed), so the sLOD is worth using.

The Greenway plant has seldom been near these limits. The limits are those of the laboratory's method since it changed its RNA extraction method on \BatchSwitchDate. On the \DetPlantDates\ dates the plant was sampled after that change, its N1 composite was quantified on \DetPlantQuant\,\%, with a 5th percentile of \DetPlantQFive\ gene copies per litre (the shaded band in Fig.~\ref{fig:si-limits}). A plant concentration at the sLOD corresponds to a prevalence of about \DetPrevThousand\,\% at the clinical shedding rate and \DetPrevHighThousand\,\% at the back-calculated one.

\begin{figure}[h]
  \centering
  \includegraphics[width=0.6\linewidth]{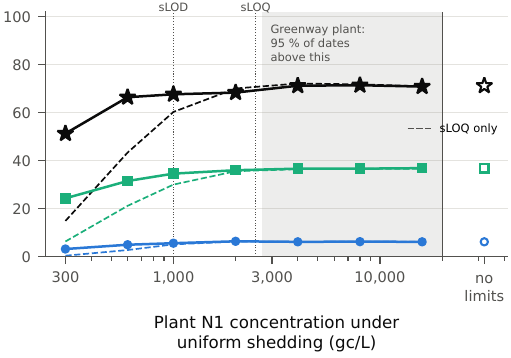}
  \caption{Share of campaigns that name the hot zone with a probability of \AdaptStopPct\,\%, against the plant N1 concentration under uniform shedding, with composites censored at the laboratory's limits (solid) or at the sLOQ only (dashed). Open markers have no limits. The shaded band holds 95\,\% of the Greenway plant's dates after the change of extraction method.}
  \label{fig:si-limits}
\end{figure}

\textbf{Results.} The hospital sewershed was quantified on \DetHospQuant\,\% of \DetHospDates\ dates, detected but not quantified on \DetHospDNQ\,\%, and below the sLOD on \DetHospBelowLOD\,\%, with a median of \DetHospMedian\ gene copies per litre against \DetPlantMedian\ at the plant. Seven days at every site follow the same pattern as the adaptive campaign, naming the right zone in \DetAllNoLimitCorrect\,\% of campaigns with no limits, \DetAllThousandCorrect\,\% at the sLOD, and \DetAllThreeHundredCorrect\,\% at \DetCpMin\ gene copies per litre. Censoring every composite below the sLOQ changes little above the sLOD (adaptive \DetLoqAdaptTwoThousandCorrect--\DetLoqAdaptSixteenThousandCorrect\,\%) and lowers the adaptive share to \DetLoqAdaptThreeHundredCorrect\,\% at \DetCpMin. Of about \DetHypothesesMillions\ million hypothesis evidences, \DetEvidenceText.

\section{Marginalization scores, alternative zoning, and candidate sites}
\label{si:alternatives}
\textbf{Student areas.} Student areas can score as marginalized for reasons that are temporary, such as low income and renting. A DA is flagged as a student area when at least \EqStudentThresholdPct\,\% of its residents are aged 15 to 24, against a median of \EqStudentMedianShare\,\% in Greenway. In all, \EqStudentDAs\ DAs are flagged. They hold about \EqStudentPeople\ people, at most \EqStudentZoneShare\,\% of a zone (\EqStudentZone), and their material resources score, \EqStudentMat, is not above that of the other DAs, \EqOtherMat. They are kept rather than excluded.

\textbf{Alternative zoning.} An alternative zoning, beside the main one, follows the material resources score. Its cuts come from the same eligible nodes and drainage trees as in Section~\ref{sec:methods-zones}, and each arriving sewer is still divided on its own, but the cuts are chosen to make each zone as uniform in the score as possible. This is a form of the p-regions problem of \citet{duque2011}, which groups areas into $p$ contiguous regions so as to minimize the sum of the dissimilarities between pairs of areas in the same region. A unit is the set of people who drain first to one eligible node, with population $p_i$ and mean score $x_i$, and the program minimizes $\sum p_i p_j (x_i-x_j)^2$ over the pairs of units that share a zone. Unlike \citet{duque2011}, the pairs are weighted by their populations and each of the \ZoneCount\ zones must hold \AltZoneLoPct\ to \AltZoneHiPct\,\% of the population. The zones are contiguous because they are cut from the drainage tree, so two units share a zone when no cut lies on the paths between them, and the problem is solved exactly as a mixed-integer linear program. A zoning is scored by $R^2$, the share of the variance of the score among all residents that lies between zones.
The ON-Marg zoning runs through the same transport and design calculations as the main zoning, with its own candidate sites: the plant, its arriving sewers, and the zone outlets.

\textbf{Wider pool of candidate sites.} A wider pool of candidate sites keeps the zones of the main zoning and tests whether convenient sites inside them, beyond their outlets, help: the pumping stations, the maintenance holes the City uses for flow monitoring, and public maintenance holes off the roadway (in a boulevard, park, sidewalk, or on City land, from the City's location attribute), which are easier to reach than those in the roadway, and with no drop structure. Only the condition on drop structures comes from the City. Its design manual rules out drop structures at maintenance holes used for City sampling (Section 3.15.17 of \citet{london2024dsrm3}), and the location is an access choice of this study. Each new site must receive the sewage of at least \EqPoolMinPop\ people, judged by its share of the plant's mean flow in the hydraulic model rather than by the population upstream in the network graph, which credits a site below a flow split with everyone above the split. The pool runs through the same transport and design calculations as the main zoning. A site that sees part of a zone is still taken to measure the zone's per-person shedding, which flatters sites that see only a small part of a zone; the population floor limits this.

\textbf{Designs.} The minimax problem is also solved with fractional site-days, which makes it convex, so its global optimum shows how close the greedy fair plan comes. A third design limits the gap between zones, adding the site-days that most reduce the ratio of the largest to the smallest zone standard deviation until it is at most \EqRatioTarget, and then those that most raise $D_s$ while keeping it there.

\textbf{Results.} Within a zone, the median spread of DA material resources scores is \EqMatWithin, against \EqMatBetween\ between zones. Across the \ZoneCount\ zones of the first full-rank plan, the rank correlation of zone standard deviation with the score is \EqRhoMat\ for material resources ($p=\EqPMat$), \EqRhoAge\ for age and labour force ($p=\EqPAge$), \EqRhoHouse\ for households and dwellings ($p=\EqPHouse$), and \EqRhoRace\ for racialized and newcomer populations ($p=\EqPRace$). Each $p$ is the two-sided probability of a rank correlation at least this strong if zone standard deviation and score were unrelated, from the $t$ approximation with $n-2=\EqRhoDf$ degrees of freedom for the $n=\ZoneCount$ zones. Under the precision plan the concentration index of zone variance on material resources stays at \EqCIDsLo--\EqCIDsHi\ at every budget, and under the fair plan it falls to \EqCIMmLo--\EqCIMmHi\ from \EqRatioMmFrom\ site-days on. Of the fair plan's \EqMmMaxDays\ site-days, \EqMmTopDays\ are at \EqMmTopSites, and its best zone at \EqRefBudget\ site-days has a standard deviation of \EqBestMmFortyFive, against \EqBestDsFortyFive\ under the precision plan. From \EqRefBudget\ site-days on, the greedy fair plan is within \EqRelaxGapLo--\EqRelaxGapHi\,\% of the best possible worst zone (\EqWorstMmFortyFive\ against \EqRelaxFortyFive\ at \EqRefBudget). At \EqStart\ site-days it is far from it (\EqGreedyFourteen\ against \EqRelaxFourteen), because the optimum spreads fractions of a day over sites in a way that whole days cannot copy. The design that keeps every zone within \EqRatioTarget\ times the best does not meet that bound within \EqRTwoMaxDays\ site-days, and its best ratio is \EqRTwoBestRatio. At \EqRTwoMaxDays\ site-days its worst zone is less precise than under minimax (\EqRTwoWorstTwoHundred\ against \EqWorstMmTwoHundred), and its best zone is held at \EqRTwoBestTwoHundred.

Cutting the network by material resources raises the share of the score's variance between zones only from \EqRSqMain\ to \EqRSqOnm, because marginalized and other DAs drain to the same branches (Fig.~\ref{fig:zones-onmarg}). The most marginalized zone of that zoning has a site of its own, but the zones between trunk sites are still the worst estimated, at \AltOnmStartRatio\ times the best.

\begin{figure}[h]
  \centering
  \includegraphics[width=0.8\linewidth]{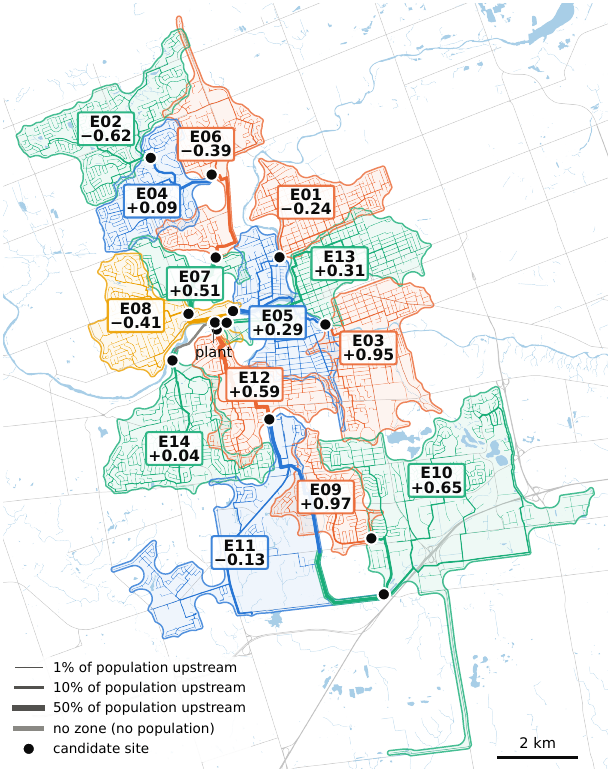}
  \caption{The alternative zoning cut by ON-Marg material resources, with each zone's mean score (higher is more marginalized) and its \AltOnmSites\ candidate sites. Symbols as in Fig.~\ref{fig:zones}.}
  \label{fig:zones-onmarg}
\end{figure}

The ON-Marg zoning has \EqOnmZones\ zones and \AltOnmSites\ candidate sites. Its most marginalized zone scores \EqOnmMaxMean, against \EqMainMaxMean\ for the main zoning. Allowing zones down to 3 or 2\,\% of the catchment raises the share of the score's variance between zones to \EqRSqOnmThree\ or \EqRSqOnmTwo, and no further, so about two-thirds of the variation in material resources lies within any zoning the network allows. The most marginalized zone, \AltOnmTopZone\ (score \AltOnmTopScore), has a standard deviation of \AltOnmTopSd\ in the first full-rank plan. The concentration index moves from \AltMainStartCI\ to \AltOnmStartCI, the rank correlation of zone standard deviation with the score is \AltOnmStartRho\ ($p=\AltOnmStartRhoP$), and the worst zone is \AltOnmStartWorstZone. The fair plan needs \AltOnmMmFactorThree\ site-days to bring every zone within a factor of \EqTargetLoose, against \EqFactorThreeMm\ on the main zoning, the best possible worst zone at \EqRefBudget\ site-days is \AltOnmRelaxFortyFive\ against \AltMainRelaxFortyFive, and separating every pair of zones under a hot spot takes \AltOnmHotSiteDays\ site-days at \AltOnmHotSites\ sites, against \DesignFullSiteDays.

Of the \PoolCandidates\ candidates of the wider pool, \PoolDropped\ receive the flow of fewer than \EqPoolMinPop\ people in the model and are dropped, leaving \PoolPumps\ pumping stations, \PoolFlowMonitors\ flow-monitoring maintenance holes, \PoolOffRoad\ off-road maintenance holes, and the current sites. The fair plan brings every zone within a factor of \EqTargetTight\ in \AltPoolMmFactorTwo\ site-days, against \EqFactorTwoMm, and the best possible worst zone at \EqRefBudget\ site-days falls from \AltMainRelaxFortyFive\ to \AltPoolRelaxFortyFive. The best fractional fair plan of \PoolFigSiteDays\ site-days still spends \PoolTopTwoPct\,\% of its days at two trunk zone outlets, \PoolTopTwoSites.

\section{Cross-site checks}
\label{si:crosssite}\label{sec:methods-crosssite}
Two checks use the dates on which both sites were sampled. The first tests whether composite errors are shared between sites. The daily residuals of the two sites are correlated, separately for composites analyzed on the same date, in one laboratory batch, and on different dates. The laboratory did not record the analysis date before December 2022, and in that period it is usually set to the sample date, so there the split by batch is little more than a split by sample date. PMMoV carries no epidemic signal, so a shared PMMoV residual points to the laboratory or to weather. The residual of the plant's daily flow separates the two, and the other London plants, analyzed in the same laboratory, serve as a reference. The same correlations are computed for each period of the RNA extraction method recorded in the data, and in rolling four-month windows stepped by one month, to see whether a shared error persists or belongs to one period.

The second check estimates how strongly the hospital appears in the plant signal. The hospital's share of the plant's N1 load is $w = (Q_h/Q_p)(C_h/C_p)$, from the paired concentrations, the plant's daily flow $Q_p$, and the hospital's flow $Q_h$. A hospital excursion $x$ above its trend, on the log scale, moves the plant by $\ln(1 + w(e^{x}-1))$. The hospital flow has not been measured, so $w$ is given for an assumed range of \DilQhLo--\DilQhHi\,m$^3$/d. The regression slope of the plant's residual on the hospital's is its empirical counterpart.

\subsection{Shared laboratory error belongs mostly to one extraction method}
\label{sec:results-crosssite}
Over the whole record, PMMoV residuals at the plant and the hospital are correlated when the two are analyzed in the same batch (Spearman $\rho=\XPMMoVSameRho$, 95\,\% interval \XPMMoVSameLo--\XPMMoVSameHi) and not otherwise ($\rho=\XPMMoVDiffRho$). Across the London plants the PMMoV correlation is \XPMMoVPlantsLo--\XPMMoVPlantsHi, and it is unrelated to the plant flow. For N1 the shared part is small ($\rho=\XNOneRho$).

Most of this shared error belongs to the period when RNA was extracted with one kit, which ended on \BatchRNeasyEnd. Between the Greenway plant and another London plant, the same-batch correlation was \BatchRneVxPm\ for PMMoV and \BatchRneVxNone\ for N1 in that period, and \BatchPostVxPm\ and \BatchPostVxNone\ after the change of method on \BatchSwitchDate. The PMMoV replicate noise at the plant fell at the same date, from \BatchGrwyPmRepRne\ to \BatchGrwyPmRepPost, and its day-to-day residual from \BatchGrwyPmDayRne\ to \BatchGrwyPmDayPost. The hospital's PMMoV residual did not fall (\BatchVictPmDay), so its day-to-day variation is mostly real variation in the sewershed. Between the plant and the hospital, a PMMoV correlation remains after the change, \BatchPostVictPm\ (\BatchPostVictPmLo--\BatchPostVictPmHi; $n=\BatchPostVictPmN$) on same-batch dates and \BatchPostVictPmDiff\ on different-batch dates. It rests on one pair of sites and is not seen between the two plants. For N1 after the change the shared part is \BatchPostVictNone\ with the hospital and \BatchPostVxNone\ with the other plant, so for the N1 design a batch correlation of about 0.2 is a reasonable upper value.

\subsection{A hospital surge barely moves the plant}
\label{sec:results-dilution}
On \DilPairedDates\ paired dates the hospital's N1 concentration is a median \DilRatio\ times the plant's. For an assumed hospital flow of \DilQhLo--\DilQhHi\,m$^3$/d, its share of the plant's N1 load is \DilWLo--\DilWHi\,\%, and an excursion \DilExcursionFactor\ times its trend, the 95th percentile, moves the plant by \DilShiftLo--\DilShiftHi\,\%. The observed slope of the plant residual on the hospital residual is \DilSlope\ (95\,\% interval \DilSlopeLo\ to \DilSlopeHi). It is far larger than the hospital's share of the load, so it measures variation shared by the two sites, such as the laboratory batch (Section~\ref{sec:results-crosssite}), rather than hospital sewage reaching the plant.

\putbib[references]
\end{bibunit}
\fi

\begin{thebibliography}{55}
\providecommand{\natexlab}[1]{#1}
\providecommand{\url}[1]{\texttt{#1}}
\expandafter\ifx\csname urlstyle\endcsname\relax
  \providecommand{\doi}[1]{doi: #1}\else
  \providecommand{\doi}{doi: \begingroup \urlstyle{rm}\Url}\fi

\bibitem[Abu-Bakar et~al.(2021)Abu-Bakar, Williams, and Hallett]{abubakar2021}
H.~Abu-Bakar, L.~Williams, and S.~H. Hallett.
\newblock {Quantifying the impact of the COVID-19 lockdown on household water
  consumption patterns in England}.
\newblock \emph{npj Clean Water}, 4:\penalty0 13, 2021.
\newblock \doi{10.1038/s41545-021-00103-8}.

\bibitem[Ahmed et~al.(2020)Ahmed, Bertsch, Bibby, Haramoto, Hewitt, Huygens,
  Gyawali, Korajkic, Riddell, Sherchan, Simpson, Sirikanchana, Symonds,
  Verhagen, Vasan, Kitajima, and Bivins]{ahmed2020}
W.~Ahmed, P.~M. Bertsch, K.~Bibby, E.~Haramoto, J.~Hewitt, F.~Huygens,
  P.~Gyawali, A.~Korajkic, S.~Riddell, S.~P. Sherchan, S.~L. Simpson,
  K.~Sirikanchana, E.~M. Symonds, R.~Verhagen, S.~S. Vasan, M.~Kitajima, and
  A.~Bivins.
\newblock {Decay of SARS-CoV-2 and surrogate murine hepatitis virus RNA in
  untreated wastewater to inform application in wastewater-based epidemiology}.
\newblock \emph{Environmental Research}, 191:\penalty0 110092, 2020.
\newblock \doi{10.1016/j.envres.2020.110092}.

\bibitem[Atkinson et~al.(2007)Atkinson, Donev, and Tobias]{atkinson2007}
A.~C. Atkinson, A.~N. Donev, and R.~D. Tobias.
\newblock \emph{{Optimum Experimental Designs, with SAS}}.
\newblock Oxford University Press, Oxford, 2007.

\bibitem[Ban et~al.(2025)Ban, Kim, Kim, Kim, and Kang]{ban2025}
M.~J. Ban, K.~Kim, S.~Kim, L.~H. Kim, and J.~H. Kang.
\newblock {Comparative assessment of sewer sampling methods for infectious
  disease surveillance: Insights from transport modeling and simulations of
  SARS-CoV-2 emissions}.
\newblock \emph{Water Research}, 278:\penalty0 123373, 2025.
\newblock \doi{10.1016/j.watres.2025.123373}.

\bibitem[Banik et~al.(2015)Banik, Alfonso, Torres, Mynett, Di~Cristo, and
  Leopardi]{banik2015}
B.~K. Banik, L.~Alfonso, A.~S. Torres, A.~Mynett, C.~Di~Cristo, and
  A.~Leopardi.
\newblock {Optimal placement of water quality monitoring stations in sewer
  systems: an information theory approach}.
\newblock \emph{Procedia Engineering}, 119:\penalty0 1308--1317, 2015.
\newblock \doi{10.1016/j.proeng.2015.08.956}.

\bibitem[Banik et~al.(2017)Banik, Alfonso, Di~Cristo, and Leopardi]{banik2017}
B.~K. Banik, L.~Alfonso, C.~Di~Cristo, and A.~Leopardi.
\newblock {Greedy Algorithms for Sensor Location in Sewer Systems}.
\newblock \emph{Water}, 9:\penalty0 856, 2017.
\newblock \doi{10.3390/w9110856}.

\bibitem[Barrios et~al.(2021)Barrios, Lim, Kelley, and Li]{barrios2021}
R.~E. Barrios, C.~Lim, M.~S. Kelley, and X.~Li.
\newblock {SARS-CoV-2 concentrations in a wastewater collection system
  indicated potential COVID-19 hotspots at the zip code level}.
\newblock \emph{Science of the Total Environment}, 800:\penalty0 149480, 2021.
\newblock \doi{10.1016/j.scitotenv.2021.149480}.

\bibitem[Burnet et~al.(2023)Burnet, Cauchie, Walczak, Goeders, and
  Ogorzaly]{burnet2023}
J.~B. Burnet, H.~M. Cauchie, C.~Walczak, N.~Goeders, and L.~Ogorzaly.
\newblock {Persistence of endogenous RNA biomarkers of SARS-CoV-2 and PMMoV in
  raw wastewater: Impact of temperature and implications for wastewater-based
  epidemiology}.
\newblock \emph{Science of the Total Environment}, 857:\penalty0 159401, 2023.
\newblock \doi{10.1016/j.scitotenv.2022.159401}.

\bibitem[Calle et~al.(2021)Calle, Martínez, Brugués-i Pujolràs, Farreras,
  Saló-Grau, Pueyo-Ros, and Corominas]{calle2021}
E.~Calle, D.~Martínez, R.~Brugués-i Pujolràs, M.~Farreras, J.~Saló-Grau,
  J.~Pueyo-Ros, and L.~Corominas.
\newblock {Optimal selection of monitoring sites in cities for SARS-CoV-2
  surveillance in sewage networks}.
\newblock \emph{Environment International}, 157:\penalty0 106768, 2021.
\newblock \doi{10.1016/j.envint.2021.106768}.

\bibitem[{City of London}(2021)]{london2021greenway}
{City of London}.
\newblock {Background: Greenway Wastewater Treatment Plant Flood Protection
  Project}.
\newblock Get Involved London,
  \url{https://getinvolved.london.ca/greenway-climate-change/background}, 2021.
\newblock Accessed 4 November 2026.

\bibitem[{City of London}(2026)]{londonopendata}
{City of London}.
\newblock {City of London Open Data}.
\newblock \url{https://opendata.london.ca}, 2026.
\newblock Accessed 2 November 2026.

\bibitem[Cowger et~al.(2025)Cowger, Link, Hart, Sharp, Nair, Balasubramanian,
  Moallef, Chen, Hanage, Tabb, Hall, Ojikutu, Krieger, and Bassett]{cowger2025}
T.~L. Cowger, N.~B. Link, J.~D. Hart, M.~T. Sharp, S.~Nair, R.~Balasubramanian,
  S.~Moallef, J.~Chen, W.~P. Hanage, L.~P. Tabb, K.~T. Hall, B.~O. Ojikutu,
  N.~Krieger, and M.~T. Bassett.
\newblock {Visualizing Neighborhood COVID-19 Levels, Trends, and Inequities in
  Wastewater: An Equity-Centered Approach and Comparison to CDC Methods}.
\newblock \emph{Journal of Public Health Management and Practice}, 31\penalty0
  (2):\penalty0 270--282, 2025.
\newblock \doi{10.1097/PHH.0000000000002049}.

\bibitem[Crowley et~al.(2025)Crowley, Tait, Panoutsos, Speight, and
  Esnaola]{crowley2025}
G.~Crowley, S.~Tait, G.~Panoutsos, V.~Speight, and I.~Esnaola.
\newblock {Information-theoretic sensor placement for large sewer networks}.
\newblock \emph{Water Research}, 268:\penalty0 122718, 2025.
\newblock \doi{10.1016/j.watres.2024.122718}.

\bibitem[Cuadros et~al.(2026)Cuadros, Chen, and Tang]{cuadros2026}
D.~F. Cuadros, X.~Chen, and M.~Tang.
\newblock {Toward Sub-Sewershed Spatio-Temporal Wastewater Surveillance: A
  Critical Review and a Candidate Multimodal Foundation-Model Framework}.
\newblock \emph{Environments}, 13\penalty0 (7):\penalty0 382, 2026.
\newblock \doi{10.3390/environments13070382}.

\bibitem[D'Aoust et~al.(2024)D'Aoust, Hegazy, Ramsay, Yang, Dhiyebi, Edwards,
  Servos, Ybazeta, Habash, Goodridge, Poon, Arts, Brown, Payne, Kirkwood,
  Simmons, Desaulniers, Ormeci, Kyle, Bulir, Charles, McKay, Gilbride, Oswald,
  Peng, Pileggi, Wang, Tong, Orellano, {WSI Consortium}, DeGroot, and
  Delatolla]{daoust2024}
P.~M. D'Aoust, N.~Hegazy, N.~T. Ramsay, M.~I. Yang, H.~A. Dhiyebi, E.~Edwards,
  M.~R. Servos, G.~Ybazeta, M.~Habash, L.~Goodridge, A.~Poon, E.~Arts, R.~S.
  Brown, S.~J. Payne, A.~Kirkwood, D.~Simmons, J.-P. Desaulniers, B.~Ormeci,
  C.~Kyle, D.~Bulir, T.~Charles, R.~M. McKay, K.~Gilbride, C.~Oswald, H.~Peng,
  V.~Pileggi, M.~L. Wang, A.~Tong, D.~Orellano, {WSI Consortium}, C.~T.
  DeGroot, and R.~Delatolla.
\newblock {SARS-CoV-2 viral titer measurements in Ontario, Canada wastewaters
  throughout the COVID-19 pandemic}.
\newblock \emph{Scientific Data}, 11:\penalty0 656, 2024.
\newblock \doi{10.1038/s41597-024-03414-w}.

\bibitem[{DeGroot Research Group}(2026)]{swmmbuilder}
{DeGroot Research Group}.
\newblock {swmmbuilder: build SWMM models from municipal sewer GIS data}.
\newblock \url{https://github.com/DeGrootResearchGroup/swmmbuilder}, 2026.
\newblock Version 0.2.0, commit f6608ba.

\bibitem[{Environment and Climate Change Canada}(2026)]{eccc2026climate}
{Environment and Climate Change Canada}.
\newblock {Historical Climate Data}.
\newblock \url{https://climate.weather.gc.ca}, 2026.
\newblock Daily data, LONDON CS, climate ID 6144478. Accessed 3 November 2026.

\bibitem[Gkatzioura and Zafeirakou(2023)]{gkatzioura2023}
A.~Gkatzioura and A.~Zafeirakou.
\newblock {Optimal Selection of Sampling Points for Detecting SARS-CoV-2 RNA in
  Sewer System Using NSGA-II Algorithm}.
\newblock \emph{Water}, 15:\penalty0 4076, 2023.
\newblock \doi{10.3390/w15234076}.

\bibitem[Guo et~al.(2023)Guo, Liu, Gao, Zhou, Sivakumar, and Jiang]{guo2023}
Y.~Guo, Y.~C. Liu, S.~H. Gao, X.~Zhou, M.~Sivakumar, and G.~M. Jiang.
\newblock {Effects of Temperature and Water Types on the Decay of Coronavirus:
  A Review}.
\newblock \emph{Water}, 15:\penalty0 1051, 2023.
\newblock \doi{10.3390/w15061051}.

\bibitem[Haak et~al.(2022)Haak, Delic, Li, Guarin, Mazurowski, Dastjerdi,
  Dewan, and Pagilla]{haak2022}
L.~Haak, B.~Delic, L.~Li, T.~Guarin, L.~Mazurowski, N.~G. Dastjerdi, A.~Dewan,
  and K.~Pagilla.
\newblock {Spatial and temporal variability and data bias in wastewater
  surveillance of SARS-CoV-2 in a sewer system}.
\newblock \emph{Science of the Total Environment}, 805:\penalty0 150390, 2022.
\newblock \doi{10.1016/j.scitotenv.2021.150390}.

\bibitem[Impalli et~al.(2025)Impalli, Bergland, Saad-Roy, Grenfell, Levin,
  Larsson, and Laxminarayan]{impalli2025}
I.~Impalli, E.~Bergland, C.~M. Saad-Roy, B.~T. Grenfell, S.~A. Levin, D.~G.~J.
  Larsson, and R.~Laxminarayan.
\newblock {Optimal sampling frequency and site selection for wastewater and
  environmental surveillance of infectious pathogens: A value of information
  assessment}.
\newblock \emph{PLOS Computational Biology}, 21\penalty0 (6):\penalty0
  e1013190, 2025.
\newblock \doi{10.1371/journal.pcbi.1013190}.

\bibitem[Khorshidi et~al.(2018)Khorshidi, Nikoo, and Sadegh]{khorshidi2018}
M.~S. Khorshidi, M.~R. Nikoo, and M.~Sadegh.
\newblock {Optimal and objective placement of sensors in water distribution
  systems using information theory}.
\newblock \emph{Water Research}, 143:\penalty0 218--228, 2018.
\newblock \doi{10.1016/j.watres.2018.06.050}.

\bibitem[Kim et~al.(2022)Kim, Ban, Kim, Park, Stenstrom, and Kang]{kim2022}
K.~Kim, M.~J. Ban, S.~Kim, M.~H. Park, M.~K. Stenstrom, and J.~H. Kang.
\newblock {Optimal allocation and operation of sewer monitoring sites for
  wastewater-based disease surveillance: A methodological proposal}.
\newblock \emph{Journal of Environmental Management}, 320:\penalty0 115806,
  2022.
\newblock \doi{10.1016/j.jenvman.2022.115806}.

\bibitem[König et~al.(2023)König, Ariano, and Joksimovic]{konig2023}
A.~W. König, S.~S. Ariano, and D.~Joksimovic.
\newblock {Analysis of sampling strategies for pulse loads of SARS-CoV-2:
  implications for wastewater-based epidemiology}.
\newblock \emph{Water Science and Technology}, 88:\penalty0 1039, 2023.
\newblock \doi{10.2166/wst.2023.233}.

\bibitem[Larson et~al.(2020)Larson, Berman, and Nourinejad]{larson2020}
R.~C. Larson, O.~Berman, and M.~Nourinejad.
\newblock {Sampling manholes to home in on SARS-CoV-2 infections}.
\newblock \emph{PLOS ONE}, 15\penalty0 (10):\penalty0 e0240007, 2020.
\newblock \doi{10.1371/journal.pone.0240007}.

\bibitem[Li et~al.(2023{\natexlab{a}})Li, Denise, Diggle, Grimsley, Holmes,
  James, Jersakova, Mole, Nicholson, Smith, Richardson, Rowe, Rowlingson,
  Torabi, Wade, and Blangiardo]{li2023spatial}
G.~Q. Li, H.~Denise, P.~Diggle, J.~Grimsley, C.~Holmes, D.~James, R.~Jersakova,
  C.~Mole, G.~Nicholson, C.~R. Smith, S.~Richardson, W.~Rowe, B.~Rowlingson,
  F.~Torabi, M.~J. Wade, and M.~Blangiardo.
\newblock {A spatio-temporal framework for modelling wastewater concentration
  during the COVID-19 pandemic}.
\newblock \emph{Environment International}, 172:\penalty0 107765,
  2023{\natexlab{a}}.
\newblock \doi{10.1016/j.envint.2023.107765}.

\bibitem[Li et~al.(2023{\natexlab{b}})Li, Ahmed, Metcalfe, Smith, Choi,
  Jackson, Cen, Zheng, Simpson, Thomas, Mueller, and Thai]{li2023}
J.~Y. Li, W.~Ahmed, S.~Metcalfe, W.~J.~M. Smith, P.~M. Choi, G.~Jackson, X.~T.
  Cen, M.~Zheng, S.~L. Simpson, K.~V. Thomas, J.~F. Mueller, and P.~K. Thai.
\newblock {Impact of sewer biofilms on fate of SARS-CoV-2 RNA and wastewater
  surveillance}.
\newblock \emph{Nature Water}, 1, 2023{\natexlab{b}}.
\newblock \doi{10.1038/s44221-023-00033-4}.

\bibitem[Lo et~al.(2025)Lo, So, Wong, Mohammad, Law, Chan, Tsang, Lo, Kung, Au,
  and Chuang]{lo2025}
E.~S. Lo, S.~C. So, L.~T. Wong, K.~N. Mohammad, K.~Y. Law, K.~S. Chan, S.~W.
  Tsang, D.~Lo, K.~H. Kung, A.~K. Au, and S.~K. Chuang.
\newblock {Optimisation of wastewater surveillance for COVID-19 after
  resumption of normalcy from the pandemic: A case of Hong Kong}.
\newblock \emph{Epidemics}, 53:\penalty0 100853, 2025.
\newblock \doi{10.1016/j.epidem.2025.100853}.

\bibitem[Lucertini et~al.(1993)Lucertini, Perl, and Simeone]{lucertini1993}
M.~Lucertini, Y.~Perl, and B.~Simeone.
\newblock {Most uniform path partitioning and its use in image processing}.
\newblock \emph{Discrete Applied Mathematics}, 42\penalty0 (2--3):\penalty0
  227--256, 1993.
\newblock \doi{10.1016/0166-218X(93)90048-S}.

\bibitem[Matheson et~al.(2023)Matheson, Moloney, and {van Ingen}]{onmarg2023}
F.~I. Matheson, G.~Moloney, and T.~{van Ingen}.
\newblock {2021 Ontario Marginalization Index: User Guide}.
\newblock Technical report, St. Michael's Hospital (Unity Health Toronto) and
  Public Health Ontario, Toronto, ON, 2023.

\bibitem[McCall et~al.(2017)McCall, Palmitessa, Blumensaat, Morgenroth, and
  Ort]{mccall2017}
A.~K. McCall, R.~Palmitessa, F.~Blumensaat, E.~Morgenroth, and C.~Ort.
\newblock {Modeling in-sewer transformations at catchment scale - implications
  on drug consumption estimates in wastewater-based epidemiology}.
\newblock \emph{Water Research}, 122:\penalty0 655, 2017.
\newblock \doi{10.1016/j.watres.2017.05.034}.

\bibitem[McCall et~al.(2022)McCall, Fang, Li, Czubai, Juan, LaTurner, Ensor,
  Hopkins, Bedient, and Stadler]{mccall2022}
C.~McCall, Z.~N. Fang, D.~F. Li, A.~J. Czubai, A.~Juan, Z.~LaTurner, K.~Ensor,
  L.~Hopkins, P.~Bedient, and L.~B. Stadler.
\newblock {Modeling SARS-CoV-2 RNA degradation in small and large sewersheds}.
\newblock \emph{Environmental Science: Water Research \& Technology},
  8:\penalty0 290, 2022.
\newblock \doi{10.1039/d1ew00717c}.

\bibitem[Mercier et~al.(2025)Mercier, D'Aoust, Eid, Hegazy, Kabir, Wan,
  Pisharody, Renouf, Stephenson, Graber, MacKenzie, and Delatolla]{mercier2025}
E.~Mercier, P.~M. D'Aoust, W.~Eid, N.~Hegazy, P.~Kabir, S.~Wan, L.~Pisharody,
  E.~Renouf, S.~Stephenson, T.~E. Graber, A.~E. MacKenzie, and R.~Delatolla.
\newblock {Sewer transport conditions and their role in the decay of endogenous
  SARS-CoV-2 and pepper mild mottle virus from source to collection}.
\newblock \emph{International Journal of Hygiene and Environmental Health},
  263:\penalty0 114477, 2025.
\newblock \doi{10.1016/j.ijheh.2024.114477}.

\bibitem[{Natural Resources Canada}(2026)]{nrcan2026hrdem}
{Natural Resources Canada}.
\newblock {High Resolution Digital Elevation Model (HRDEM) -- CanElevation
  Series}.
\newblock
  \url{https://open.canada.ca/data/en/dataset/957782bf-847c-4644-a757-e383c0057995},
  2026.
\newblock 1\,m mosaic 8\_1, bare-earth model (DTM), CGVD2013. Accessed 6
  November 2026.

\bibitem[Nourinejad et~al.(2021)Nourinejad, Berman, and Larson]{nourinejad2021}
M.~Nourinejad, O.~Berman, and R.~C. Larson.
\newblock {Placing sensors in sewer networks: A system to pinpoint new cases of
  coronavirus}.
\newblock \emph{PLOS ONE}, 16\penalty0 (4):\penalty0 e0248893, 2021.
\newblock \doi{10.1371/journal.pone.0248893}.

\bibitem[Oswald et~al.(2025)Oswald, Melles, Gilbride, Goitom, Ariano, Johnston,
  Hataley, Tehrani, Dannah, Aqeel, Wellen, Li, and Liss]{oswald2025}
C.~Oswald, S.~Melles, K.~Gilbride, E.~Goitom, S.~Ariano, A.~Johnston,
  E.~Hataley, A.~Tehrani, N.~Dannah, H.~Aqeel, C.~Wellen, J.~M. Li, and
  S.~Liss.
\newblock {Identification of sentinel upstream community sites for wastewater
  surveillance of SARS-CoV-2 in a large urban area}.
\newblock \emph{Water Research}, 284:\penalty0 123958, 2025.
\newblock \doi{10.1016/j.watres.2025.123958}.

\bibitem[Rossman and Simon(2022)]{rossman2022manual}
L.~A. Rossman and M.~A. Simon.
\newblock {Storm Water Management Model User's Manual, Version 5.2}.
\newblock Technical Report EPA/600/R-22/030, U.S. Environmental Protection
  Agency, Office of Research and Development, Cincinnati, OH, 2022.

\bibitem[Saingam et~al.(2024)Saingam, Jain, Woicik, Li, Candry, Redcorn, Wang,
  Himmelfarb, Bryan, Gattuso, and Winkler]{saingam2024}
P.~Saingam, T.~Jain, A.~Woicik, B.~Li, P.~Candry, R.~Redcorn, S.~Wang,
  J.~Himmelfarb, A.~Bryan, M.~Gattuso, and M.~K.~H. Winkler.
\newblock {Integrating socio-economic vulnerability factors improves
  neighborhood-scale wastewater-based epidemiology for public health
  applications}.
\newblock \emph{Water Research}, 254:\penalty0 121415, 2024.
\newblock \doi{10.1016/j.watres.2024.121415}.

\bibitem[Salem and Abokifa(2024)]{salem2024}
A.~K. Salem and A.~A. Abokifa.
\newblock {Sensor Placement Optimization in Sewer Networks: Machine
  Learning-Based Source Identification Approach}.
\newblock \emph{Journal of Water Resources Planning and Management},
  150:\penalty0 04024048, 2024.
\newblock \doi{10.1061/jwrmd5.wreng-6430}.

\bibitem[Shang et~al.(2002)Shang, Uber, and Polycarpou]{shang2002}
F.~Shang, J.~G. Uber, and M.~M. Polycarpou.
\newblock {Particle Backtracking Algorithm for Water Distribution System
  Analysis}.
\newblock \emph{Journal of Environmental Engineering}, 128\penalty0
  (5):\penalty0 441--450, 2002.
\newblock \doi{10.1061/(ASCE)0733-9372(2002)128:5(441)}.

\bibitem[{Statistics Canada}(2022{\natexlab{a}})]{statcan2022census}
{Statistics Canada}.
\newblock {Census Profile, 2021 Census of Population}.
\newblock Statistics Canada Catalogue no. 98-316-X2021001, 2022{\natexlab{a}}.

\bibitem[{Statistics Canada}(2022{\natexlab{b}})]{statcan2022gaf}
{Statistics Canada}.
\newblock {Geographic Attribute File, 2021 Census}.
\newblock Statistics Canada Catalogue no. 92-151-X2021001, 2022{\natexlab{b}}.

\bibitem[{Statistics Canada}(2026)]{statcan2026water}
{Statistics Canada}.
\newblock {Potable water use by sector and average daily use}.
\newblock Table 38-10-0271-01, Survey of Drinking Water Plants, 2024.
  \url{https://doi.org/10.25318/3810027101-eng}, 2026.
\newblock Released 28 September 2026.

\bibitem[Torres et~al.(2026)Torres, Docrat, Rose, Fabris-Rotelli, Stander,
  le~Roux, Schaefer, Jele, Dudeni-Tlhone, Holloway, Debba, Abdelatif, Ludick,
  Klinkert, and Mohungoo]{torres2026}
M.~Torres, R.~Docrat, D.~Rose, I.~Fabris-Rotelli, R.~Stander, W.~le~Roux,
  L.~Schaefer, J.~Jele, N.~Dudeni-Tlhone, J.~Holloway, P.~Debba, N.~Abdelatif,
  C.~Ludick, C.~Klinkert, and S.~Mohungoo.
\newblock {Modelling of spatially misaligned wastewater-based surveillance
  data}.
\newblock \emph{Spatial Statistics}, 74:\penalty0 101012, 2026.
\newblock \doi{10.1016/j.spasta.2026.101012}.

\bibitem[{U.S. Environmental Protection Agency}(2014)]{epa2014ii}
{U.S. Environmental Protection Agency}.
\newblock {Guide for Estimating Infiltration and Inflow}.
\newblock Technical report, U.S. Environmental Protection Agency, Region 1 (New
  England), Boston, MA, June 2014.

\bibitem[Wagner et~al.(2015)Wagner, Neupauer, and Cichowitz]{wagner2015}
D.~E. Wagner, R.~M. Neupauer, and C.~Cichowitz.
\newblock {Adjoint-Based Probabilistic Source Characterization in
  Water-Distribution Systems with Transient Flows and Imperfect Sensors}.
\newblock \emph{Journal of Water Resources Planning and Management},
  141\penalty0 (9):\penalty0 04015003, 2015.
\newblock \doi{10.1061/(ASCE)WR.1943-5452.0000508}.

\bibitem[Wagstaff et~al.(1991)Wagstaff, Paci, and {van
  Doorslaer}]{wagstaff1991}
A.~Wagstaff, P.~Paci, and E.~{van Doorslaer}.
\newblock {On the measurement of inequalities in health}.
\newblock \emph{Social Science \& Medicine}, 33\penalty0 (5):\penalty0
  545--557, 1991.
\newblock \doi{10.1016/0277-9536(91)90212-U}.

\bibitem[Wang et~al.(2023)Wang, Liu, VanTassell, Hilton, Guo, Sablon, Wolfe,
  Freeman, Rose, Holt, Browning, Bryan, Waller, Teunis, and Moe]{wang2023}
Y.~K. Wang, P.~B. Liu, J.~VanTassell, S.~P. Hilton, L.~Z. Guo, O.~Sablon,
  M.~Wolfe, L.~Freeman, W.~Rose, C.~Holt, M.~Browning, M.~Bryan, L.~Waller,
  P.~F.~M. Teunis, and C.~L. Moe.
\newblock {When case reporting becomes untenable: Can sewer networks tell us
  where COVID-19 transmission occurs?}
\newblock \emph{Water Research}, 229:\penalty0 119516, 2023.
\newblock \doi{10.1016/j.watres.2022.119516}.

\bibitem[Wiesner-Friedman et~al.(2023)Wiesner-Friedman, Brinkman, Wheaton,
  Nagarkar, Hart, Keely, Varughese, Garland, Klaver, Turner, Barton, Serre, and
  Jahne]{wiesnerfriedman2023}
C.~Wiesner-Friedman, N.~E. Brinkman, E.~Wheaton, M.~Nagarkar, C.~Hart, S.~P.
  Keely, E.~Varughese, J.~Garland, P.~Klaver, C.~Turner, J.~Barton, M.~Serre,
  and M.~Jahne.
\newblock {Characterizing Spatial Information Loss for Wastewater Surveillance
  Using crAssphage: Effect of Decay, Temperature, and Population Mobility}.
\newblock \emph{Environmental Science \& Technology}, 57:\penalty0 20802, 2023.
\newblock \doi{10.1021/acs.est.3c05587}.

\bibitem[Xie et~al.(2015)Xie, Zeng, and Nachabe]{xie2015}
X.~F. Xie, B.~Zeng, and M.~Nachabe.
\newblock {Sampling design for water distribution network chlorine decay
  calibration}.
\newblock \emph{Urban Water Journal}, 12\penalty0 (3):\penalty0 190--199, 2015.
\newblock \doi{10.1080/1573062X.2013.831911}.

\bibitem[Yang et~al.(2024)Yang, Huang, and Liu]{yang2024}
L.~Y. Yang, B.~Huang, and J.~C. Liu.
\newblock {Identification of illicit discharges in sewer networks by an
  SWMM-Bayesian coupled approach}.
\newblock \emph{Water Science and Technology}, 90\penalty0 (3):\penalty0
  951--967, 2024.
\newblock \doi{10.2166/wst.2024.233}.

\bibitem[Yao et~al.(2024)Yao, Zhu, Nogueira, Klawonn, and Wallner]{yao2024}
Y.~Yao, Y.~B. Zhu, R.~Nogueira, F.~Klawonn, and M.~Wallner.
\newblock {Optimal Selection of Sampling Points within Sewer Networks for
  Wastewater-Based Epidemiology Applications}.
\newblock \emph{Methods and Protocols}, 7:\penalty0 6, 2024.
\newblock \doi{10.3390/mps7010006}.

\bibitem[Yao et~al.(2025)Yao, Nogueira, Klawonn, and Wallner]{yao2025}
Y.~Yao, R.~Nogueira, F.~Klawonn, and M.~Wallner.
\newblock {Multi-objective Optimization of Sampling Locations for Source
  Detection of Antibiotic-resistant Genes in Hydrosystems}.
\newblock \emph{Knowledge-Based Systems}, 329:\penalty0 114424, 2025.
\newblock \doi{10.1016/j.knosys.2025.114424}.

\bibitem[Yeager et~al.(2021)Yeager, Holm, Saurabh, Fuqua, Talley, Bhatnagar,
  and Smith]{yeager2021}
R.~Yeager, R.~H. Holm, K.~Saurabh, J.~L. Fuqua, D.~Talley, A.~Bhatnagar, and
  T.~Smith.
\newblock {Wastewater sample site selection to estimate geographically resolved
  community prevalence of COVID-19: a sampling protocol perspective}.
\newblock \emph{GeoHealth}, 5\penalty0 (7):\penalty0 e2021GH000420, 2021.
\newblock \doi{10.1029/2021GH000420}.

\bibitem[Zheng et~al.(2026)Zheng, Li, Deng, Wei, Xu, Du, Luo, Luo, Shi, Peng,
  Li, Ding, Xue, Mao, Hu, and Zhang]{zheng2026}
X.~W. Zheng, Y.~H. Li, Y.~Deng, B.~C. Wei, X.~Q. Xu, C.~Du, G.~X. Luo, M.~M.
  Luo, X.~Y. Shi, Y.~J. Peng, S.~X. Li, J.~H. Ding, B.~J. Xue, Y.~P. Mao, Q.~H.
  Hu, and T.~Zhang.
\newblock {Cost-Effective Sampling Strategies for Wastewater Surveillance: A
  Large-Scale Longitudinal Study in Hong Kong and Shenzhen}.
\newblock \emph{Environmental Science \& Technology}, 60\penalty0
  (11):\penalty0 8315--8325, 2026.
\newblock \doi{10.1021/acs.est.5c02652}.

\end{thebibliography}


\begin{thebibliography}{68}
\providecommand{\natexlab}[1]{#1}
\providecommand{\url}[1]{\texttt{#1}}
\expandafter\ifx\csname urlstyle\endcsname\relax
  \providecommand{\doi}[1]{doi: #1}\else
  \providecommand{\doi}{doi: \begingroup \urlstyle{rm}\Url}\fi

\bibitem[Abu-Bakar et~al.(2021)Abu-Bakar, Williams, and Hallett]{abubakar2021}
H.~Abu-Bakar, L.~Williams, and S.~H. Hallett.
\newblock {Quantifying the impact of the COVID-19 lockdown on household water
  consumption patterns in England}.
\newblock \emph{npj Clean Water}, 4:\penalty0 13, 2021.
\newblock \doi{10.1038/s41545-021-00103-8}.

\bibitem[Ahmed et~al.(2021)Ahmed, Bivins, Bertsch, Bibby, Gyawali, Sherchan,
  Simpson, Thomas, Verhagen, Kitajima, Mueller, and Korajkic]{ahmed2021}
W.~Ahmed, A.~Bivins, P.~M. Bertsch, K.~Bibby, P.~Gyawali, S.~P. Sherchan, S.~L.
  Simpson, K.~V. Thomas, R.~Verhagen, M.~Kitajima, J.~F. Mueller, and
  A.~Korajkic.
\newblock {Intraday variability of indicator and pathogenic viruses in 1-h and
  24-h composite wastewater samples: Implications for wastewater-based
  epidemiology}.
\newblock \emph{Environmental Research}, 193:\penalty0 110531, 2021.
\newblock \doi{10.1016/j.envres.2020.110531}.

\bibitem[Arts et~al.(2023)Arts, Kelly, Midgley, Anglin, Lu, Abedi, Andino,
  Bakker, Banman, Boehm, Briggs-Hagen, Brouwer, Davidson, Eisenberg,
  Garcia-Knight, Knight, Peluso, Pineda-Ramirez, Sanchez, Saydah, Tassetto,
  Martin, and Wigginton]{arts2023}
P.~J. Arts, J.~D. Kelly, C.~M. Midgley, K.~Anglin, S.~T. Lu, G.~R. Abedi,
  R.~Andino, K.~M. Bakker, B.~Banman, A.~B. Boehm, M.~Briggs-Hagen, A.~F.
  Brouwer, M.~C. Davidson, M.~C. Eisenberg, M.~Garcia-Knight, S.~Knight, M.~J.
  Peluso, J.~Pineda-Ramirez, R.~D. Sanchez, S.~Saydah, M.~Tassetto, J.~N.
  Martin, and K.~R. Wigginton.
\newblock {Longitudinal and quantitative fecal shedding dynamics of SARS-CoV-2,
  pepper mild mottle virus, and crAssphage}.
\newblock \emph{Msphere}, 8, 2023.
\newblock \doi{10.1128/msphere.00132-23}.

\bibitem[Baldwin et~al.(2023)Baldwin, Dayton, Bivins, Scott, Yurochko,
  Vanchiere, Davis, Arnold, Asuncion, Bhuiyan, Snead, Daniel, Smith, Goeders,
  Kevil, Carroll, and Murnane]{baldwin2023}
W.~M. Baldwin, R.~D. Dayton, A.~W. Bivins, R.~S. Scott, A.~D. Yurochko, J.~A.
  Vanchiere, T.~Davis, C.~L. Arnold, J.~E.~T. Asuncion, M.~A.~N. Bhuiyan,
  B.~Snead, W.~Daniel, D.~G. Smith, N.~E. Goeders, C.~G. Kevil, J.~Carroll, and
  K.~S. Murnane.
\newblock Highly socially vulnerable communities exhibit disproportionately
  increased viral loads as measured in community wastewater.
\newblock \emph{Environmental Research}, 222:\penalty0 115351, 2023.
\newblock \doi{10.1016/j.envres.2023.115351}.

\bibitem[Banik et~al.(2015)Banik, Alfonso, Torres, Mynett, Di~Cristo, and
  Leopardi]{banik2015}
B.~K. Banik, L.~Alfonso, A.~S. Torres, A.~Mynett, C.~Di~Cristo, and
  A.~Leopardi.
\newblock {Optimal placement of water quality monitoring stations in sewer
  systems: an information theory approach}.
\newblock \emph{Procedia Engineering}, 119:\penalty0 1308--1317, 2015.
\newblock \doi{10.1016/j.proeng.2015.08.956}.

\bibitem[Banik et~al.(2017)Banik, Alfonso, Di~Cristo, and Leopardi]{banik2017}
B.~K. Banik, L.~Alfonso, C.~Di~Cristo, and A.~Leopardi.
\newblock {Greedy Algorithms for Sensor Location in Sewer Systems}.
\newblock \emph{Water}, 9:\penalty0 856, 2017.
\newblock \doi{10.3390/w9110856}.

\bibitem[Barrios et~al.(2021)Barrios, Lim, Kelley, and Li]{barrios2021}
R.~E. Barrios, C.~Lim, M.~S. Kelley, and X.~Li.
\newblock {SARS-CoV-2 concentrations in a wastewater collection system
  indicated potential COVID-19 hotspots at the zip code level}.
\newblock \emph{Science of the Total Environment}, 800:\penalty0 149480, 2021.
\newblock \doi{10.1016/j.scitotenv.2021.149480}.

\bibitem[Blokker et~al.(2011)Blokker, Pieterse-Quirijns, Vreeburg, and van
  Dijk]{blokker2011}
E.~J.~M. Blokker, E.~J. Pieterse-Quirijns, J.~H.~G. Vreeburg, and J.~C. van
  Dijk.
\newblock {Simulating nonresidential water demand with a stochastic end-use
  model}.
\newblock \emph{Journal of Water Resources Planning and Management},
  137\penalty0 (6):\penalty0 511--520, 2011.
\newblock \doi{10.1061/(ASCE)WR.1943-5452.0000146}.

\bibitem[Bogus{\l}awski et~al.(2022)Bogus{\l}awski, Sobczak, and
  G{\l}owacka]{boguslawski2022}
B.~Bogus{\l}awski, P.~Sobczak, and A.~G{\l}owacka.
\newblock {Assessment of extraneous water inflow in separate sewerage system by
  different quantitative methods}.
\newblock \emph{Applied Water Science}, 12:\penalty0 278, 2022.
\newblock \doi{10.1007/s13201-022-01793-2}.

\bibitem[Butler and Graham(1995)]{butlergraham1995}
D.~Butler and N.~J.~D. Graham.
\newblock {Modeling dry weather wastewater flow in sewer networks}.
\newblock \emph{Journal of Environmental Engineering}, 121\penalty0
  (2):\penalty0 161--173, 1995.
\newblock \doi{10.1061/(ASCE)0733-9372(1995)121:2(161)}.

\bibitem[Butler et~al.(2025)Butler, Digman, Makropoulos, and
  Davies]{butler2025}
D.~Butler, C.~Digman, C.~Makropoulos, and J.~W. Davies.
\newblock \emph{{Urban Drainage}}.
\newblock CRC Press, Boca Raton, FL, 5th edition, 2025.
\newblock \doi{10.1201/9781003408635}.

\bibitem[Calle et~al.(2021)Calle, Martínez, Brugués-i Pujolràs, Farreras,
  Saló-Grau, Pueyo-Ros, and Corominas]{calle2021}
E.~Calle, D.~Martínez, R.~Brugués-i Pujolràs, M.~Farreras, J.~Saló-Grau,
  J.~Pueyo-Ros, and L.~Corominas.
\newblock {Optimal selection of monitoring sites in cities for SARS-CoV-2
  surveillance in sewage networks}.
\newblock \emph{Environment International}, 157:\penalty0 106768, 2021.
\newblock \doi{10.1016/j.envint.2021.106768}.

\bibitem[{City of London}(2024)]{london2024dsrm3}
{City of London}.
\newblock {Design Specifications \& Requirements Manual, Chapter 3: Sanitary
  Sewer Collection System}.
\newblock Technical report, City of London, London, ON, 2024.
\newblock URL
  \url{https://london.ca/sites/default/files/2024-07/2024_dsrm_ch03_sanitary_sewers.pdf}.

\bibitem[{City of London}(2025)]{london2025dsrm4}
{City of London}.
\newblock {Design Specifications \& Requirements Manual, Chapter 4: Sewage
  Pumping Stations}.
\newblock Technical report, City of London, London, ON, 2025.
\newblock URL
  \url{https://london.ca/sites/default/files/2025-01/2025_dsrm_ch04_sewage_pumping_station.pdf}.

\bibitem[{City of London}(2026{\natexlab{a}})]{london2026answers}
{City of London}.
\newblock Answers to questions on the {Greenway} sewer open data.
\newblock Personal communication, November 2026{\natexlab{a}}.

\bibitem[{City of London}(2026{\natexlab{b}})]{londonopendata}
{City of London}.
\newblock {City of London Open Data}.
\newblock \url{https://opendata.london.ca}, 2026{\natexlab{b}}.
\newblock Accessed 2 November 2026.

\bibitem[Cowger et~al.(2025)Cowger, Link, Hart, Sharp, Nair, Balasubramanian,
  Moallef, Chen, Hanage, Tabb, Hall, Ojikutu, Krieger, and Bassett]{cowger2025}
T.~L. Cowger, N.~B. Link, J.~D. Hart, M.~T. Sharp, S.~Nair, R.~Balasubramanian,
  S.~Moallef, J.~Chen, W.~P. Hanage, L.~P. Tabb, K.~T. Hall, B.~O. Ojikutu,
  N.~Krieger, and M.~T. Bassett.
\newblock {Visualizing Neighborhood COVID-19 Levels, Trends, and Inequities in
  Wastewater: An Equity-Centered Approach and Comparison to CDC Methods}.
\newblock \emph{Journal of Public Health Management and Practice}, 31\penalty0
  (2):\penalty0 270--282, 2025.
\newblock \doi{10.1097/PHH.0000000000002049}.

\bibitem[Crowley et~al.(2025)Crowley, Tait, Panoutsos, Speight, and
  Esnaola]{crowley2025}
G.~Crowley, S.~Tait, G.~Panoutsos, V.~Speight, and I.~Esnaola.
\newblock {Information-theoretic sensor placement for large sewer networks}.
\newblock \emph{Water Research}, 268:\penalty0 122718, 2025.
\newblock \doi{10.1016/j.watres.2024.122718}.

\bibitem[De~B{\'e}n{\'e}dittis and Bertrand-Krajewski(2005)]{debenedittis2005}
J.~De~B{\'e}n{\'e}dittis and J.-L. Bertrand-Krajewski.
\newblock {Infiltration in sewer systems: comparison of measurement methods}.
\newblock \emph{Water Science and Technology}, 52\penalty0 (3):\penalty0
  219--227, 2005.
\newblock \doi{10.2166/wst.2005.0079}.

\bibitem[Duque et~al.(2011)Duque, Church, and Middleton]{duque2011}
J.~C. Duque, R.~L. Church, and R.~S. Middleton.
\newblock The p-regions problem.
\newblock \emph{Geographical Analysis}, 43\penalty0 (1):\penalty0 104--126,
  2011.
\newblock \doi{10.1111/j.1538-4632.2010.00810.x}.

\bibitem[{Environment and Climate Change Canada}(2026)]{eccc2026climate}
{Environment and Climate Change Canada}.
\newblock {Historical Climate Data}.
\newblock \url{https://climate.weather.gc.ca}, 2026.
\newblock Daily data, LONDON CS, climate ID 6144478. Accessed 3 November 2026.

\bibitem[George et~al.(2022)George, Kaya, Layton, Bailey, Mansell, Kelly,
  Williamson, and Radniecki]{george2022}
A.~D. George, D.~Kaya, B.~A. Layton, K.~Bailey, S.~Mansell, C.~Kelly, K.~J.
  Williamson, and T.~S. Radniecki.
\newblock {Impact of Sampling Type, Frequency, and Scale of the Collection
  System on SARS-CoV-2 Quantification Fidelity}.
\newblock \emph{Environmental Science \& Technology Letters}, 9:\penalty0 160,
  2022.
\newblock \doi{10.1021/acs.estlett.1c00882}.

\bibitem[Gkatzioura and Zafeirakou(2023)]{gkatzioura2023}
A.~Gkatzioura and A.~Zafeirakou.
\newblock {Optimal Selection of Sampling Points for Detecting SARS-CoV-2 RNA in
  Sewer System Using NSGA-II Algorithm}.
\newblock \emph{Water}, 15:\penalty0 4076, 2023.
\newblock \doi{10.3390/w15234076}.

\bibitem[Haak et~al.(2022)Haak, Delic, Li, Guarin, Mazurowski, Dastjerdi,
  Dewan, and Pagilla]{haak2022}
L.~Haak, B.~Delic, L.~Li, T.~Guarin, L.~Mazurowski, N.~G. Dastjerdi, A.~Dewan,
  and K.~Pagilla.
\newblock {Spatial and temporal variability and data bias in wastewater
  surveillance of SARS-CoV-2 in a sewer system}.
\newblock \emph{Science of the Total Environment}, 805:\penalty0 150390, 2022.
\newblock \doi{10.1016/j.scitotenv.2021.150390}.

\bibitem[Hoffmann and Alsing(2023)]{hoffmann2023}
T.~Hoffmann and J.~Alsing.
\newblock {Faecal shedding models for SARS-CoV-2 RNA among hospitalised
  patients and implications for wastewater-based epidemiology}.
\newblock \emph{Journal of the Royal Statistical Society Series C-Applied
  Statistics}, 72:\penalty0 330, 2023.
\newblock \doi{10.1093/jrsssc/qlad011}.

\bibitem[Impalli et~al.(2025)Impalli, Bergland, Saad-Roy, Grenfell, Levin,
  Larsson, and Laxminarayan]{impalli2025}
I.~Impalli, E.~Bergland, C.~M. Saad-Roy, B.~T. Grenfell, S.~A. Levin, D.~G.~J.
  Larsson, and R.~Laxminarayan.
\newblock {Optimal sampling frequency and site selection for wastewater and
  environmental surveillance of infectious pathogens: A value of information
  assessment}.
\newblock \emph{PLOS Computational Biology}, 21\penalty0 (6):\penalty0
  e1013190, 2025.
\newblock \doi{10.1371/journal.pcbi.1013190}.

\bibitem[Khorshidi et~al.(2018)Khorshidi, Nikoo, and Sadegh]{khorshidi2018}
M.~S. Khorshidi, M.~R. Nikoo, and M.~Sadegh.
\newblock {Optimal and objective placement of sensors in water distribution
  systems using information theory}.
\newblock \emph{Water Research}, 143:\penalty0 218--228, 2018.
\newblock \doi{10.1016/j.watres.2018.06.050}.

\bibitem[Kim et~al.(2022)Kim, Ban, Kim, Park, Stenstrom, and Kang]{kim2022}
K.~Kim, M.~J. Ban, S.~Kim, M.~H. Park, M.~K. Stenstrom, and J.~H. Kang.
\newblock {Optimal allocation and operation of sewer monitoring sites for
  wastewater-based disease surveillance: A methodological proposal}.
\newblock \emph{Journal of Environmental Management}, 320:\penalty0 115806,
  2022.
\newblock \doi{10.1016/j.jenvman.2022.115806}.

\bibitem[Larson et~al.(2020)Larson, Berman, and Nourinejad]{larson2020}
R.~C. Larson, O.~Berman, and M.~Nourinejad.
\newblock {Sampling manholes to home in on SARS-CoV-2 infections}.
\newblock \emph{PLOS ONE}, 15\penalty0 (10):\penalty0 e0240007, 2020.
\newblock \doi{10.1371/journal.pone.0240007}.

\bibitem[Lo et~al.(2025)Lo, So, Wong, Mohammad, Law, Chan, Tsang, Lo, Kung, Au,
  and Chuang]{lo2025}
E.~S. Lo, S.~C. So, L.~T. Wong, K.~N. Mohammad, K.~Y. Law, K.~S. Chan, S.~W.
  Tsang, D.~Lo, K.~H. Kung, A.~K. Au, and S.~K. Chuang.
\newblock {Optimisation of wastewater surveillance for COVID-19 after
  resumption of normalcy from the pandemic: A case of Hong Kong}.
\newblock \emph{Epidemics}, 53:\penalty0 100853, 2025.
\newblock \doi{10.1016/j.epidem.2025.100853}.

\bibitem[Lodi et~al.(2026)Lodi, Micai, Marsili, Mazzoni, and Alvisi]{lodi2026}
J.~Lodi, V.~Micai, V.~Marsili, F.~Mazzoni, and S.~Alvisi.
\newblock {Non-residential water-consumption characterization and clustering:
  evidences from service-industry users in Northern Italy}.
\newblock \emph{Water Resources and Industry}, 36:\penalty0 100380, 2026.
\newblock \doi{10.1016/j.wri.2026.100380}.

\bibitem[Lucertini et~al.(1993)Lucertini, Perl, and Simeone]{lucertini1993}
M.~Lucertini, Y.~Perl, and B.~Simeone.
\newblock {Most uniform path partitioning and its use in image processing}.
\newblock \emph{Discrete Applied Mathematics}, 42\penalty0 (2--3):\penalty0
  227--256, 1993.
\newblock \doi{10.1016/0166-218X(93)90048-S}.

\bibitem[Matheson et~al.(2023)Matheson, Moloney, and {van Ingen}]{onmarg2023}
F.~I. Matheson, G.~Moloney, and T.~{van Ingen}.
\newblock {2021 Ontario Marginalization Index: User Guide}.
\newblock Technical report, St. Michael's Hospital (Unity Health Toronto) and
  Public Health Ontario, Toronto, ON, 2023.

\bibitem[{Natural Resources Canada}(2026)]{nrcan2026hrdem}
{Natural Resources Canada}.
\newblock {High Resolution Digital Elevation Model (HRDEM) -- CanElevation
  Series}.
\newblock
  \url{https://open.canada.ca/data/en/dataset/957782bf-847c-4644-a757-e383c0057995},
  2026.
\newblock 1\,m mosaic 8\_1, bare-earth model (DTM), CGVD2013. Accessed 6
  November 2026.

\bibitem[Nourinejad et~al.(2021)Nourinejad, Berman, and Larson]{nourinejad2021}
M.~Nourinejad, O.~Berman, and R.~C. Larson.
\newblock {Placing sensors in sewer networks: A system to pinpoint new cases of
  coronavirus}.
\newblock \emph{PLOS ONE}, 16\penalty0 (4):\penalty0 e0248893, 2021.
\newblock \doi{10.1371/journal.pone.0248893}.

\bibitem[Pangle et~al.(2022)Pangle, Diem, Milligan, Adams, and
  Murray]{pangle2022}
L.~A. Pangle, J.~E. Diem, R.~Milligan, E.~Adams, and A.~Murray.
\newblock {Contextualizing inflow and infiltration within the streamflow regime
  of urban watersheds}.
\newblock \emph{Water Resources Research}, 58:\penalty0 e2021WR030406, 2022.
\newblock \doi{10.1029/2021WR030406}.

\bibitem[{PHES-ODM}(2026)]{phesodm}
{PHES-ODM}.
\newblock {Public Health Environmental Surveillance Open Data Model
  (PHES-ODM)}.
\newblock \url{https://www.phes-odm.org}, 2026.
\newblock Version 1.2.1. Accessed 4 November 2026.

\bibitem[Prasek et~al.(2022)Prasek, Pepper, Innes, Slinski, Ruedas, Sanchez,
  Brierley, Betancourt, Stark, Foster, Betts-Childress, and
  Schmitz]{prasek2022}
S.~M. Prasek, I.~L. Pepper, G.~K. Innes, S.~Slinski, M.~Ruedas, A.~Sanchez,
  P.~Brierley, W.~Q. Betancourt, E.~R. Stark, A.~R. Foster, N.~D.
  Betts-Childress, and B.~W. Schmitz.
\newblock {Population level SARS-CoV-2 fecal shedding rates determined via
  wastewater-based epidemiology}.
\newblock \emph{Science of the Total Environment}, 838:\penalty0 156535, 2022.
\newblock \doi{10.1016/j.scitotenv.2022.156535}.

\bibitem[Price et~al.(2024)Price, Tscharke, Chappell, Kah, Sila-Nowicka,
  Morris, Ward, and Trowsdale]{price2024}
M.~Price, B.~Tscharke, A.~Chappell, M.~Kah, K.~Sila-Nowicka, H.~Morris,
  D.~Ward, and S.~Trowsdale.
\newblock {Testing methods to estimate population size for wastewater treatment
  plants using census data: Implications for wastewater-based epidemiology}.
\newblock \emph{Science of the Total Environment}, 922:\penalty0 170974, 2024.
\newblock \doi{10.1016/j.scitotenv.2024.170974}.

\bibitem[{Public Health Ontario}(2026)]{pho2026onmarg}
{Public Health Ontario}.
\newblock {Ontario Marginalization Index (ON-Marg), 2021}.
\newblock
  \url{https://www.publichealthontario.ca/en/Data-and-Analysis/Health-Equity/Ontario-Marginalization-Index},
  2026.
\newblock Workbook index-on-marg.xlsx. Accessed 3 November 2026.

\bibitem[Rallapalli et~al.(2021)Rallapalli, Aggarwal, and
  Singh]{rallapalli2021}
S.~Rallapalli, S.~Aggarwal, and A.~P. Singh.
\newblock {Detecting SARS-CoV-2 RNA prone clusters in a municipal wastewater
  network using fuzzy-Bayesian optimization model to facilitate
  wastewater-based epidemiology}.
\newblock \emph{Science of the Total Environment}, 778:\penalty0 146294, 2021.
\newblock \doi{10.1016/j.scitotenv.2021.146294}.

\bibitem[Rao et~al.(2021)Rao, Ma, Moloney, Kwong, J{\"u}ni, Sander, Kustra,
  Baral, and Mishra]{rao2021}
A.~Rao, H.~Ma, G.~Moloney, J.~C. Kwong, P.~J{\"u}ni, B.~Sander, R.~Kustra,
  S.~D. Baral, and S.~Mishra.
\newblock A disproportionate epidemic: {COVID-19} cases and deaths among
  essential workers in {Toronto, Canada}.
\newblock \emph{Annals of Epidemiology}, 63:\penalty0 63--67, 2021.
\newblock \doi{10.1016/j.annepidem.2021.07.010}.

\bibitem[Riou et~al.(2025)Riou, Fesser, Wagner, Schneider, Güdel-Krempaska,
  Ort, Julian, Stadler, and Munday]{riou2025}
J.~Riou, A.~Fesser, M.~Wagner, K.~Schneider, N.~Güdel-Krempaska, C.~Ort, T.~R.
  Julian, T.~Stadler, and J.~D. Munday.
\newblock {Determinants and spatio-temporal structure of variability in
  wastewater SARS-CoV-2 viral load measurements in Switzerland: Key insights
  for future surveillance efforts}.
\newblock \emph{PLOS Water}, 4\penalty0 (11):\penalty0 e0000453, 2025.
\newblock \doi{10.1371/journal.pwat.0000453}.

\bibitem[Rossman and Simon(2022)]{rossman2022}
L.~Rossman and M.~Simon.
\newblock {Addendum to the Storm Water Management Model Reference Manual,
  Volume II -- Hydraulics}.
\newblock Technical Report EPA/600/C-22/016, U.S. Environmental Protection
  Agency, Office of Research and Development, Cincinnati, OH, 2022.
\newblock URL
  \url{https://www.epa.gov/system/files/documents/2022-02/swmm5-reference-manual-ii-addendum-20220210mas2wr-1.pdf}.

\bibitem[Rossman and Boulos(1996)]{rossman1996}
L.~A. Rossman and P.~F. Boulos.
\newblock {Numerical Methods for Modeling Water Quality in Distribution
  Systems: A Comparison}.
\newblock \emph{Journal of Water Resources Planning and Management},
  122\penalty0 (2):\penalty0 137--146, 1996.
\newblock \doi{10.1061/(ASCE)0733-9496(1996)122:2(137)}.

\bibitem[Saingam et~al.(2024)Saingam, Jain, Woicik, Li, Candry, Redcorn, Wang,
  Himmelfarb, Bryan, Gattuso, and Winkler]{saingam2024}
P.~Saingam, T.~Jain, A.~Woicik, B.~Li, P.~Candry, R.~Redcorn, S.~Wang,
  J.~Himmelfarb, A.~Bryan, M.~Gattuso, and M.~K.~H. Winkler.
\newblock {Integrating socio-economic vulnerability factors improves
  neighborhood-scale wastewater-based epidemiology for public health
  applications}.
\newblock \emph{Water Research}, 254:\penalty0 121415, 2024.
\newblock \doi{10.1016/j.watres.2024.121415}.

\bibitem[Salem and Abokifa(2024)]{salem2024}
A.~K. Salem and A.~A. Abokifa.
\newblock {Sensor Placement Optimization in Sewer Networks: Machine
  Learning-Based Source Identification Approach}.
\newblock \emph{Journal of Water Resources Planning and Management},
  150:\penalty0 04024048, 2024.
\newblock \doi{10.1061/jwrmd5.wreng-6430}.

\bibitem[Siemon et~al.(2023)Siemon, Joseph, Pardy, Gibson, and
  DeGroot]{siemon2023pfp}
M.~D. Siemon, D.~Joseph, J.~Pardy, R.~Gibson, and C.~T. DeGroot.
\newblock Qiagen {QIAamp} {PowerFecal} {Pro} extraction kit.
\newblock protocols.io, 2023.
\newblock Version 1, 31 August 2023.

\bibitem[{Statistics Canada}(2021{\natexlab{a}})]{statcan2021dabound}
{Statistics Canada}.
\newblock {Dissemination Area Boundary Files, Census year 2021}.
\newblock Statistics Canada Catalogue no. 92-169-X2021001, 2021{\natexlab{a}}.

\bibitem[{Statistics Canada}(2021{\natexlab{b}})]{statcan2021dbbound}
{Statistics Canada}.
\newblock {Dissemination Block Boundary Files, Census year 2021}.
\newblock Statistics Canada Catalogue no. 92-163-X2021001, 2021{\natexlab{b}}.

\bibitem[{Statistics Canada}(2022{\natexlab{a}})]{statcan2022census}
{Statistics Canada}.
\newblock {Census Profile, 2021 Census of Population}.
\newblock Statistics Canada Catalogue no. 98-316-X2021001, 2022{\natexlab{a}}.

\bibitem[{Statistics Canada}(2022{\natexlab{b}})]{statcan2022gaf}
{Statistics Canada}.
\newblock {Geographic Attribute File, 2021 Census}.
\newblock Statistics Canada Catalogue no. 92-151-X2021001, 2022{\natexlab{b}}.

\bibitem[{Statistics Canada}(2026)]{statcan2026water}
{Statistics Canada}.
\newblock {Potable water use by sector and average daily use}.
\newblock Table 38-10-0271-01, Survey of Drinking Water Plants, 2024.
  \url{https://doi.org/10.25318/3810027101-eng}, 2026.
\newblock Released 28 September 2026.

\bibitem[Talleb et~al.(2025)Talleb, Heinzelmann, Haselhoff, Schmidt, Nafo,
  Moebus, Ickstadt, and Schmiege]{talleb2025}
Y.~Talleb, F.~Heinzelmann, T.~Haselhoff, T.~Schmidt, I.~Nafo, S.~Moebus,
  K.~Ickstadt, and D.~Schmiege.
\newblock {Socio-spatial characterization of sub-sewersheds for
  wastewater-based epidemiology (WBE): Developing and evaluating two estimators
  for population-related variables}.
\newblock \emph{Spatial and Spatio-Temporal Epidemiology}, 55:\penalty0 100759,
  2025.
\newblock \doi{10.1016/j.sste.2025.100759}.

\bibitem[Torabi et~al.(2023)Torabi, Li, Mole, Nicholson, Rowlingson, Smith,
  Jersakova, Diggle, and Blangiardo]{torabi2023}
F.~Torabi, G.~Q. Li, C.~Mole, G.~Nicholson, B.~Rowlingson, C.~R. Smith,
  R.~Jersakova, P.~J. Diggle, and M.~Blangiardo.
\newblock {Wastewater-based surveillance models for COVID-19: A focused review
  on spatio-temporal models}.
\newblock \emph{Heliyon}, 9\penalty0 (11):\penalty0 e21734, 2023.
\newblock \doi{10.1016/j.heliyon.2023.e21734}.

\bibitem[Torres et~al.(2026)Torres, Docrat, Rose, Fabris-Rotelli, Stander,
  le~Roux, Schaefer, Jele, Dudeni-Tlhone, Holloway, Debba, Abdelatif, Ludick,
  Klinkert, and Mohungoo]{torres2026}
M.~Torres, R.~Docrat, D.~Rose, I.~Fabris-Rotelli, R.~Stander, W.~le~Roux,
  L.~Schaefer, J.~Jele, N.~Dudeni-Tlhone, J.~Holloway, P.~Debba, N.~Abdelatif,
  C.~Ludick, C.~Klinkert, and S.~Mohungoo.
\newblock {Modelling of spatially misaligned wastewater-based surveillance
  data}.
\newblock \emph{Spatial Statistics}, 74:\penalty0 101012, 2026.
\newblock \doi{10.1016/j.spasta.2026.101012}.

\bibitem[{U.S. Environmental Protection Agency}(2014)]{epa2014ii}
{U.S. Environmental Protection Agency}.
\newblock {Guide for Estimating Infiltration and Inflow}.
\newblock Technical report, U.S. Environmental Protection Agency, Region 1 (New
  England), Boston, MA, June 2014.

\bibitem[von Bergmann(2026)]{censusmapper}
J.~von Bergmann.
\newblock {CensusMapper}.
\newblock \url{https://censusmapper.ca}, 2026.
\newblock Accessed 3 November 2026.

\bibitem[Wagner et~al.(2015)Wagner, Neupauer, and Cichowitz]{wagner2015}
D.~E. Wagner, R.~M. Neupauer, and C.~Cichowitz.
\newblock {Adjoint-Based Probabilistic Source Characterization in
  Water-Distribution Systems with Transient Flows and Imperfect Sensors}.
\newblock \emph{Journal of Water Resources Planning and Management},
  141\penalty0 (9):\penalty0 04015003, 2015.
\newblock \doi{10.1061/(ASCE)WR.1943-5452.0000508}.

\bibitem[Wang et~al.(2023)Wang, Liu, VanTassell, Hilton, Guo, Sablon, Wolfe,
  Freeman, Rose, Holt, Browning, Bryan, Waller, Teunis, and Moe]{wang2023}
Y.~K. Wang, P.~B. Liu, J.~VanTassell, S.~P. Hilton, L.~Z. Guo, O.~Sablon,
  M.~Wolfe, L.~Freeman, W.~Rose, C.~Holt, M.~Browning, M.~Bryan, L.~Waller,
  P.~F.~M. Teunis, and C.~L. Moe.
\newblock {When case reporting becomes untenable: Can sewer networks tell us
  where COVID-19 transmission occurs?}
\newblock \emph{Water Research}, 229:\penalty0 119516, 2023.
\newblock \doi{10.1016/j.watres.2022.119516}.

\bibitem[Wiesner-Friedman et~al.(2023)Wiesner-Friedman, Brinkman, Wheaton,
  Nagarkar, Hart, Keely, Varughese, Garland, Klaver, Turner, Barton, Serre, and
  Jahne]{wiesnerfriedman2023}
C.~Wiesner-Friedman, N.~E. Brinkman, E.~Wheaton, M.~Nagarkar, C.~Hart, S.~P.
  Keely, E.~Varughese, J.~Garland, P.~Klaver, C.~Turner, J.~Barton, M.~Serre,
  and M.~Jahne.
\newblock {Characterizing Spatial Information Loss for Wastewater Surveillance
  Using crAssphage: Effect of Decay, Temperature, and Population Mobility}.
\newblock \emph{Environmental Science \& Technology}, 57:\penalty0 20802, 2023.
\newblock \doi{10.1021/acs.est.3c05587}.

\bibitem[Xie et~al.(2015)Xie, Zeng, and Nachabe]{xie2015}
X.~F. Xie, B.~Zeng, and M.~Nachabe.
\newblock {Sampling design for water distribution network chlorine decay
  calibration}.
\newblock \emph{Urban Water Journal}, 12\penalty0 (3):\penalty0 190--199, 2015.
\newblock \doi{10.1080/1573062X.2013.831911}.

\bibitem[Yang et~al.(2024)Yang, Huang, and Liu]{yang2024}
L.~Y. Yang, B.~Huang, and J.~C. Liu.
\newblock {Identification of illicit discharges in sewer networks by an
  SWMM-Bayesian coupled approach}.
\newblock \emph{Water Science and Technology}, 90\penalty0 (3):\penalty0
  951--967, 2024.
\newblock \doi{10.2166/wst.2024.233}.

\bibitem[Yao et~al.(2024)Yao, Zhu, Nogueira, Klawonn, and Wallner]{yao2024}
Y.~Yao, Y.~B. Zhu, R.~Nogueira, F.~Klawonn, and M.~Wallner.
\newblock {Optimal Selection of Sampling Points within Sewer Networks for
  Wastewater-Based Epidemiology Applications}.
\newblock \emph{Methods and Protocols}, 7:\penalty0 6, 2024.
\newblock \doi{10.3390/mps7010006}.

\bibitem[Yao et~al.(2025)Yao, Nogueira, Klawonn, and Wallner]{yao2025}
Y.~Yao, R.~Nogueira, F.~Klawonn, and M.~Wallner.
\newblock {Multi-objective Optimization of Sampling Locations for Source
  Detection of Antibiotic-resistant Genes in Hydrosystems}.
\newblock \emph{Knowledge-Based Systems}, 329:\penalty0 114424, 2025.
\newblock \doi{10.1016/j.knosys.2025.114424}.

\bibitem[Ye et~al.(2023)Ye, Qian, Zhu, and Huang]{ye2023}
L.~Ye, Y.~Qian, D.~Z. Zhu, and B.~Huang.
\newblock {Inflow and infiltration assessment of a prototype sanitary sewer
  network in a coastal city in China}.
\newblock \emph{Water Science and Technology}, 88\penalty0 (11):\penalty0
  2940--2954, 2023.
\newblock \doi{10.2166/wst.2023.386}.

\bibitem[Yeager et~al.(2021)Yeager, Holm, Saurabh, Fuqua, Talley, Bhatnagar,
  and Smith]{yeager2021}
R.~Yeager, R.~H. Holm, K.~Saurabh, J.~L. Fuqua, D.~Talley, A.~Bhatnagar, and
  T.~Smith.
\newblock {Wastewater sample site selection to estimate geographically resolved
  community prevalence of COVID-19: a sampling protocol perspective}.
\newblock \emph{GeoHealth}, 5\penalty0 (7):\penalty0 e2021GH000420, 2021.
\newblock \doi{10.1029/2021GH000420}.

\bibitem[Zheng et~al.(2026)Zheng, Li, Deng, Wei, Xu, Du, Luo, Luo, Shi, Peng,
  Li, Ding, Xue, Mao, Hu, and Zhang]{zheng2026}
X.~W. Zheng, Y.~H. Li, Y.~Deng, B.~C. Wei, X.~Q. Xu, C.~Du, G.~X. Luo, M.~M.
  Luo, X.~Y. Shi, Y.~J. Peng, S.~X. Li, J.~H. Ding, B.~J. Xue, Y.~P. Mao, Q.~H.
  Hu, and T.~Zhang.
\newblock {Cost-Effective Sampling Strategies for Wastewater Surveillance: A
  Large-Scale Longitudinal Study in Hong Kong and Shenzhen}.
\newblock \emph{Environmental Science \& Technology}, 60\penalty0
  (11):\penalty0 8315--8325, 2026.
\newblock \doi{10.1021/acs.est.5c02652}.

\end{thebibliography}
\end{document}